%% file: paper-nlse-gams.tex
\documentclass{iopjournalBlocksatzMod}

\usepackage{bm}
\usepackage{tabularx} 
\usepackage{booktabs}
\usepackage{amssymb, amsmath} 

\usepackage{color}
\usepackage{transparent}
\usepackage{svg}
\usepackage{import}

\usepackage{float}
\usepackage[normalem]{ulem}
\definecolor{midgreen}{rgb}{0.1,0.7,0.1} 
\definecolor{darkgreen}{rgb}{0.1,0.5,0.1}

\usepackage[numbers,sort&compress]{natbib}
\usepackage{hyperref}  
\usepackage{doi} 

\input{chapters/abbreveations}

\begin{document}

\articletype{Conference proceedings - Preprint} 

%

\title{Gyrokinetic derivation of a nonlinear Schr\"odinger equation \\ for the description of geodesic acoustic modes in tokamaks}

\author{David Korger$^{1,*}$\orcid{0009-0008-8781-5793}, Emanuele Poli$^1$\orcid{0000-0001-7552-4800}, Fulvio Zonca$^{2,3}$\orcid{0000-0002-9270-4704}, Alberto Bottino$^1$\orcid{0000-0002-0514-8851}, Matteo Valerio \\ Falessi$^{2,4}$\orcid{0000-0002-2105-226X}, Thomas Hayward-Schneider$^1$\orcid{0000-0003-0588-5090}, Zhiyong Qiu$^{2,3}$\orcid{0000-0002-7548-8819}, Riccardo Stucchi$^1$\orcid{0009-0007-1017-5567}}

\affil{$^1$Max-Planck-Institut für Plasmaphysik, 85748 Garching b. München, Germany}

\affil{$^2$Center for Nonlinear Plasma Science and C.R. ENEA Frascati, C.P. 65, 00044 Frascati, Italy}

\affil{$^3$School of Physics, Zhejiang University, 310058 Hangzhou, People's Republic of China}

\affil{$^4$Istituto Nazionale di Fisica Nucleare (INFN), Sezione di Roma, Piazzale Aldo Moro 2, 00185 Roma, Italy}

\affil{$^*$Author to whom any correspondence should be addressed.}

\email{david.korger@ipp.mpg.de}


\begin{abstract}
A reduced model for the dynamics of isolated geodesic acoustic modes (GAMs) and their nonlinear self-interaction is rigorously derived from gyrokinetic theory. A nonlinear Schrö\-ding\-er equation (NLSE) with cubic nonlinearity is retrieved, matching prior numerical observations and formal analytical considerations. The results imply a small reduction of the GAM frequency by a nonlinear frequency shift, which is quantitatively retrieved in gyrokinetic simulations. The findings furthermore confirm that GAM dynamics are governed by self-focusing effects in the regime of anomalous dispersion, resulting in \eg solitons and susceptibility to modulational instability.
\end{abstract}

\section{Introduction} \label{sec:intro}
Zonal flows, \ie axisymmetric band-like $\vE\times\vB$-flows, are known to interact with turbulent structures such as drift waves and thus influence turbulent transport in toroidal magnetic confinement fusion devices \cite{diamond2005zonal,hasegawa1987self,lin1998turbulent}. Understanding the detailed interactions remains challenging, especially for the finite frequency branch of the zonal flows called ``geodesic acoustic mode'' (GAM) \cite{winsor1968geodesic,conway2021GAMreview}. Effects linked to the intrinsic dynamics of GAMs such as their radial propagation \cite{chen2008alfven,hager2009radial,hager2010radial} can lead to radial spreading \cite{chen2022soliton,sasaki2018propagation} as well as nonlocal suppression of turbulent transport \cite{hallatschek2001transport, sasaki2018spatio}. A prerequisite for interpreting GAM-turbulence interactions is therefore a clear understanding of the evolution of GAMs considered {\it per se}.

Previous numerical studies \cite{poli2021,korger2025modulational} have demonstrated that the radial envelope of isolated GAMs follows a nonlinear Schrödinger equation (NLSE) with a cubic nonlinear term describing GAM self-interactions in the regime of weak nonlinearity (a more precise definition of this regime is given in \sec\ref{sec:overview}). This reduced model is not a coincidence and non-exclusive to GAMs: Nonlinear gyrokinetic theory formally leads to envelope dynamics being described by a Schrödinger type equation, whose linear contributions are of the same form as the linear Schrödinger equation, while the nonlinear dynamics in general necessitates an integro-differential expression \cite{ZoncaPoP14I,ZoncaPoP14II,Zonca15,ChenZoncaRMP,qiu2018kinetic}. As an example, explicit coefficients have recently been derived for the dynamics of drift wave turbulence \cite{chen2024drift}. Furthermore, the cubic nonlinearity may be generalized when the weak nonlinearity assumption and thus the perturbative approach is dropped, leading to a Schrödinger equation with a subquadratic nonlinear term \cite{milovanov2021self,milovanov2023destruction,milovanov2023dynamical}.
As explained in detail below (see \sec\ref{sec:overview}), a cubic structure derives from the fact that the quadratic nonlinearity appearing in the gyrokinetic model leads to a coupling of the GAM oscillation to structures at twice the GAM frequency or zero frequency. It is the feedback of these terms on the GAM itself that leads to a cubic nonlinearity.

Motivated by these results, this work for the first time explicitly derives the NLSE for GAMs using standard theoretical assumptions (\sec\ref{sec:assumptions}). First, a nonlinear GAM dispersion relation is recovered from gyrokinetic theory, which contains a nonlinear frequency downshift $\Delta \omega_\text{NL}$ that is proportional to the squared GAM electric field amplitude. To obtain this correction, this work builds on previous linear \cite{sugama2006collisionless,SugamaErr,zonca2008radial,smolyakov2016dispersion} and nonlinear \cite{zhang2009,chen2014nonlinear,falessi2023nonlinear} gyrokinetic studies of GAMs. Then, this nonlinear dispersion relation is restated as a NLSE with cubic nonlinearity, which describes the evolution of the GAM radial electric field.

The development of reduced models is useful for making physical observations, whether from simulations or experiments, more transparent. This is especially true in nonlinear scenarios, which by nature involve interactions between multiple plasma modes and thus obscure the origins of observed phenomena. Therefore, by analyzing isolated interactions valuable insight can be gained, as is the case here with the simplest reduced case of self-interacting GAMs. The obtained NLSE is particularly advantageous as this equation has been studied across many fields of physics. Conditions for phenomena such as self-focusing or defocusing \cite{sulem2007nonlinear}, modulational instability \cite{benjamin1967disintegration} and solitons \cite{zabusky1965interaction} are readily available from literature.

\Secs\ref{sec:model} and \ref{sec:linear} present an introduction to the gyrokinetic system of equations used to derive the NLSE, as well as a recap of linear GAM theory. As the nonlinear derivation at the core of this paper contains multiple intermediate steps, which can make it difficult to keep track of the overall logic, \sec\ref{sec:overview} provides a high-level outline over the calculation. As explained there, intermediate quadratic nonlinear structures are determined in \sec\ref{sec:nl-sidebands}, which couple a second time to yield the cubic nonlinearity in \sec\ref{sec:cubic-coupling} and nonlinear dispersion relation in \sec\ref{sec:cubic-nonlin-disp-rel}. The NLSE is retrieved in \sec\ref{sec:NLSE}. Analytical results are compared to gyrokinetic simulations in \sec\ref{sec:simulations}, showing excellent agreement between theory and simulation. 

\section{Model and assumptions} \label{sec:model}
The system of equations chosen to derive the GAM NLSE is the electrostatic nonlinear gyrokinetic system of equations \cite{frieman1982nonlinear,brizard2007foundations}. This choice is motivated by a desire to recover both the nonlinear and linear dispersive effects from theory. An accurate description of the linear dispersion of GAMs necessitates the inclusion of finite orbit width (FOW) and finite Larmor radius effects \cite{chen2008alfven,smolyakov2016dispersion}, which are straightforwardly obtained in a gyrokinetic formulation. Magnetic fluctuations are known to lead to minor corrections to the local dynamics of GAMs and are hence neglected. This work follows the notation of \Refr\cite{falessi2023nonlinear}.

In this framework the gyrocenter distribution functions are split as $F_s = \bFs + \dFs$ ($s$ represents electrons or ions), where the first component describes the plasma equilibrium and the second component describes the perturbations. This $\delta$-splitting is similarly applied to the electric potential (noting $\phi_0 = 0$) and magnetic field ($\delta B = 0$). Furthermore, drifts are classified as originating from the equilibrium field (parallel streaming $v_\parallel$, magnetic drift $\vd$) or the perturbed fields ($\vect{E}\times\vect{B}$-drift $\delta \vExB$, parallel nonlinearity $\delta \dot{\calE}$ describing the change of mass-normalized kinetic energy $\calE = v^2/2$) which are correspondingly marked by a $\delta$. The equilibrium gyrocenter distribution is assumed to be Maxwellian, $\bFs = n_0 / (\sqrt{\pi}^3 \vths^3) \exp(- v^2 / \vths^2)$, where $\vths = \sqrt{2 \Ts / \ms}$ denotes the thermal velocity, the species temperature $\Ts$ includes the Boltzmann factor $k_B$ and $\ms$ is the species mass.

\subsection{Electrostatic gyrokinetic system of equations} \label{sec:gyrokinetics}
The central equation of this calculation is given by the quasineutrality equation, which for a Maxwel\-lian equilibrium $\bFs$ reads
\begin{align} \label{eq:qn-equation-intro}
	-e^2 n_0 \delta \phi^\omega \bigg( \frac{1}{\Te} + \frac{1}{\Ti}\bigg) + \langle e \Joi \dgi^\omega \rangle_v - \langle e \dge^\omega \rangle_v = 0.
\end{align}
Here, $n_0 = \langle \bFs\rangle_v$ denotes the equilibrium density, $\langle .. \rangle_v$ denotes the velocity average, $e$ is the unit charge, where hydrogen has been chosen as the ion species, and $\Joi = J_0(k_r \rLi)$ denotes the Bessel function for the case of ions, where $\rLi = v_\perp/\omci$ denotes the ion Larmor radius and $\omci = e B_0 / \mi$ is the ion cyclotron frequency. Negligible electron Larmor radius is assumed, and correspondingly $\Joe = J_0 (k_r \rLe) = 1$. The superscript $\omega$ denotes quantities which are expressed via a Fourier ansatz in time, 
\begin{gather}
	\delta \phi^{\omega}(r,t) = \delta \Phi(r) e^{-\imag \omega t} = \big| \delta \Phi(r)\big|e^{\imag\xi} e^{-\imag \omR t + \gamma t}, \label{eq:Fourier-component} \\
	\omega = \omR + \imag \gamma,
\end{gather}
where $\gamma$ denotes the growth/damping rate, $\omR$ is the real frequency noting $\gamma \ll \omR$ for GAMs. The initial temporal phase of the potential is chosen as $\xi = 0$ for convenience, which simplifies $\big(\delta \phi^\omega\big)^* = \delta \phi^{-\omega^*}$. The Fourier ansatz is related to the real valued counterpart via
\begin{align}
	\delta \phi &= \delta \phi^\omega + \cc = 2\big| \delta \phi^\omega\big| e^{\gamma t} \cos(\omR t),  \label{eq:Fourier}
\end{align}
and hence the real valued measured oscillation amplitude \eg of the later needed (\secs\ref{sec:cubic-qn-equation} and \ref{sec:sim-sidebands}) radial electric field is $\delta E_{r\text{A}} = 2 \big| \delta E_r^\omega\big|$. The nonadiabatic distribution function $\dgs^\omega$ is defined via the adiabatic splitting of the perturbed gyrocenter distribution function $\dFs^{\,\omega}$ (for $\pd_\mu \bFs = 0$) as
\begin{align}
	\dFs^{\,\omega} = -\frac{\es}{\Ts} \bFs \Jos \delta \phi^\omega + \dgs^\omega,
\end{align}
and it is determined from the nonlinear gyrokinetic (Vlasov) equation
\begin{align} \label{eq:gk-equation}
	\ub{\Big(-\imag \omega + v_\parallel \nabla_\parallel + \vvd\cdot\vnab\Big)}_{=\,\LGK} \dgs^\omega = -\imag \omega \frac{\es \bFs}{\Ts}\Jos \delta \phi^\omega - N.L._s^\omega.
\end{align}
Here, the left-hand side collects advection due to 
the motion in the equilibrium magnetic field (parallel streaming $v_\parallel$, magnetic drift $\vvd$) together with the time derivative in a linear operator $\LGK$, while the right-hand side contains the linear term $- \imag \omega (e \bFs / \Ts) \Jos \delta \phi^\omega$ and the nonlinear term labeled $N.L._s^{\omega}$, which in our case represents the GAM self-coupling and consists of the following two terms
\begin{align} \label{eq:nonlinear-source-general}
	N.L._s^{\omega\,=\,\omega_1\,+\,\omega_2} = \delta\vExB^{\omega_1} \cdot \vnab \delta F_s^{\omega_2} + \delta \dot{\calE}^{\omega_1} \pd_\calE \delta F_s^{\omega_2},
\end{align}
which are respectively labeled perpendicular and parallel nonlinearity, where
\begin{align}
	 \delta\vExB^{\omega} &= \frac{\vB \times \vnab (\Jos \delta \phi^{\omega})}{B^2}, \label{eq:perpendicular-nl-intro} \\
	 \delta\dot{\calE}^{\omega} &= -\frac{\es}{\ms} \big(\vect{v}_\parallel + \vvd\big) \cdot \vnab (\Jos \delta \phi^{\omega}). \label{eq:parallel-nl-intro}
\end{align}

\subsection{Calculation overview} \label{sec:overview}
This section presents the overarching strategy behind the calculation presented in the later \secs\ref{sec:linear}, \ref{sec:nl-sidebands} and \ref{sec:cubic-coupling} and is independent of the assumptions taken in \sec\ref{sec:assumptions}. A nonlinear Schrödinger equation with cubic nonlinearity is obtained from \eqs\eqref{eq:qn-equation-intro}-\eqref{eq:parallel-nl-intro} for weak nonlinearities \cite{spatschek2013theoretische}, meaning a nonlinear term $N.L._s$ which is subordinate to the linear term in the gyrokinetic equation \eqref{eq:gk-equation}, while being non-negligible:
\begin{align}
	|N.L._s^\omega| \ \ll \ \Big|\imag \omega \frac{\es \bFs}{\Ts}\Jos \delta \phi^\omega \Big|.
\end{align}
The system of equations can then be solved perturbatively with the leading order solutions being obtained for the linear system (setting $N.L._s = 0$). The linear system is solved by finding the linear response $\delta g^{\LL,\omG}_s$ 
consistent with the potential $\delta \phi^{\omG}$ from the gyrokinetic equation \eqref{eq:gk-equation}, which is formally given by inverting the operator $\LGK$, which contains the equilibrium drifts
\begin{align}
	\delta g^{\LL,\omG}_s = \LGK^{-1} \Big\lbrace -\imag \omega \frac{\es \bFs}{\Ts}\Jos \delta \phi^\omega \Big\rbrace.
\end{align}
Inserting $\delta g^{\LL,\omG}_s$ into the quasineutrality condition yields
\begin{align}
	-e^2 n_0 \delta \phi^{\omG} \bigg( \frac{1}{\Te} + \frac{1}{\Ti}\bigg) + \sum_s \bigg\langle \es \Jos \LGK^{-1} \Big\lbrace -\imag \omG \frac{\es \bFs}{\Ts}\Jos \delta \phi^{\omG} \Big\rbrace \bigg\rangle_v = 0. \label{eq:lin-qn-eq-formal}
\end{align}
The (nontrivial) solutions of \eq\eqref{eq:lin-qn-eq-formal} determine the spatial structure of the linear GAM eigenmode and its dispersion relation, \ie the linear frequency $\omG$. Explicit expressions for the linear solutions $\delta \phi^{\LL,\omG}$, $\delta F_i^{\LL,\omG}$ and $\delta F_e^{\LL,\omG}$ are obtained (as well as their complex conjugate counterparts $\delta F_i^{\LL,-\omG^*}$, etc. which are required for the next steps). 

\begin{figure}[H]
	\def\svgwidth{.95\linewidth} 
	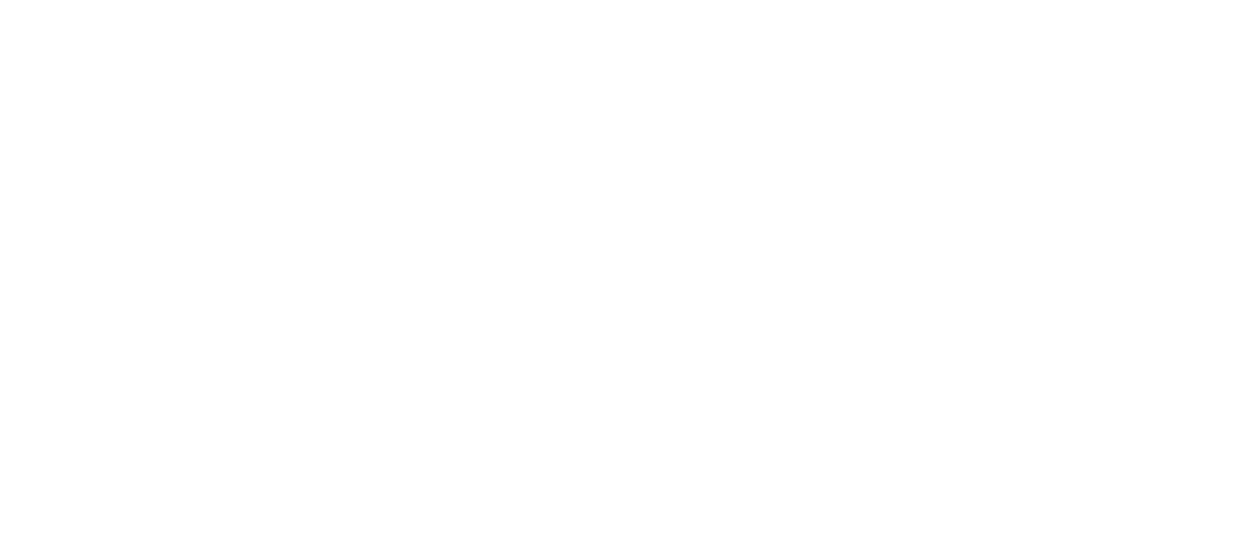
	\caption{Overview over the generation of a cubic self-interaction nonlinearity for GAMs. The linear solutions, which follow the Fourier ansatz from \eqs\eqref{eq:Fourier-component}-\eqref{eq:Fourier}, create a quadratic nonlinearity (\eq\eqref{eq:quadratic-NL-source-overview}) which couples to structures oscillating at twice the GAM frequency $\omega = 2\omG$, or do not oscillate $\omega \approx 0$. A further coupling of these nonlinear sidebands with the linear GAM structures results in a cubic nonlinearity at GAM frequency $\omG$ (\eq\eqref{eq:cubic-NL-source-overview}), enabling the self-interaction.}
	\label{fig:NLSE-coupling}
\end{figure}

By combining these linear solutions, a quadratic nonlinear source representing GAM self-interac\-tion is obtained, which is found to be incapable of immediately coupling back to the GAM system, as its frequency is twice the GAM frequency or zero and hence does not satisfy the selection rule, \ie $\omega_1 + \omega_2 \neq \omG$:
\begin{align} \label{eq:quadratic-NL-source-overview}
	N.L._s &= \big(\delta\vExB^{\omG} \cdot \vnab + \delta \dot{\calE}^{\omG} \pd_\calE + \cc \big) \big( \delta F_s^{\LL,\omG} + \cc\big) = N.L._s^{2\omG} + N.L._s^{-2\omG^*} + N.L._s^{\omega\,\approx\,0}, 
\end{align}
where
\begin{align}
	N.L._s^{2\omG}&= \big(\delta\vExB^{\omG} \cdot \vnab + \delta \dot{\calE}^{\omG} \pd_\calE\big) \delta F_s^{\LL,\omG}, \\
	N.L._s^{\omega\,\approx\,0} &= \big(\delta\vExB^{\omG} \cdot \vnab + \delta \dot{\calE}^{\omG} \pd_\calE \big) \delta F_s^{\LL,-\omG^*} + \big(\delta\vExB^{-\omG^*} \cdot \vnab + \delta \dot{\calE}^{-\omG^*} \pd_\calE \big) \delta F_s^{\LL,\omG}.
\end{align}
These quadratic nonlinear source terms excite perturbations of the potential $\delta \phi^{\omega}$ and distribution function $\dFs^{\,\omega}$ with $\omega \approx 0$ and $2 \omG$, which in the following are labeled ``nonlinear sidebands'' of the GAM. Then, by combining these quadratic nonlinear sidebands with the linear GAM solutions a cubic nonlinearity which couples to the GAM system can be constructed:
\begin{align} 
	N.L._s^{\omG}&= \Big(\delta\vExB^{2\omG} \cdot \vnab  + \delta \dot{\calE}^{2\omG} \pd_\calE \Big)\delta F_s^{-\omG^*} + \Big(\delta\vExB^{-\omG^*} \cdot \vnab  + \delta \dot{\calE}^{-\omG^*} \pd_\calE \Big)\delta F_s^{2\omG} \nonumber \\
	&\qquad + \Big(\delta\vExB^{\omega\,\approx\,0} \cdot \vnab + \delta \dot{\calE}^{\omega\,\approx\,0} \pd_\calE \Big) \delta F_s^{\omG} + \Big(\delta\vExB^{\omG} \cdot \vnab + \delta \dot{\calE}^{\omG} \pd_\calE \Big) \delta F_s^{\omega\,\approx\,0}. \label{eq:cubic-NL-source-overview}
\end{align}
The path to the cubic nonlinearity is summarized in \fig\ref{fig:NLSE-coupling}.  

By determining the nonadiabatic response to this nonlinearity
\begin{align} \label{eq:general-response-nl}
	\dgs^{\NL,\omG} = \LGK^{-1} \Big\lbrace -N.L._s^{\omG}\Big\rbrace,
\end{align}
and adding this as a perturbative correction to the linear GAM quasineutrality equation \eqref{eq:lin-qn-eq-formal}, one retrieves the NLSE from the flux-surface averaged (denoted $[..]_\psi$) terms
\begin{gather} \label{eq:overview-nl-qn-equation}
	-e^2 n_0 \big[\delta \phi^{\omG}\big]_\psi \bigg( \frac{1}{\Te} + \frac{1}{\Ti}\bigg) + \sum_s \Big[ \big\langle \es \Jos \dgs^{\LL,\omG} \big\rangle_v\Big]_\psi + \sum_s \Big[ \big\langle \es \Jos \dgs^{\NL,\omG} \big\rangle_v \Big]_\psi = 0, \\
	{\hookrightarrow\quad \imag \frac{\pd \Psi}{\pd t} - \calF \Psi + \frac{1}{2}\calG \frac{\pd^2\Psi}{\pd r^2}  + \alNL |\Psi|^2 \Psi = 0,}
\end{gather}
where $\Psi$ is the complex extension of the flux-surface averaged GAM radial electric field.

\subsection{Assumptions} \label{sec:assumptions}
Solving the electrostatic gyrokinetic system in general, by which we mean finding expressions for the inverse equilibrium operator $\LGK^{-1}$ and then determining the solutions of the quasineutrality equation, necessitates demanding operations (specifically bounce and transit averages) to take into account the geometry and orbits of the particles. These methods are by now well-documented \cite{falessi2023nonlinear} with a general expression for \eq\eqref{eq:overview-nl-qn-equation} being given in \Refr\cite{falessi2023nonlinear} (see \eq(A.3) therein).  First implications of this general formulation are elaborated upon in \app\ref{app:general-structure}, with the complete calculation being left to a separate investigation. Instead, the present work considers a specific limit of the general expressions, with the aim of an ``as simple as possible'' first explicit result in mind. Simpler methods become viable by limiting the analysis in this study to a large aspect ratio ($\veps = r / R_0 \ll 1$) tokamak with concentric circular flux-surfaces (with flat profiles in temperatures, density and safety factor), where $\calO(\veps)$-effects are neglected.

In this geometry, the fraction of barely passing and trapped particles is small, leading to the ``no-mirror-force'' or ``well-passing-particles'' approximation, which has been utilized to study GAMs in \Refrs\cite{sugama2006collisionless, SugamaErr, qiu2009collisionless, smolyakov2016dispersion} and shown to provide accurate results \cite{biancalani2017cross}. Here, the change of parallel and perpendicular velocities along the orbit is neglected as follows. The equilibrium magnetic field is given by $\vB_0(r, \theta) = \bBo h^{-1}(\he_\varphi + \veps / q\, \he_\theta)$ 
, with $h = 1 + \veps \cos\theta$, on-axis magnetic field $\bBo$, safety factor $q$, $\he_i$ denoting unit vectors and spatial coordinates ($r$, $\theta$, $\varphi$) denoting radius, poloidal angle and toroidal angle, respectively. The magnetic field strength is $|\vB_0| = \bBo/h + \calO(\veps^2/q^2)$. The parallel and perpendicular velocities are then expressed as
\begin{align}
	v_\parallel &= \hsig\sqrt{2 (\calE - \mu \bBo h^{-1})} = \hsig \sqrt{2\calE} \sqrt{1 - \Lambda h^{-1}}, \\
	v_\perp &= \sqrt{2 \calE \Lambda h^{-1}},
\end{align}
using mass-normalized kinetic energy $\calE = v^2/2$, magnetic moment $\mu = v_\perp^2/ (2B_0)$ and pitch $\Lambda =  \mu\bBo / \calE$, as well as the sign $\hsig = v_\parallel / |v_\parallel|$. These expressions are approximated to
\begin{align}
	v_\parallel &= \ub{\hsig \sqrt{2\calE} \sqrt{1 - \Lambda}}_{=\,\bv_\parallel} \bigg( 1 + \calO\bigg( \frac{\Lambda \veps}{2(1-\Lambda)}\bigg)\bigg) \approx \bv_\parallel, \label{eq:v-parallel-approx} \\
	v_\perp &= \ub{\sqrt{2\calE \Lambda}}_{=\,\bv_\perp} \big( 1 + \calO( \veps)\big) \approx \bv_\perp,
\end{align}
which effectively neglects the mirror force (and consequently barely passing and trapped particle effects). The magnetic drift without mirror force is similarly labeled $\bvvd$, and the Bessel function argument is consistently approximated as $\rLs k_r \approx \bv_\perp /\bomcs k_r$. While \eq\eqref{eq:v-parallel-approx} in principle necessitates a restriction of the velocity space such that $\Lambda \veps/2(1 - \Lambda) \ll 1$, it is assumed in the following sections that the velocity average can be performed over the full domain
\begin{align}
	\langle .. \rangle_v = 2 \pi \int_{-\infty}^{\infty}\!\!\!\!\rd\bv_\parallel \int_0^{\infty}\!\!\!\!\rd\bv_\perp \bv_\perp (..).
\end{align}
Orbit averages simplify to flux-surface averages, which when neglecting $\calO(\veps)$-effects read
\begin{align}
	[..]_\psi = \frac{1}{2\pi} \int_0^{2\pi}\!\!\!\!\rd\theta \,(..) + \calO(\veps).
\end{align}

Furthermore, a safety factor of order  $1/q^2 \ll 1$ is assumed so that resonance (Landau) effects can be neglected \cite{sugama2006collisionless,SugamaErr,qiu2009collisionless}.

The GAM radial scale is assumed to be large with respect to the thermal ion Larmor radius scale, $k_r\rTi \ll 1$, $\rTi = \vthi/\bomci$ and small with respect to the minor radius, $k_r r \gg 1$, where $k_r = |(\pd_r \delta \phi) / \delta \phi|$. Both the GAM potential and the quadratic nonlinear structures (\sec\ref{sec:nl-sidebands}) have low poloidal mode number $0 \leq |m| \leq 2$. Consequently, the dominant component of the wavevector $\vect{k} \propto (\vnab \delta \phi) / \delta \phi$ is the radial one, with $|k_\theta/k_r| = |1/r \pd_\theta \delta \phi / (\pd_r \delta \phi )| = \calO(k_r^{-1}r^{-1}) \ll 1$. As the poloidal and perpendicular component of the magnetic drift have similar order, $\bvvd \cdot \he_\theta / \bvvd \cdot \he_r = \calO(1)$, the poloidal advection of the magnetic drift ($\propto k_\theta$) can be neglected, leaving only the contribution from the radial magnetic drift associated with the geodesic curvature:
\begin{align} \label{eq:magnetic-drift-simple}
	\bvvd \cdot \vnab = \mp \ub{\frac{1}{\bomcs R_0} \bigg( \bv_\parallel^2 + \frac{\bv_\perp^2}{2}\bigg)}_{=\,\hbvds} \big( \sin\theta\,\pd_r + \calO(k_r^{-1} r^{-1})\big).
\end{align}
Here, $\bomcs = \big| \es \bBo / \ms\big|$ denotes the on-axis cyclotron frequency, and the sign accounts for the direction of ions ($-$) and electrons ($+$). For the approach chosen for the calculation of the zero-frequency nonlinear sideband in \sec\ref{sec:zero-frequency}, it is necessary to assume thin orbit widths, meaning $q k_r \rLi \ll 1$, which combined with prior assumptions yields the overall chosen ordering $1/q^4 \sim k_r^2 \rTi^2 \ll 1/q^2 \ll 1$.

As stated in \sec\ref{sec:model}, magnetic fluctuations and gradients in the profiles are neglected. The GAM frequency is assumed as $\omG \gg \bvvd \cdot \vnab, \bv_\parallel \nabla_\parallel$ for ions. Using $\omG \sim \vthi / R_0$ as obtained in \eq\eqref{eq:omGo}, the orders are explicitly $\hbvdi k_r / \omG \sim \hbvdti k_r / \omG = \calO(k_r\rLi)$, noting $\hbvdti = \langle \hbvd \bFi / n_0 \rangle_v = \vthi^2 / (\bomci R_0)$, and $\bv_\parallel / (q R_0 \omG)  \sim \vthi / (q R_0 \omG) \sim 1/q$.

\section{Linear Geodesic Acoustic Mode system} \label{sec:linear}
This section marks the start of the explicit derivation of the NLSE, which was outlined in \sec\ref{sec:overview}. Due to the weak nonlinearity assumption, first only the linear system is considered. The linear GAM eigenmode system has been solved multiple times in the limit considered in this study \cite{qiu2009collisionless,smolyakov2016dispersion, sugama2006collisionless,SugamaErr,zonca2008radial} with an overview given in \Refr\cite{conway2021GAMreview}, and readers are referred to \Refr\cite{smolyakov2016dispersion} and the attached \app\ref{app:linear-details} for further details. In the following, the details deemed crucial for the nonlinear calculation are presented. 

The linear GK equation under the chosen approximations reads
\begin{align} \label{eq:lin-gk-equation-approx}
	\ub{\Big(-\imag \omG + \frac{\bv_\parallel}{qR_0} \pd_\theta \mp \hbvds\sin\theta\,\pd_r\Big)}_{=\,\LGK} \dgs^{\LL,\omG} = -\imag \omG \frac{\es \bFs}{\Ts}\bJos \delta \phi^{\omG}.
\end{align}
The response of adiabatic electrons is given by $\dge^{\LL,\omG} = -(e \bFe /\Te) [\delta \phi^{\omG}]_\psi$. Solving perturbatively for ions \cite{qiu2009collisionless}, assuming $1 \gg 1/q \gg k_r \rLi \sim 1/q^2$ \ie $\omG \gg \bv_\parallel\nablapara, \hbvdi \pd_r$, one obtains
\begin{align}
	\dgi^{\LL,\omG} &= \frac{1}{-\imag \omG} \bigg( 1 - \frac{\imag \bv_\parallel}{q R_0 \omG}\pd_\theta - \frac{\bv_\parallel^2}{q^2 R_0^2 \omG^2}\pd_\theta^2 + \frac{\imag \hbvdi \sin\theta}{\omG}\pd_r + \frac{\imag \bv_\parallel^3}{q^3 R_0^3 \omG^3}\pd_\theta^3 + \frac{\bv_\parallel \hbvdi \sin\theta}{q R_0 \omG^2}\pd_r\pd_\theta \nonumber \\[.8em]
	&\qquad + \frac{\bv_\parallel \hbvdi \cos\theta}{q R_0 \omG^2}\pd_r + \calO(k_r^2 \rLi^2) + \calO(1/q^4)\bigg) \bigg(-\imag \omG \frac{e \bFi}{\Ti}\bJoi \delta \phi^{\omG}\bigg) \label{eq:dgi-lin-nonexplicit},
\end{align}
where terms up until the order necessary for the nonlinear calculation were listed. 

Now from the quasineutrality equation \eqref{eq:qn-equation-intro} (using $\dgi^{\LL,\omG}$ and $\dge^{\LL,\omG}$) a solution for the GAM eigenmode potential structure $\delta \phi^{\omG}$ and frequency $\omG$ can be obtained by splitting the GAM potential into its poloidal harmonics, where it turns out to be beneficial to use a sinusoidal decomposition
\begin{align}
	\delta \phi^{\omG} = [\delta \phi^{\omG}]_\psi + \sum_{m\,=\,1}^{\infty}\delta \hat{\phi}^{\omG}_{\text{c}m} \,\cos m \theta + \sum_{m\,=\,1}^{\infty}\delta \hat{\phi}^{\omG}_{\text{s}m} \, \sin m \theta,
\end{align}
where the flux-surface averaged ($m=0$) potential $[\delta \phi^{\omG}]_\psi$ is assumed to be the leading order component. It can be shown that coupling between the neighboring poloidal harmonics $m, m+1$ in the quasineutrality equation is enabled by the radial magnetic drift contribution $\hbvdi k_r/\omG$ with order $\calO(k_r \rLi)$. Thus the amplitude of the $m \neq 0$ sinusoidal sidebands (either $\sin m\theta$ or $\cos m\theta$) drops off as $\delta \hat{\phi}^{\omG}_{\text{s}m/\text{c}m}/ [\delta \phi^{\omG}]_\psi = \calO\big( (k_r \rTi)^{|m|}\big)$, where $\rTi = \vthi/\bomci$. The poloidal decomposition of $\delta \phi^{\omG}$ is then truncated at the desired level of accuracy. A lowest order solution $\omGo$ is obtained at order $\calO(k_r^2\rTi^2)$ in the quasineutrality equation. The desired linear dispersive corrections appear at order $\calO(k_r^4 \rTi^4)$, necessitating $m \leq 2$ as both the coupling to and from $[\delta \phi^{\omG}] \leftrightarrow \delta \hat{\phi}_\text{c2/s2}^{\omG}$ yield an order $\calO(k_r^2 \rTi^2)$ \cite{smolyakov2016dispersion}.

By splitting the terms of the quasineutrality equation similarly into sinusoidal harmonics up to  $m \leq 2$, an algebraic system of 5 equations with unknown $\delta \hat{\phi}^{\omG}_{\text{c}m}$, $\delta \hat{\phi}^{\omG}_{\text{s}m}$ is retrieved, which can be written in matrix notation, 
\begin{align}
	M \cdot \big([\delta \phi^{\omG}]_\psi, \, \delta \hat{\phi}^{\omG}_{\text{c}1}, \, \delta \hat{\phi}^{\omG}_{\text{s}1}, \, \delta \hat{\phi}^{\omG}_{\text{c}2}, \,  \delta \hat{\phi}^{\omG}_{\text{s}2} \big) = 0,	
\end{align}
where $M \in \mathbb{C}^{5\times5}$ is a sparse matrix whose columns and rows can be rearranged to reveal that specific components of the GAM potential are linearly independent:
\begin{align} \label{eq:linear-independent}
	\begin{pmatrix}
		M_{\text{A}} & 0 \\[\matrixDistance]
		0 & M_{\text{B}}
	\end{pmatrix} &\cdot 
	\begin{pmatrix}
		\delta \phi^{\omG}_{\text{A}} \\[\matrixDistance]
		\delta \phi^{\omG}_{\text{B}} 
	\end{pmatrix} = 0, \\
	\delta \phi^{\omG}_{\text{A}} &= \big([\delta \phi^{\omG}]_\psi, \, \delta \hat{\phi}^{\omG}_{\text{s}1}, \, \delta \hat{\phi}^{\omG}_{\text{c}2}\big)^\TT,\\
	\delta \phi^{\omG}_{\text{B}} &= \big(\delta \hat{\phi}^{\omG}_{\text{c}1}, \, \delta \hat{\phi}^{\omG}_{\text{s}2}\big)^\TT.
\end{align}
The second branch ``B'' can be disregarded as it has no relation to the $m=0$ potential perturbation of interest, and one may assume
\begin{align}
	\delta \hat{\phi}^{\omG}_{\text{c}1} = \delta \hat{\phi}^{\omG}_{\text{s}2} = 0.
\end{align}
By solving the $m\neq 0$ equations of branch $M_\text{A} \cdot \delta \phi^{\omG}_\text{A} = 0$, one obtains the relations between the $m\neq 0$ sidebands and the flux-surface averaged potential
\begin{align}
	\delta \hat{\phi}^{\omG}_{\text{s}1} \sin\theta \,&= \bigg( \frac{\imag \tau_e \hbvdti}{\omG} + \frac{\imag (\tau_e + \tau_e^2/2) \hbvdti \vthi^2}{q^2R_0^2\omG^3} + \calO(k_r^2\rTi^2) + \calO(1/q^4) \bigg)\sin\theta\frac{\pd}{\pd r} [\delta \phi^{\omG}]_\psi, \label{eq:phi-s1} \\
	\delta \hat{\phi}^{\omG}_{\text{c}2} \cos2\theta &= \bigg(\frac{\hbvdti^2}{\omG^2} \frac{\tau_e}{2} \bigg(\frac{7}{4} + \tau_e\bigg)  + \calO(k_r^2\rTi^2) + \calO(1/q^2)\bigg)\cos2\theta \frac{\pd^2}{\pd r^2}[\delta \phi^{\omG}]_\psi, \label{eq:phi-c2}
\end{align}
where $\hbvdti = \langle \bFi \hbvdi /n_0\rangle_v = \vthi^2/(\bomci R_0)$ and $\tau_e = T_e / T_i$. Inserting the lowest order of \eq\eqref{eq:phi-s1} in the $m=0$ terms of the quasineutrality equation \eqref{eq:linear-independent}, one obtains at the leading order
\begin{align}
	&\pd_r\Bigg(\frac{e^2 n_0}{\Ti} \bigg( 1 - \frac{\omGo^2}{\omG^2} + \calO(1/q^2) + \ \calO(k_r^2 \rTi^2) \bigg) \frac{1}{2}\rTi^2\pd_r[\delta \phi^{\omG}]_\psi \Bigg) = 0, \label{eq:lin-qn-lowestorder} \\
	&\hspace{7em} \omGo^2 = \frac{\vthi^2}{R_0^2} \bigg(\frac{7}{4} + \tau_e\bigg), \label{eq:omGo}
\end{align}
noting that terms of order $\calO(1)$ have annihilated, leaving the $\calO(k_r^2\rTi^2)$ terms\footnote{Listed in the order shown within the parenthesis, the obtained $\calO(k_r^2\rTi^2)$ terms in \eq\eqref{eq:lin-qn-lowestorder} stem from: the first order Bessel function correction $\bJoi^2 \approx 1 + \rLi^2 \pd_r^2/2$, the 2nd order magnetic drift correction in the linear solution $\dgi^{\LL,\omG}$, $\hbvdi^2/\omG^2 \sin^2\theta \,\pd_r^2$  (shown in \app\ref{app:linear-details}), where $\langle \hbvdi^2 \bFi / n_0 \rangle_v = 7/4 \,\hbvdti^2 = 7/4 \,\vthi^4/(\bomci^2 R_0^2)$, and from the $\sin\theta$-potential component in \eq\eqref{eq:phi-s1} coupling to the $m=0$ component via a first order magnetic drift correction, noting separate velocity averaging  yielding $\tau_e \hbvdti^2$.} at lowest order. It will be convenient for the retrieval of the NLSE in \sec\ref{sec:NLSE} to place one of the radial derivatives $\pd_r$ outside as seen in \eq\eqref{eq:lin-qn-lowestorder}, which is possible as negligible gradients in temperature and density are assumed.

Continuing perturbatively utilizing $\omG\approx \omGo$ and \eq\eqref{eq:phi-c2}, the higher order corrections yield the linear GAM dispersion relation
\begin{align}
	&\pd_r \Bigg(\frac{e^2 n_0}{\Ti} \bigg( 1 - \frac{\omGo^2}{\omG^2}\Big(1  + \frac{1}{q^2} D_{1,q} - \frac{1}{2}D_{1,k}\rTi^2\pd_r^2 + \frac{1}{q^4}D_{2,q} + \calO(1/q^6)  \nonumber \\
	&\hspace{10em} + \calO(k_r^2 \rTi^2/q^2)  + \calO(k_r^4 \rTi^4) \Big) \bigg) \frac{1}{2}\rTi^2\pd_r[\delta \phi^{\omG}]_\psi\Bigg) = 0, \label{eq:linear-qn-m0}
\end{align}
where
\begin{align}
	D_{1,q} &= \frac{\frac{23}{8} + 2 \tau_e + \frac{1}{2}\tau_e^2}{\big(\frac{7}{4} + \tau_e\big)^2}, \nonumber \\
	D_{1,k} &= \frac{3}{4} - \frac{\frac{13}{4} + 3 \tau_e + \tau_e^2}{\frac{7}{4} + \tau_e} + \frac{\frac{747}{32} + \frac{481}{32} \tau_e + \frac{35}{8}\tau_e^2 + \frac{1}{2}\tau_e^3}{\big(\frac{7}{4} + \tau_e\big)^2}, \nonumber \\
	D_{2,q} &= \frac{\frac{141}{16} + \frac{11}{2}\tau_e + \frac{7}{4}\tau_e^2 + \frac{1}{2}\tau_e^3}{\big(\frac{7}{4} + \tau_e\big)^3} +  \frac{\big(\frac{23}{8} + 2 \tau_e + \frac{1}{2}\tau_e^2\big)^2}{\big(\frac{7}{4} + \tau_e\big)^4}.
\end{align}
Writing $\pd_r [\delta \phi^{\omG}]_\psi = \imag k_r [\delta \phi^{\omG}]_\psi$, the GAM frequency is given by
\begin{align}
	\omG^2 = \omGo^2 \Big(1  + \frac{1}{q^2} D_{1,q} + \frac{1}{2}D_{1,k}k_r^2\rTi^2 + \frac{1}{q^4}D_{2,q} + \calO(1/q^6) + \calO(k_r^4 \rTi^4)\Big), \label{eq:omG-square-lin}
\end{align}
in accordance with previous derivations\footnote{For example, \eq\eqref{eq:omG-square-lin} reduces to \eq(32) of \Refr\cite{smolyakov2016dispersion} when taking the approximation $q\rightarrow\infty$ chosen there. When neglecting $\calO(k_r^2\rTi^2)$ and $\calO(1/q^4)$-terms, \eq\eqref{eq:omG-square-lin} coincides with \eq(2.9) of \Refr\cite{sugama2006collisionless}. The approximated \eq\eqref{eq:lin-disp-rel} matches \eq(10) of \Refr\cite{qiu2009collisionless}, including both $\calO(k_r^2\rTi^2)$ and $\calO(1/q^2)$ corrections.}. Using $\sqrt{1 + x} \approx 1 + x/2 - x^2/8$, the dispersion relation can be approximated as
\begin{align}
	\omG &\approx \calF + \frac{1}{2}\calG k_r^2, \label{eq:lin-disp-rel} \\
	\text{where}\quad \calF &= \omGo \bigg(1 + \frac{D_{1,q}}{2q^2} + \frac{D_{2,q} - D_{1,q}^2/4}{2q^4}\bigg), \label{eq:F} \\
	\text{and}\quad \calG &= \frac{1}{2} \omGo D_{1,k}\rTi^2. \label{eq:G}
\end{align}
Note that for the sake of consistency in the chosen ordering $1 \gg 1/q \gg k_r \rLi \sim 1/q^2$, terms of order $\calO(1/q^4)$ are included. However, these terms do not yield significant changes to the frequency, noting for $\tau_e = T_e / T_i = 5.45, q = 3$ that $D_{1,q}/(2q^2) \approx 3\,\%$, while $(D_{2,q}-D_{1,q}^2/4)/(2q^4) \approx 0.4\,\%$. \Eq\eqref{eq:lin-disp-rel} coincides with the dispersion relation of the linear Schrödinger equation, noting $\pd_t = -\imag \omG$, $\pd_r = \imag k_r$
\begin{align}
	\imag \frac{\pd\Psi}{\pd t} = \calF \Psi - \frac{1}{2}\calG \frac{\pd^2\Psi}{\pd r^2}.
\end{align}
Here, $\Psi$ is a complex function which in the linear case can represent different things. From the way the derivative has been arranged in \eq\eqref{eq:linear-qn-m0} it seems appropriate that $\Psi$ should represent the Fourier component $[\delta E_r^{\omG}]_\psi = - \pd_r [\delta \phi^{\omG}]_\psi$ of the radial electric field (as defined in \eqs\eqref{eq:Fourier-component}-\eqref{eq:Fourier}). As a consequence, the real part $\Rea\lbrace \Psi \rbrace \propto [\delta E_r]_\psi$ represents the observable (real valued) radial electric field. However, if the radial derivative is pulled inward, $\Psi$ could potentially also represent $\pd_r^2[\delta \phi^{\omG}]_\psi$, which in the linear case yields an equivalent description of the GAM dynamics. When nonlinear effects are included, it is found that associating $\Psi$ with the radial electric field $[\delta E_r]_\psi$ is more convenient, as will be discussed in \sec\ref{sec:NLSE}.


Lastly, an explicit expression for the linear perturbation of the ion gyrocenter distribution $\dFi^{\LL,\omG}$ can be given using \eq\eqref{eq:dgi-lin-nonexplicit} and the obtained GAM potential structure $\delta \phi^{\omG} = [\delta \phi^{\omG}]_\psi + \delta \hat{\phi}^{\omG}_\text{s1}\sin\theta + \delta \hat{\phi}^{\omG}_\text{c2}\cos2\theta + \calO(k_r^3\rTi^3)$ (\eqs\eqref{eq:phi-s1} and \eqref{eq:phi-c2})
\begin{align}
	\dFi^{\LL,\omG} &= -\frac{e\bFi}{\Ti}  \bJoi \delta \phi^{\omG} + \dgi^{\LL,\omG} \\
	&= \frac{e\bFi}{\Ti} \bigg( \frac{\imag \hbvdi}{\omG}\sin\theta \pd_r + \frac{\bv_\parallel (\tau_e\hbvdti + \hbvdi)}{q R_0\omG^2}\cos\theta \pd_r + \calO(k_r^2\rLi^2) + \calO(k_r\rTi/q^2))\bigg)[\delta \phi^{\omG}]_\psi. \label{eq:dFi-lin}
\end{align}
Here, the first term captures the well-known up-down-antisymmetric ($\propto\sin\theta$) structure of the density.

\section{Quadratic nonlinear sidebands} \label{sec:nl-sidebands}
Following the outline presented in \sec\ref{sec:overview}, this section presents how the GAM, via its nonlinear self-interaction, generates perturbations at zero frequency and at twice the GAM frequency. In the following these are referred to as nonlinear GAM sidebands. The underlying physical picture is that of a driven system. 

The linear structures derived in \sec\ref{sec:linear} undergo a quadratic self-coupling represented by the nonlinear source $N.L._s^{\omega}$, where $\omega = \omZ \approx 0$ or $\omega = 2\omega_G$ (see \eq\eqref{eq:quadratic-NL-source-overview}). As a simple first example (which turns out to be accurate for $\omega = 2\omG$), the GAM potential induces an $\vE\times\vB$-flow $\delta\vExB$. In the linear case this advects only the equilibrium distribution $\bFs$. However, in the nonlinear picture also the perturbed distribution $\dFs \propto \sin\theta$ (for ions given in \eq\eqref{eq:dFi-lin}) is advected, creating a corresponding $\propto \cos\theta$ nonlinear source of particles. This leads to a nonlinear change to the distribution function, captured (to leading order) by $\dgs^{\NL,\omega} \propto \cos\theta$. Its charge density $\langle \es \bJos \dgs^{\NL,\omega}\rangle_v$ is in general nonzero and would, on its own, violate quasineutrality. The plasma therefore responds by setting up a potential $\delta\phi^{\omega}$ whose linear response exactly cancels this nonlinear charge density \cite{falessi2023nonlinear}. 

Before beginning the calculation of the specific structure of the nonlinear sidebands, two topics are briefly discussed. First, due to the fact that electrons are treated adiabatically, it can be shown (see \app\ref{app:nonlinear-adiabatic-electrons}) that the corresponding nonlinear nonadiabatic electron response will be zero, $\dge^{\NL,\omega} = 0$, for all modes considered in this study ($\omega = 0$, $\omG$ and $2\omG$). Second, since $\calO(\veps)$-effects are neglected, the parallel nonlinearity is in principle fully negligible in calculations, since it can be shown (see \Refr\cite{zhang2009} or \app\ref{app:parallel-nonlin}) that
\begin{align}
	\frac{N.L._{\parallel,i}}{N.L._{\perp,i}} = \frac{(\delta \dot{\calE}^{\omG} + \cc)\pd_\calE (\dFi^{\omG}+\cc)}{(\delta \vExB^{\omG} + \cc)\vnab (\dFi^{\omG}+\cc)} = \calO(\veps).
\end{align}
However, due to a cancellation between the parallel and perpendicular nonlinearity reported in \Refr\cite{zhang2009} (see also \Refr\cite{falessi2023nonlinear}, appendix A.3 therein, and \app\ref{app:nonlinear-cancellation} here), a consistent approximation to $\calO(\veps)$ is strictly necessary for the remaining calculation.

\subsection{Quadratic GAM self-interaction source} \label{sec:quadratic-nl-source}
Using the linear GAM potential $\delta \phi^{\omG} = [\delta \phi^{\omG}]_\psi + \calO(k_r \rTi)$ as obtained in \sec\ref{sec:linear}, \eqs\eqref{eq:phi-s1} and \eqref{eq:phi-c2}, the dominant $\vE \times \vB$-drift (\eq\eqref{eq:perpendicular-nl-intro}) is poloidal
\begin{align} \label{eq:poloidal-GAM-ExB}
	\delta \vExB^{\omGi}\cdot\vnab = \frac{1}{r\bBo}\pd_r [\delta \phi^{\omGi}]_\psi \pd_\theta + \calO(k_r \rTi [\delta \phi^{\omGi}]_\psi),
\end{align}
Here, the label $\omGi \in \lbrace\omG, -\omG^*\rbrace$ represents either Fourier component (see \eq\eqref{eq:Fourier}), and similarly below $\omGii \in \lbrace\omG, -\omG^*\rbrace$. 
With $\dFi^{\omG}$ given in \eq\eqref{eq:dFi-lin}, one finds the following two relevant contributions to the nonlinear source:
\begin{align}
	N.L._i^{\omGi + \omGii} &= N.L._{\perp,i}^{\omGi + \omGii} + \calO(\veps) = \delta \dot{\theta}^{\omGi} \pd_\theta \dFi^{\omGii} + \calO(k_r\rTi) + \calO(\veps) \nonumber \\[.6em]
	&\hspace{-4em}= \frac{1}{r\bBo} \frac{e\bFi}{\Ti} \bigg( \frac{\imag \hbvdi}{\omGii}\cos\theta - \frac{\bv_\parallel(\tau_e\hbvdti + \hbvdi)}{q R_0 \omGii^2} \sin\theta  + \calO(k_r\rTi) + \calO(1/q^2)\bigg) \pd_r[\delta \phi^{\omGi}]_\psi  \pd_r[\delta \phi^{\omGii}]_\psi, \label{eq:quadratic-nl-source}
\end{align}
where $\delta \dot{\theta}^{\omGi} = \delta \vExB^{\omGi}\cdot\vnab\theta$ denotes the contravariant poloidal component of $\delta \vExB^{\omGi}$. The leading order expression $\propto\cos\theta$ in the above source has been utilized in \Refrs\cite{zhang2009,chen2014nonlinear,falessi2023nonlinear,ren2020excitation} and is the term qualitatively outlined in the initial paragraph of \sec\ref{sec:nl-sidebands}. The second term in \eq\eqref{eq:quadratic-nl-source} will yield the dominant contribution to the zero-frequency sideband in our context, as shown in \sec\ref{sec:zero-frequency}. Higher order $\calO(1/q^2)$-corrections to the nonlinear coupling are neglected for simplicity, and while not immediately obvious, it can be shown that first order $\calO(k_r\rTi)$ corrections are irrelevant to the remaining calculation\footnote{In the cubic coupling outlined in \sec\ref{sec:cubic-qn-equation}, it becomes apparent that the final result is obtained via a channel at order $\calO(k_r\rTi)$. As a consequence, the $\calO(k_r\rTi)$-corrections along the whole nonlinear calculation need to be considered. For the $\calO(k_r\rTi)$-corrections in the quadratic sidebands, it can be shown that they lead to terms with poloidal structure $\propto \sin2\theta$. Together with the considerations of \app\ref{app:leading-order-cubic-coupling}, it becomes clear that such terms yield a third order $\calO(k_r^3 \rTi^3)$-correction to the nonlinearity, and hence may be neglected.}.

\subsection{Second harmonic sideband} \label{sec:second-harmonic}
The excitation of a nonlinear structure with twice the GAM frequency has been studied in \Refr\cite{zhang2009}, which found that coupling to the flux-surface averaged component of the 2nd harmonic potential $[\delta \phi^{2\omG}]_\psi$ is suppressed by a cancellation with the parallel nonlinearity. This is explained by a general cancellation theorem discussed in \app\ref{app:nonlinear-cancellation}\footnote{Note that the nonlinear source in \eq\eqref{eq:quadratic-nl-source} at leading order contains the poloidal component of the perpendicular nonlinearity, which is the component undergoing cancellation in the appendix.}.

The generation of poloidally varying components of the potential is not forbidden by this theorem, 
and is discussed in the following. Consider the solution of the nonlinear gyrokinetic equation \eqref{eq:gk-equation} for ions at 2nd harmonic frequency, which due to linearity of the left-hand side operator $\LGK$ can be written as two separate equations for convenience
\begin{align}
	\Big(-\imag (2\omG) + \frac{\bv_\parallel}{qR_0} \pd_\theta + \hbvdi\sin\theta\,\pd_r\Big) \dgi^{\LL,2\omG} &= -\imag (2\omG) \frac{e \bFi}{\Ti}\bJoi \delta \phi^{2\omG}, \\
	\Big(-\imag (2\omG) + \frac{\bv_\parallel}{qR_0} \pd_\theta + \hbvdi\sin\theta\,\pd_r\Big) \dgi^{\NL,2\omG} &= -N.L._i^{2\omG}.
\end{align}
Above, the nonadiabatic ion response has been split as $\dgi^{2\omG} = \dgi^{\LL,2\omG} + \dgi^{\NL,2\omG}$. In the nonlinear term, $\omGi = \omGii = \omG$ is used in \eq\eqref{eq:quadratic-nl-source} to satisfy the selection rule $\omGi + \omGii = 2\omG$. Since the frequency $\omega = 2 \omG$ fulfills the same assumption $\omega \gg \bv_\parallel\nablapara, \hbvdi \pd_r$ that has been used in the linear GAM derivation, the inverse operator $\LGK^{-1}$ is given by the same solution presented in \eq\eqref{eq:dgi-lin-nonexplicit}, which to leading order reads \cite{zhang2009}:
\begin{align}
	\dgi^{\LL,2\omG} &= \frac{1}{-\imag 2\omG} \bigg( 1 + \calO(\hsig/q) + \calO(k_r \rLi) \bigg) \bigg(-\imag (2\omG) \frac{e \bFi}{\Ti}\bJoi \delta \phi^{2\omG}\bigg), \label{eq:dgi-lin-SGAM} \\
	\dgi^{\NL,2\omG} &= \frac{1}{-\imag 2\omG}  \bigg( 1 + \calO(\hsig/q) + \calO(k_r \rLi) \bigg) (-N.L._i^{2\omG}), \label{eq:dgi-NL-SGAM}
\end{align}
where $\hsig = \bv_\parallel / |\bv_\parallel|$. Using adiabatic electrons, noting $\dge^{\LL,2\omG} = -(e\bFe/\Te)[\delta\phi^{2\omG}]_\psi$ and $\dge^{\NL,2\omG} = 0$, the quasineutrality condition \eqref{eq:qn-equation-intro} can be considered, where the linear terms are collected on the left and nonlinear term $\dgi^{\NL,2\omG}$ on the right-hand side
\begin{align}
	- \frac{e^2 n_0}{\Te} \Big(\delta \phi^{2\omG}-[\delta \phi^{2\omG}]_\psi\Big) -\frac{e^2 n_0}{\Ti} \delta \phi^{2\omG} + \langle e \bJoi \dgi^{\LL,2\omG} \rangle_v = -\langle e \bJoi \dgi^{\NL,2\omG} \rangle_v. \label{eq:qn-eq-SGAM-1}
\end{align}
To leading order $\bJoi = 1 + \calO(k_r^2\rLi^2)$ and the right-hand side yields, using \eqs\eqref{eq:quadratic-nl-source} and \eqref{eq:dgi-NL-SGAM} and noting $\langle \bFi \hbvdi / n_0 \rangle_v = \hbvdti = \vthi^2/(\bomci R_0)$
\begin{align}
	-\langle e \bJoi \dgi^{\NL,2\omG} \rangle_v = -\frac{1}{r\bBo} \frac{e^2 n_0}{\Ti} \frac{\hbvdti}{2\omG^2} \cos\theta \big(\pd_r[\delta \phi^{\omG}]_\psi\big)^2. \label{eq:dgi-NL-SGAM-vel-av}
\end{align}
This nonlinear charge density is compensated in the quasineutrality equation by the linear terms, which consequently are $\propto \cos\theta$ to match the poloidal structure. To select only the $\cos\theta$-components, the projection $[2\cos\theta (..)]_\psi$ is used, where in our limit $[..]_\psi \approx (2\pi)^{-1} \int_0^{2\pi}\!\!\rd\theta(..)$ (see \sec\ref{sec:assumptions}). One obtains from \eq\eqref{eq:qn-eq-SGAM-1}
\begin{align} \label{eq:qn-equation-SGAM}
	&\Bigg[ 2\cos\theta \bigg( - \frac{e^2 n_0}{\Te} \Big(\delta \phi^{2\omG}-[\delta \phi^{2\omG}]_\psi\Big) -\frac{e^2 n_0}{\Ti} \delta \phi^{2\omG} + \langle e \bJoi \dgi^{\LL,2\omG} \rangle_v \bigg)\Bigg]_\psi \nonumber \\
	&= -\frac{e^2 n_0}{\Te}\delta \hat{\phi}^{2\omG}_{\text{c}1} + \calO(1/q^2\, \delta \hat{\phi}^{2\omG}_{\text{c}1}) + \calO(k_r\rTi \delta \hat{\phi}^{2\omG}_{\text{s}2}), 
\end{align}
where the 2nd harmonic potential was split into sinusoidal harmonics, $\delta \phi^{2\omG} = [\delta \phi^{2\omG}]_\psi + \delta \hat{\phi}^{2\omG}_\text{c1}\cos\theta + \delta \hat{\phi}^{2\omG}_\text{s1}\sin\theta + \dots$, and it is noted that the adiabatic ion response has canceled the leading order linear nonadiabatic ion response $\dgi^{\LL,2\omG}$, given in \eq\eqref{eq:dgi-lin-SGAM}. Thus the nonlinearly generated $\cos\theta$-component of the 2nd harmonic potential is
\begin{align}
	\delta \hat{\phi}^{2\omG}_{\text{c}1} \cos\theta = \frac{1}{r\bBo} \frac{\tau_e \hbvdti}{2\omG^2} \cos\theta \big(\pd_r[\delta \phi^{\omG}]_\psi\big)^2 + \calO(1/q^2). \label{eq:pot-SGAM}
\end{align}
Lastly, we report the perturbed ion gyrocenter distribution function, where the linear terms cancel at leading order and hence the lowest order contribution stems from $\dgi^{\NL,2\omG}$ using \eq\eqref{eq:quadratic-nl-source} \cite{zhang2009}
\begin{align}
	\dFi^{2\omG} &= \dgi^{\NL,2\omG} + \calO(\hsig/q) + \calO(k_r \rLi) \nonumber \\
	& \approx \frac{1}{r\bBo} \frac{e\bFi}{\Ti} \frac{\hbvdi}{2\omG^2}\cos\theta \big(\pd_r[\delta \phi^{\omGi}]_\psi\big)^2 . \label{eq:dFi-SGAM}
\end{align}
The derived structures $\delta \hat{\phi}^{2\omG}$ (\eq\eqref{eq:pot-SGAM}) and $\dFi^{2\omG}$ (\eq\eqref{eq:dFi-SGAM}) are compared to gyrokinetic simulations in \sec\ref{sec:sim-sidebands}, showing excellent agreement.

\subsection{Zero-frequency sideband} \label{sec:zero-frequency}
At real frequency $\omZR \approx 0$, previous studies \cite{chen2014nonlinear,falessi2023nonlinear,ren2020excitation} have specifically considered the coupling of GAMs to zero-frequency zonal flows and their characteristic flux-surface averaged potential $[\delta \phi^{\omZR\,\approx\,0}]_\psi$. The leading order coupling was shown to be enabled by first order FOW effects with the shift operator $\imag Q \propto v_\parallel$ (defined below in \eq\eqref{eq:shift-operator-general}). The quasineutrality equation then yields a velocity averaged expression of the form $\sim \langle \imag Q \bFi\rangle_v$ \cite{chen2014nonlinear}. Hence a contribution in the equilibrium $\bFi$ which is asymmetric in $v_\parallel$ is required to yield a nonzero coupling, which is not the case for the background Maxwellian considered here. 

While higher order FOW effects, as \eg discussed in \Refr\cite{ren2020excitation}, may lead to finite contributions for a coupling to the $m=0$ potential, for this calculation we will target $m\neq 0$-structures that may be excited. The reason for considering poloidally varying potentials is shown in \app\ref{app:leading-order-cubic-coupling}, which is that for the cubic coupling to the GAM, $\cos\theta$-structures in the quadratic nonlinear sidebands lead to the strongest contributions.

To solve the gyrokinetic system in the considered limit $\omZ = \omZR + \imag\gammaZ \ll (\vv_\parallel + \vvd)\cdot \vnab$, which is different from the previous GAM / 2nd harmonic calculation in \secs\ref{sec:linear} and \ref{sec:second-harmonic}, a convenient tool used in \Refr\cite{rosenbluth1998} (and also \Refrs\cite{sugama2006collisionless, chen2014nonlinear, falessi2023nonlinear, ren2020excitation}) is utilized -- the orbit-shift operator $e^{\imag Q}$. It is defined such that 
\begin{align} \label{eq:shift-operator-general}
	v_\parallel\nablapara \Big(e^{-\imag Q}(\dgi)\Big) = e^{-\imag Q} \Big(\big(v_\parallel\nablapara(-\imag Q)\big)\dgi + v_\parallel\nablapara\dgi\Big) = e^{-\imag Q} \Big(-\vdr \pd_r\dgi + v_\parallel\nablapara\dgi\Big),
\end{align}
and as a consequence one can simplify the gyrokinetic equation \eqref{eq:gk-equation} with the transformation $\dgi = e^{-\imag Q_i}\dgBi$ to obtain the gyrokinetic equation in the ``drift-orbit center'' frame (while neglecting $v_{\text{d}\theta}$ as discussed in \sec\ref{sec:assumptions}):
\begin{align}
	\Big(-\imag \omZ + v_\parallel\nablapara\Big) \dgBi^{\omZ} = \frac{e \bFi}{\Ti}\Joi e^{\imag Q_i}(-\imag \omZ) \delta \phi^{\omZ} - e^{\imag Q_i} N.L._i^{\omZ}.
\end{align}
In the no-mirror-force limit, the orbit-shift operator simplifies to \cite{sugama2006collisionless,falessi2023nonlinear}\footnote{In \Refr\cite{sugama2006collisionless}, $\imag\Qi$ is labeled $\imag k_r \hat{\delta}\cos\theta$ and defined below \eq(2.2). In \Refr\cite{falessi2023nonlinear} $\imag\Qi$ is provided in \eq(A.5) with a poloidally constant contribution $\imag \bQi$ which can be neglected due to the expressions containing both a shift forward and backward, $e^{-\imag(\Qi + \bQi)} [e^{\imag (\Qi + \bQi)}(..)]_\psi = e^{-\imag\Qi} [e^{\imag \Qi}(..)]_\psi$.}
\begin{align}
	\imag \Qi \approx \frac{\hbvdi}{\bv_\parallel/(q R_0)} \cos\theta \pd_r = \frac{\bv_\parallel^2 + \bv_\perp^2/2}{\bv_\parallel} \frac{q}{\bomci} \cos\theta \pd_r.
\end{align}
This approximate expression requires special attention when taking the velocity average near $\bv_\parallel \rightarrow 0$, as $\imag \Qi\rightarrow \infty$ when $\bv_\perp \neq 0$, \ie in the part of velocity space where trapped and barely passing particles would be. For GAMs, it can be shown that these divergences resolve in a benign manner (see \sec4 of \Refr\cite{smolyakov2016dispersion}), which to the best of the authors' knowledge is not possible to show for zero-frequency structures. The divergence needs to be accounted for by either restricting the velocity space by more precisely enforcing a well-passing-particles approximation (taking $\Lambda \veps/2(1 - \Lambda) \ll 1$ as required in \eq\eqref{eq:v-parallel-approx}, where $\Lambda = \mu \bBo/\calE$), or by reincluding the mirror force, which requires bounce/transit averaging. For the following paragraphs, the former approach is assumed when required by the expressions. Within this well-passing-particle approximation, the leading order result is found to be independent of the explicit expression of the orbit-shift operator $\imag \Qi$, and hence is a regular analytical expression which can be evaluated without restrictions.

It should be noted, however, that this result does not establish the negligibility of the trapped- and barely passing-particle contributions in a general toroidal geometry. A consistent treatment using the latter approach, \ie retaining the mirror force and employing the general bounce- / transit-averaged gyrokinetic response discussed in \app\ref{app:general-structure}. This extension is beyond the scope of the present work.

The shifted gyrokinetic equation can be solved by splitting all terms into Fourier harmonics $e^{\imag \hsig l \theta}$ in the poloidal angle, where $\hsig = \bv_\parallel/|\bv_\parallel|$. After solving for each harmonic one can transform back via summation over these harmonics labeled $l$. The gyrocenter frame is reattained via $e^{-\imag \Qi}$, yielding the following results \cite{falessi2023nonlinear}\footnote{See specifically \eqs(38)-(41) therein, noting that $\vthc = \hsig \theta$ and $\ombi = |\bv_\parallel|/(qR_0)$ in the no-mirror-force limit as detailed in appendix A.1 of \Refr\cite{falessi2023nonlinear}.}
\begin{align}
	\dgi^{\LL,\omZ} &= \sum_{l\,=\,-\infty}^{\infty} \frac{\omZ}{\omZ - l |\bv_\parallel| / (q R_0)}e^{-\imag \Qi + \imag \hsig l \theta} \bigg[ e^{\imag \Qi - \imag l \hsig \theta} \frac{e \bFi}{\Ti} \bJoi \delta \phi^{\omZ} \bigg]_\psi, \label{eq:dgi-lin-zerofreq} \\
	\dgi^{\NL,\omZ} &= \sum_{l\,=\,-\infty}^{\infty} \frac{\imag}{\omZ - l |\bv_\parallel| / (q R_0)}e^{-\imag \Qi + \imag l \hsig \theta} \bigg[ e^{\imag \Qi - \imag l \hsig \theta} (- N.L._i^{\omZ}) \bigg]_\psi. \label{eq:dgi-nl-zerofreq}
\end{align}

At first glance, one might expect that the leading order contribution should stem from the $l=0$ term, as in the denominator $\omZ \ll |\bv_\parallel|/(q R_0)$. This term, which corresponds to the flux-surface averaged component of the shifted distribution function, $[\dgBi^{\NL,\omZ}]_\psi$, has been the focus of previous calculations \cite{rosenbluth1998,chen2014nonlinear,ren2020excitation}. However, as discussed in detail in \app\ref{app:zero-frequency-nl-sideband-l0}, in the context of our study it is found that this term does not yield the leading order contribution due to necessitating 2nd order FOW effects and having a cancellation within the nonlinear source.

Instead of the usually studied $l=0$ component, now the $l=\pm1$-components of \eq\eqref{eq:dgi-nl-zerofreq} are considered, where one can immediately approximate $\omZ \ll \bv_\parallel/(qR_0)$:
\begin{align} \label{eq:l=1-first-eq}
	\dgi^{\NL,\omZ}\Big|_{l\,=\,\pm 1} &= \frac{\imag}{-|\bv_\parallel|/(q R_0)} \bigg( e^{-\imag \Qi + \imag \hsig \theta} \bigg[ e^{\imag \Qi - \imag \hsig \theta} (- N.L._i^{\omZ}) \bigg]_\psi \! - e^{-\imag \Qi - \imag \hsig \theta}\bigg[ e^{\imag \Qi + \imag \hsig \theta} (- N.L._i^{\omZ}) \bigg]_\psi\bigg).
\end{align}
The leading order contribution is obtained by approximating $e^{\pm\imag\Qi} = 1 + \calO(q \rLi k_r)$. For the resulting expression, a nonzero velocity average (when inserting $\dgi^{\NL,\omZ}$ into the quasineutrality equation) is only obtained for the second nonlinear term in \eq\eqref{eq:quadratic-nl-source}, $\propto \sin\theta \, \bv_\parallel (q R_0)^{-1}/\omGii^2$, due to symmetry in $\bv_\parallel$ of the equilibrium Maxwellian. Furthermore, it is shown in \app\ref{app:zero-frequency-nl-sideband-l0} in \eqs\eqref{eq:nl-cancel-1}-\eqref{eq:nl-source-zerofreq-realorder} that in the zero-frequency case, the second term in \eq\eqref{eq:quadratic-nl-source} is larger than the usually considered nonlinear term $\propto \cos\theta$, by an order $\calO(v_\parallel (q R_0)^{-1}/\omZ)$. One obtains
\begin{align}
	\dgi^{\NL,\omZ}\Big|_{l\,=\,\pm 1} &= \frac{\imag}{\bBo} \frac{e \bFi}{\Ti} \frac{\bv_\parallel}{|\bv_\parallel|} (\tau_e \hbvdti + \hbvd) \bigg(\frac{1}{\omG^2} + \frac{1}{(-\omG^*)^2}\bigg) \bigg(-e^{-\imag \Qi + \imag \hsig \theta} \bigg[ e^{\imag \Qi - \imag \hsig \theta} \sin\theta \bigg]_\psi \nonumber \\
	&\qquad\qquad\qquad\qquad + e^{-\imag \Qi - \imag \hsig \theta}\bigg[ e^{\imag \Qi + \imag \hsig \theta} \sin\theta \bigg]_\psi\bigg) \frac{\big|\pd_r\delta \phi^{\omG}\big|^2}{r} \\
	&\approx -\frac{e \bFi}{\Ti} \frac{1}{\bBo}  \frac{2(\tau_e \hbvdti + \hbvd)}{\omGR^2} \cos\theta \frac{\big|\pd_r\delta \phi^{\omG}\big|^2}{r}, \label{eq:l=1-channel}
\end{align}
where in the last step, $\omG \approx \omGR$, $e^{\pm \imag \hsig \theta} = \cos\theta \pm \imag \hsig \sin\theta$ and all shift operators were approximated to $e^{\pm\imag\Qi} \approx 1$. Note that \eq\eqref{eq:l=1-channel} is at the same order as the 2nd harmonic nonlinear nonadiabatic response retrieved in \eq\eqref{eq:dgi-NL-SGAM-vel-av}.

Due to quasineutrality the nonlinear density obtained in \eq\eqref{eq:l=1-channel} needs to be compensated by a potential. Analogously to \eq\eqref{eq:qn-equation-SGAM} in \sec\ref{sec:second-harmonic} the $\cos\theta$-components of the quasineutrality equation are selected via the projection $[2\cos\theta (..)]_\psi \approx (2\pi)^{-1} \int_0^{2\pi}\!\!\rd\theta \,2\cos\theta\ (..)$. Noting again for adiabatic electrons $ \dge^{\NL,\omZ} = 0$
\begin{align}
	-e^2 n_0 \bigg(\frac{1}{\Ti} + \frac{1}{\Te}\bigg) \delta \hat{\phi}^{\omZ}_\text{c1} + \Big[ 2\cos\theta \big\langle e \bJoi \dgi^{\LL,\omZ}\big\rangle_v \Big]_\psi = -\Big[ 2\cos\theta \big\langle e \bJoi \dgi^{\NL,\omZ}\big\rangle_v \Big]_\psi.
\end{align}
The linear nonadiabatic term given by \eq\eqref{eq:dgi-lin-zerofreq} yields contributions at higher orders ($\calO(\omZ/(|\bv_\parallel|/qR_0))$ and $ \calO(q^2k_r^2\rLi^2)$) which are negligible compared to the adiabatic terms. One retrieves
\begin{align}
	\delta \hat{\phi}^{\omZ}_\text{c1} = \frac{\Ti}{e^2 n_0} (1 + \tau_e)^{-1} \Big[ 2\cos\theta \big\langle e \bJoi \dgi^{\NL,\omZ}\big\rangle_v \Big]_\psi = -\frac{1}{r \bBo} \frac{2 \tau_e \hbvdti}{\omGR^2} \big|\pd_r\delta \phi^{\omG}\big|^2 . \label{eq:pot-ZF}
\end{align}
Finally, the perturbed ion gyrocenter distribution function is constructed using \eqs\eqref{eq:l=1-channel} and \eqref{eq:pot-ZF}, yielding
\begin{align}
	\dFi^{\omZ} &= -\frac{e \bFi}{\Ti} \bJoi \delta \phi^{\omZ} + \dgi^{\LL,\omZ} + \dgi^{\NL,\omZ} \\
	&= - \frac{e \bFi}{\Ti} \frac{1}{\bBo} \frac{2 \hbvdi}{\omGR^2} \frac{\big|\pd_r\delta \phi^{\omG}\big|^2}{r} \cos\theta + \calO(q k_r \rLi) + \calO(k_r^2\rLi^2). \label{eq:dFi-ZF}
\end{align}
Note that $|\delta \hat{\phi}^{\omZ}_\text{c1} / \delta \hat{\phi}^{2\omG}_\text{c1}| \approx |\dFi^{\omZ} / \dFi^{2\omG}| \approx 4$ by comparison to \eqs\eqref{eq:pot-SGAM} and \eqref{eq:dFi-SGAM}. The analytical results for $\delta \hat{\phi}^{\omZ}$ (\eq\eqref{eq:pot-ZF}) and $\dFi^{\omZ}$ (\eq\eqref{eq:dFi-ZF}) closely match the gyrokinetic simulation results shown in \sec\ref{sec:sim-sidebands}.

\section{Cubic nonlinear self-coupling} \label{sec:cubic-coupling}
As discussed in the overview presented in \sec\ref{sec:overview}, the linear and quadratic structures described in the previous sections are combined to construct the following cubic nonlinearity 
\begin{align}
	N.L._i^{\omG} = \delta\vExB^{\omG}\cdot\vnab\dFi^{\omZ} + \delta\vExB^{\omZ}\cdot\vnab\dFi^{\omG} + \delta\vExB^{-\omG^*}\cdot\vnab\dFi^{2\omG} + \delta\vExB^{2\omG}\cdot\vnab\dFi^{-\omG^*}, \label{eq:cubic-NL-contributions}
\end{align}
whose details are outlined in \sec\ref{sec:cubic-source}. The parallel nonlinearity is negligible aside from cancellations at order  $\calO(\veps)$, as discussed in \sec\ref{sec:quadratic-nl-source} and \app\ref{app:parallel-nonlin}. 
In \sec\ref{sec:cubic-qn-equation}, the contribution from the cubic nonlinearity is considered as a small perturbation to the linear GAM quasineutrality equation. Thus, a nonlinear correction to the GAM dispersion relation is obtained. \Sec\ref{sec:NLSE} identifies this correction as the cubic nonlinearity of a NLSE.

\subsection{Cubic nonlinear source} \label{sec:cubic-source}
In the four channels shown in \eq\eqref{eq:cubic-NL-contributions}, the leading order response stems from the poloidal GAM $\delta\vExB^{\omG}$-drift, $\delta \dot{\theta}^{\omG}$ (see \eq\eqref{eq:poloidal-GAM-ExB}), interacting with the perturbed ion gyrocenter densities of the 2nd harmonic ($\dFi^{2\omG}$, see \eq\eqref{eq:dFi-SGAM}) and zero-frequency ($\dFi^{\omZ}$, \eq\eqref{eq:dFi-ZF}) sideband. As both of these densities have poloidal structure $\propto \cos\theta$, the resulting source representing poloidal advection is found to be $\propto \sin\theta$. To see the individual effect of each channel (zero frequency ``ZF'', 2nd harmonic ``2G''), the nonlinear contributions are kept separate throughout the following sections:
\begin{align}
	N.L._i^{\omG} &= N.L._i^{\omG,\,\text{\scalebox{.9}{ZF}}} + N.L._i^{\omG,\,\text{2\scalebox{.9}{G}}}, \\
	N.L._i^{\omG,\,\text{\scalebox{.9}{ZF}}} &= \delta \dot{\theta}^{\omG}\pd_\theta \dFi^{\omZ} + \calO(k_r\rLi) + \calO(\veps) \nonumber \\ 
	&= \frac{1}{r^2 \bBo^2} \frac{e \bFi}{\Ti} \frac{2 \hbvdi}{\omGR^2} \sin\theta \pd_r [\delta \phi^{\omG}]_\psi \big|\pd_r [\delta \phi^{\omG}]_\psi\big|^2, \label{eq:cubic-NL-ZF} \\
	N.L._i^{\omG,\,\text{2\scalebox{.9}{G}}} &= \delta \dot{\theta}^{-\omG^*}\pd_\theta \dFi^{2\omG} + \calO(k_r\rLi) + \calO(\veps) \nonumber \\ 
	&\approx -\frac{1}{r^2 \bBo^2} \frac{e \bFi}{\Ti} \frac{\hbvdi}{2\omGR^2} \sin\theta \ \pd_r [\delta \phi^{\omG}]_\psi \big|\pd_r [\delta \phi^{\omG}]_\psi\big|^2, \label{eq:cubic-NL-SGAM}
\end{align}
where in the last step, $|\omG| = |\omGR + \imag \gammaG| \approx \omGR$, illustrating that $N.L._i^{\omG,\,\text{\scalebox{.9}{ZF}}} = -4 \,N.L._i^{\omG,\,\text{2\scalebox{.9}{G}}}$. When considering the next order contributions at $\calO(k_r\rLi)$ to the cubic nonlinear source, one finds that they would yield $m=0$ terms. These are of interest as they would immediately couple to the flux-surface averaged quasineutrality equation \eqref{eq:linear-qn-m0}, representing the GAM dispersion relation. However, it is shown in \app\ref{app:cubic-nonlinearity-cancellations} that these contributions cancel to zero, and hence \eqs\eqref{eq:cubic-NL-ZF} and \eqref{eq:cubic-NL-SGAM} are accurate for the next sections.

\subsection{Coupling to GAM quasineutrality equation} \label{sec:cubic-qn-equation}
This section determines how the nonlinear sources, given in \eqs\eqref{eq:cubic-NL-ZF} and \eqref{eq:cubic-NL-SGAM}, and their corresponding ion responses $\dgi^{\NL,\omG}$ alter the quasineutrality condition of the GAM. Compared to the linear case studied in \sec\ref{sec:linear}, the nonadiabatic ion distribution now also contains a nonlinear component $\dgi^{\omG} = \dgi^{\LL,\omG} + \dgi^{\NL,\omG}$ given by $\dgi^{\NL,\omG} = \LGK^{-1}\lbrace -N.L._i^{\omG}\rbrace$. The inverse operator $\LGK^{-1}$ is the same as the one derived in the linear solution in \eq\eqref{eq:dgi-lin-nonexplicit}, and one obtains
\begin{align}
	\dgi^{\NL,\omG} &= \frac{1}{-\imag \omG} \bigg( 1 - \frac{\imag \bv_\parallel}{q R_0 \omG}\pd_\theta - \frac{\bv_\parallel^2}{q^2 R_0^2 \omG^2}\pd_\theta^2 + \frac{\imag \hbvdi \sin\theta}{\omG}\pd_r + \calO(1/q^3) + \calO(k_r \rLi/q)\bigg) \big(-N.L._i^{\omG}\big) \label{eq:dgi-nl-GAM}.
\end{align}
In the following, the contributions from the 2nd harmonic channel ($N.L._i^{\omG} = N.L._i^{\omG,\,\text{2\scalebox{.9}{G}}}$ given in \eq\eqref{eq:cubic-NL-SGAM}) are determined, noting that due to the proportionality $N.L._i^{\omG,\,\text{\scalebox{.9}{ZF}}} = -4\,N.L._i^{\omG,\,\text{2\scalebox{.9}{G}}}$ the zero-frequency channel follows trivially. The resulting charge density is
\begin{align}
    \big\langle e \bJoi \dgi^{\NL,\omG,\,\text{2\scalebox{.9}{G}}} \big\rangle_v &= -\frac{1}{\imag \omG} \bigg( \hbvdti - \frac{5}{4}\frac{\hbvdti \vthi^2}{q^2 R_0^2 \omG^2} \pd_\theta^2 + \frac{7}{4}\frac{\imag \hbvdti^2 \sin\theta}{\omG}\pd_r + \calO(1/q^4) + \calO(k_r^2 \rTi^2)\bigg) \nonumber \\
    &\qquad \times \frac{1}{r^2\bBo^2}\frac{e^2 n_0}{\Ti} \frac{1}{2\omGR^2} \sin\theta \ \pd_r [\delta \phi^{\omG}]_\psi \big|\pd_r [\delta \phi^{\omG}]_\psi\big|^2, \label{eq:nl-charge-density-GAM}
\end{align}
where $\hbvdti = \langle \hbvdi \bFi / n_0\rangle_v = \vthi^2 / (\bomci R_0)$, $\langle \hbvdi \bv_\parallel^2 \bFi / n_0\rangle_v = 5 \hbvdti \vthi^2/4$, $\langle \hbvdi^2 \bFi / n_0\rangle_v = 7 \hbvdti^2/4$ and $\langle \hbvdi \bv_\parallel \bFi / n_0\rangle_v = 0$ due to $\bFi$ and $\hbvdi$ being symmetric in $\bv_\parallel$.

Next, consider how this charge density perturbs the linear GAM quasineutrality equation, whose terms were found to be of the structure given by \eq\eqref{eq:linear-independent}. As explained there, branch ``A'' is of interest, which contains the flux-surface averaged terms, the terms with $\sin\theta$-proportionality and terms with $\cos2\theta$-proportionality of the quasineutrality equation. \Eq\eqref{eq:nl-charge-density-GAM} shows that the strongest contribution stems from the first term in the parenthesis, which has poloidal structure $\propto\sin\theta$. The second term provides an $\calO(1/q^2)$ correction, which throughout this study has been neglected for the nonlinear contribution for simplicity. The third term is linked to the magnetic drift and enables coupling to the $m=0$ and $\cos2\theta$-terms, using $\sin^2\theta = (1 - \cos2\theta)/2$, but is smaller by $\hbvdti k_r / \omG = \calO(k_r\rTi) \ll 1$.

It is now first considered how the new $m=0$-contribution affects the GAM dispersion relation. The contribution is selected by taking the flux-surface average $[..]_\psi = (2\pi)^{-1} \int_0^{2\pi}\rd\theta(..) + \calO(\veps)$ of \eq\eqref{eq:nl-charge-density-GAM}:
\begin{align}
	\Big[ \big\langle e \bJoi \dgi^{\NL,\omG,\,\text{2\scalebox{.9}{G}}}\big\rangle_v \Big]_\psi &= -\frac{7}{8}\hbvdti^2 \frac{1}{2\omGR^2\omG^2} \frac{1}{\bBo^2} \frac{e^2 n_0}{\Ti} \pd_r \bigg(\frac{\pd_r[\delta\phi^{\omG}]_\psi \big|\pd_r[\delta\phi^{\omG}]_\psi\big|^2}{r^2} \bigg) \nonumber \\
	&\hspace{-4em}= -\pd_r \bigg(\frac{e^2 n_0}{\Ti} \frac{1}{\omG^2} \ub{\frac{1}{2}\frac{\frac{7}{4}}{r^2\bBo^2\big(\frac{7}{4}+\tau_e\big)}}_{\displaystyle =\,D_{1,\text{fsa},\text{NL}}^\text{2\scalebox{.9}{G}}} \big|\pd_r[\delta\phi^{\omG}]_\psi\big|^2  \frac{1}{2}\rTi^2\pd_r[\delta\phi^{\omG}]_\psi \bigg). \label{eq:coupling-m0-higherorder}
\end{align}
For the zero-frequency channel one obtains $D_{1,\text{fsa},\text{NL}}^\text{\scalebox{.9}{ZF}} = - 4\,D_{1,\text{fsa},\text{NL}}^\text{2\scalebox{.9}{G}}$. In the last step in \eq\eqref{eq:coupling-m0-higherorder}, $\omGR \approx \omGo = \vthi/R_0\sqrt{7/4 + \tau_e}$ (\eq\eqref{eq:omGo}) and $\hbvdti = \rTi \vthi/R_0$ were used, and the expression was rearranged such that it is easily integrated into the linearly derived $m=0$-terms of the quasineutrality equation, \eq\eqref{eq:linear-qn-m0}:
\begin{align}
    &\pd_r\bigg(\frac{e^2 n_0}{\Ti} \bigg( 1 - \frac{\omGo^2}{\omG^2}\Big(1  + \frac{1}{q^2} D_{1,q} - \frac{1}{2}D_{1,k}\rTi^2\pd_r^2 + \frac{1}{q^4}D_{2,q} \nonumber \\
    &\hspace{11em} + \frac{D_{1,\text{fsa},\text{NL}}^{\text{2\scalebox{.9}{G}}} + D_{1,\text{fsa},\text{NL}}^{\text{\scalebox{.9}{ZF}}}}{\omGo^2} \big|\pd_r[\delta\phi^{\omG}]_\psi\big|^2 \Big) \bigg) \frac{1}{2}\rTi^2\pd_r[\delta \phi^{\omG}]_\psi\bigg) = 0. \label{eq:nonlinear-qn-m0-A}
\end{align}

However, this is not the only contribution that is possible. Indeed, as explained previously, the strongest contribution of the nonlinear charge density \eq\eqref{eq:nl-charge-density-GAM} contributes to the $\sin\theta$-terms of the quasineutrality condition. At lowest order (using adiabatic electrons, $\dge^{\LL,\omG} = -(e \bFe/\Te)[\delta\phi^{\omG}]_\psi$, $\dge^{\NL,\omG}=0$, and $\dgi^{\LL,\omG}$ from \eq\eqref{eq:dgi-lin-nonexplicit}), the linear and nonlinear $\sin\theta$-terms read:
\begin{align}
	&\Bigg[ 2\sin\theta \bigg( \!-e^2 n_0 \delta \phi^{\omG}\bigg(\frac{1}{\Te} + \frac{1}{\Ti}\bigg) + \Big\langle e \bJoi \big(\dgi^{\LL,\omG} + \dgi^{\NL,\omG}\big)\Big\rangle_v - \big\langle e \dge^{\LL,\omG} \big\rangle_v\bigg)\Bigg]_\psi = 0, \nonumber \\
	&\hspace{2em}\iff \hspace{1em} - \frac{e^2 n_0}{\Te} \delta \hat{\phi}_\text{s1}^{\omG} + \Bigg[ 2\sin\theta \bigg( \Big\langle e \dgi^{\NL,\omG}\Big\rangle_v + \calO(1/q^2) + \calO(k_r \rTi)\bigg)\Bigg]_\psi = 0,
\end{align}
where the linear ion contributions have canceled to lowest order. It follows with \eq\eqref{eq:nl-charge-density-GAM} at the leading order that the $\sin\theta$-component of the potential gains a nonlinear component, given (for the 2nd harmonic channel) by
\begin{align}
	\delta \hat{\phi}_\text{s1}^{\NL,\omG,\,\text{2\scalebox{.9}{G}}} &= \frac{\Te}{e^2 n_0} \Bigg[ 2\sin\theta \bigg(\Big\langle e \dgi^{\NL,\omG,\,\text{2\scalebox{.9}{G}}}\Big\rangle_v + \dots\bigg)\Bigg]_\psi \nonumber \\
	&= -\frac{1}{r^2\Bo^2} \tau_e \frac{\hbvdti}{2\omGR^2} \pd_r[\delta\phi^{\omG}]_\psi \big|\pd_r[\delta\phi^{\omG}]_\psi\big|^2, \label{eq:phi-s1-NL-contrib}
\end{align}
and for the zero-frequency channel $\delta \hat{\phi}_\text{s1}^{\NL,\omG,\,\text{\scalebox{.9}{ZF}}} = - 4\,\delta \hat{\phi}_\text{s1}^{\NL,\omG\,,\text{2\scalebox{.9}{G}}}$. The full $\sin\theta$-component is obtained together with the other linear terms (see \eq\eqref{eq:phi-s1}) 
\begin{align}
	\delta \hat{\phi}^{\omG}_{\text{s}1} \sin\theta \,&= \bigg( \frac{\imag \tau_e \hbvdti}{\omG} + \frac{\imag (\tau_e + \tau_e^2/2) \hbvdti \vthi^2}{q^2R_0^2\omG^3} + \dots \bigg)\sin\theta\frac{\pd}{\pd r} [\delta \phi^{\omG}]_\psi \nonumber \\
	& \qquad + \Big( \delta \hat{\phi}_\text{s1}^{\NL,\omG,\,\text{2\scalebox{.9}{G}}} + \delta \hat{\phi}_\text{s1}^{\NL,\omG,\,\text{\scalebox{.9}{ZF}}}\Big)\sin\theta. \label{eq:phi-s1-NL}
\end{align}
This nonlinearly perturbed $\sin\theta$-component of the potential $\delta \phi$ is then inserted in the $m=0$ quasineutrality equation. The strongest channel is enabled by the magnetic drift of the ions, and (considering only the new nonlinear component in $\delta \hat{\phi}^{\omG}_\text{s1}$, which stems from the 2nd harmonic channel) is given by the following expression
\begin{align}
	&\bigg[\bigg\langle e\bJoi \frac{1}{-\imag\omG}\frac{\imag \hbvdi\sin\theta}{\omG}\pd_r \Big((-\imag \omG) \frac{e\bFi}{\Ti}\bJoi \delta \hat{\phi}_\text{s1}^{\NL,\omG,\,\text{2\scalebox{.9}{G}}} \sin\theta\Big) \bigg\rangle_v\bigg]_\psi \nonumber \\
	&\approx -\pd_r\Bigg( \frac{1}{2} \frac{e^2n_0}{\Ti} \frac{1}{r^2\Bo^2} \tau_e \frac{\hbvdti^2}{2\omGR^2\omG^2} \pd_r[\delta\phi^{\omG}]_\psi \big|\pd_r[\delta\phi^{\omG}]_\psi\big|^2\Bigg) \nonumber \\
	&\approx - \pd_r \bigg(\frac{e^2 n_0}{\Ti} \frac{1}{\omG^2} \ub{\frac{1}{2}\frac{\tau_e}{r^2\bBo^2\big(\frac{7}{4}+\tau_e\big)}}_{\displaystyle =\,D_{1,\text{s1},\text{NL}}^\text{2\text{\scalebox{.9}{G}}}} \big|\pd_r[\delta\phi^{\omG}]_\psi\big|^2  \frac{1}{2}\rTi^2\pd_r[\delta\phi^{\omG}]_\psi \bigg). \label{eq:coupling-m0-sintheta}
\end{align}
Due to coupling via the magnetic drift $\propto \hbvdi k_r / \omG$ the contribution has picked up one order $\calO(k_r\rTi)$. Hence, this term is of the same order as the ``direct'' nonlinear contribution obtained in \eq\eqref{eq:coupling-m0-higherorder}.

Note that nonlinear contributions via the $\cos2\theta$-components do not need to be considered, as the nonlinear term would contribute there at order $\calO(k_r\rTi)$. This generated $\delta\hat{\phi}^{\omG}_\text{c2}$-component couples to $m=0$ at order $\calO(k_r^2\rTi^2)$, overall yielding a third order correction which is negligible. 

\begin{figure}
	\centering
	\def\svgwidth{\linewidth} 
	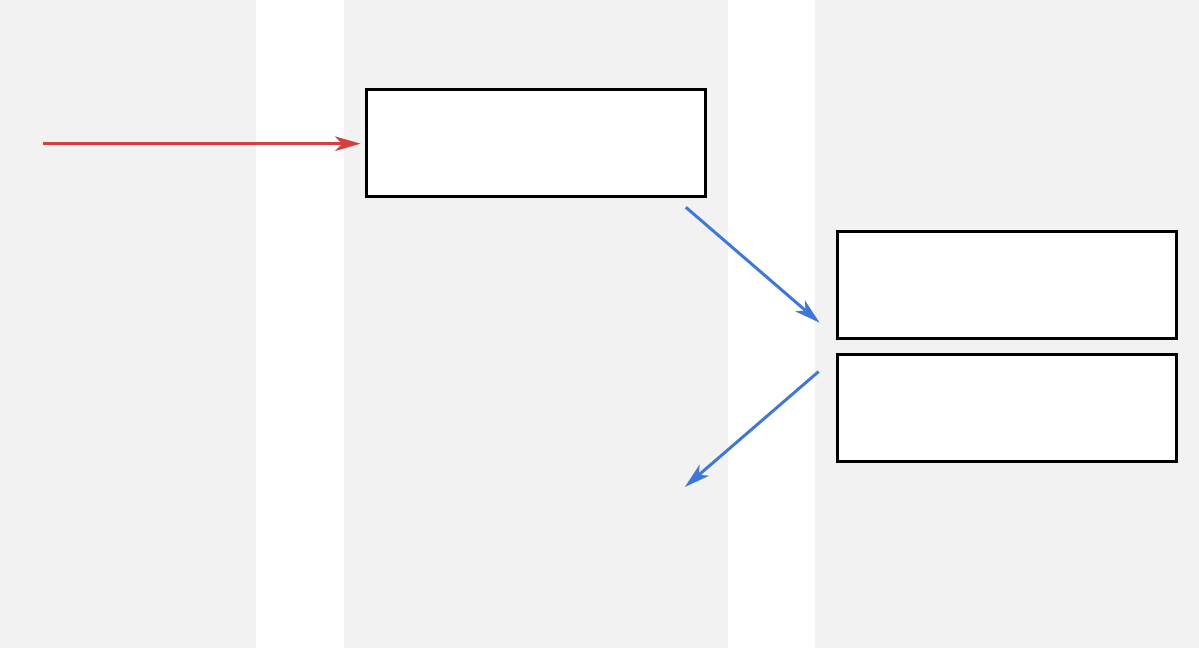
	\caption{Simplified overview of the leading order channels that enable cubic GAM self-interaction. The key players of the interaction are sorted by their poloidal structure, which is $m=0$, $\sin\theta$ or $\cos\theta$. Transfers are enabled by the magnetic drift due to geodesic curvature, which is $\propto \sin\theta$ as defined in \eq\eqref{eq:magnetic-drift-simple}, and the nonlinear poloidal $\vE\times\vB$-advection, shown in \eq\eqref{eq:poloidal-GAM-ExB}. For the 2nd harmonic, the presented picture is accurate, while in the zero-frequency case the parallel streaming $v_\parallel\nablapara$ is also involved (see \sec\ref{sec:zero-frequency}), which is not shown in this diagram.}
	\label{fig:physical-overview}
\end{figure}

Combining both the contributions from \eqs\eqref{eq:coupling-m0-higherorder} and \eqref{eq:coupling-m0-sintheta} of the 2nd harmonic channel, as well as the zero-frequency channel contributions, the quasineutrality equation finally reads
\begin{align}
	&\pd_r\Bigg(\frac{e^2 n_0}{\Ti} \bigg( 1 - \frac{\omGo^2}{\omG^2}\Big(1  + \frac{1}{q^2} D_{1,q} - \frac{1}{2}D_{1,k}\rTi^2\pd_r^2 + \frac{1}{q^4}D_{2,q} + \calO(1/q^6) + \calO(k_r^4\rTi^4) + \calO(k_r^2\rTi^2/q^2)\nonumber \\
	&\hspace{4em} + \frac{D_{1,\text{fsa},\text{NL}}^\text{2\text{\scalebox{.9}{G}}} + D_{1,\text{s1},\text{NL}}^\text{2\text{\scalebox{.9}{G}}} + D_{1,\text{fsa},\text{NL}}^\text{\text{\scalebox{.9}{ZF}}} + D_{1,\text{s1},\text{NL}}^\text{\text{\scalebox{.9}{ZF}}}}{4\omGo^2} \big|[\delta E_{r\text{A}}]_\psi\big|^2 \Big) \bigg) \frac{1}{2}\rTi^2\pd_r[\delta \phi^{\omG}]_\psi\Bigg) = 0, \label{eq:nonlinear-qn-m0-full}
\end{align}
where in the nonlinear contribution, the Fourier component $- \pd_r [\delta \phi^{\omG}]_\psi = [\delta E_r^{\omG}]_\psi$ has been re-expressed via the real valued GAM oscillation amplitude $[\delta E_{r \text{A}}]_\psi$ using \eq\eqref{eq:Fourier}, $|[\delta E_r^{\omG}]_\psi| = [\delta E_{r \text{A}}]_\psi/2$. Thus, the leading order channels that enable GAM self-interaction have been identified, and their physical picture is summarized in \fig\ref{fig:physical-overview}.

\subsection{Nonlinear dispersion relation} \label{sec:cubic-nonlin-disp-rel}
The nonlinear GAM dispersion relation is retrieved from \eq\eqref{eq:nonlinear-qn-m0-full} by performing the same approximation as used in the linear dispersion relation, \eq\eqref{eq:lin-disp-rel}:
\begin{align} \label{eq:nonlin-disp-rel}
	\omG &\approx \calF + \frac{1}{2}\calG k_r^2 - \alNL [\delta E_{r \text{A}}]_\psi^2, \\
	\text{where}\quad \alNL &= \alNL^{\text{2\scalebox{.9}{G}}} + \alNL^{\text{\scalebox{.9}{ZF}}} = \frac{3}{16} \frac{1}{\omGo} \frac{1}{r^2 \bBo^2}, \label{eq:alNL} \\
	\alNL^{\text{2\scalebox{.9}{G}}} &=  -\frac{D_{1,\text{fsa},\text{NL}}^{\text{2\scalebox{.9}{G}}} + D_{1,\text{s1},\text{NL}}^{\text{2\scalebox{.9}{G}}}}{8\omGo} = -\frac{1}{16} \frac{1}{\omGo} \frac{1}{r^2 \bBo^2}, \\
	\alNL^{\text{\scalebox{.9}{ZF}}} &= -\frac{D_{1,\text{fsa},\text{NL}}^{\text{\scalebox{.9}{ZF}}} + D_{1,\text{s1},\text{NL}}^{\text{\scalebox{.9}{ZF}}}}{8\omGo} = \frac{4}{16} \frac{1}{\omGo} \frac{1}{r^2 \bBo^2}.
\end{align}
The linear terms $\calF$ and $\calG$ were defined in \eqs\eqref{eq:F} and \eqref{eq:G}, $\omGo = \vthi R_0^{-1} \sqrt{7/4 + \tau_e}$, $\tau_e = \Te / \Ti$ and $\vthi = \sqrt{2 \Ti / \mi}$. The third term on the right-hand side of \eq\eqref{eq:nonlin-disp-rel} shows that the GAM frequency is decreased by a frequency shift $\Delta \omega_\text{NL}$ which depends on the amplitude $[\delta E_{r\text{A}}]_\psi$ of the GAM radial electric field. Furthermore, the contributions from the 2nd harmonic (upshift) and zero-frequency channel (downshift) are found to have opposing effects, with the zero-frequency channel dominating as it is four times stronger. As stated in \secs\ref{sec:overview} and \ref{sec:assumptions}, this result is valid for weak nonlinearities, $1/q^4 \sim k_r^2 \rTi^2 \ll 1/q^2 \ll 1$, large aspect ratio and flat profiles, and was obtained within a no-mirror-force approximation.

The relative frequency shift can be expressed via the (at GAM frequency oscillating) poloidal $\vE\times\vB$-drift velocity $\vExB^{\text{GAM}} \approx [\delta E_{r\text{A}}]_\psi / \bBo$
\begin{align}
	\frac{\Delta \omega_\text{NL}}{\omGo} = -\frac{\alNL}{\omGo} [\delta E_{r \text{A}}]_\psi^2 = -\frac{3}{16} \Bigg(\frac{\vExB^\text{GAM}}{r \,\omGo}\Bigg)^2, \label{eq:ExB-freq-shift}
\end{align}
where $r$ denotes the radial location of the GAM (in a geometry with concentric circular flux-surfaces). This relation can also be expressed via the amplitude of the up-down-antisymmetric (real valued) ion density perturbation $\delta n_i \approx \langle \dFi^{\LL} \rangle_v$ using \eq\eqref{eq:dFi-lin}
\begin{align}
	&\frac{\delta n_i}{n_0} \approx \frac{e}{\Ti} \frac{\hbvdti}{\omGo} [\delta E_{r\text{A}}]_\psi \sin\theta \sin\omG t = \ub{\frac{2}{R_0 \omGo} \frac{[\delta E_{r\text{A}}]_\psi}{\bBo}}_{=\,\delta\hat{n}_{i,\text{s1}}\,/\,n_0} \sin\theta \sin\omG t , \\
	&\hspace{3.5em}\Rightarrow\  \frac{\Delta \omega_\text{NL}}{\omGo} = -\frac{3}{64} \Bigg( \frac{R_0}{r} \frac{\delta\hat{n}_{i,\text{s1}}}{n_0}\Bigg)^2.
\end{align}
With these results now available, a first estimate of the impact of the nonlinear self-interaction on the GAM dynamics in experiments is made. As an example, using \eq\eqref{eq:ExB-freq-shift} with $\vExB^\text{GAM} \approx 0.4\,\text{km/s}$, radial position $r \approx 0.5\,\text{m}$ and $\omGo\,\approx 2\pi\,\cdot\,16\,\text{kHz}$ as measured in ASDEX Upgrade shot \#20856 \cite{conway2008amplitude}\footnote{See \fig\,2 therein, where the data at the peak of the GAM amplitude ($\rho_\text{pol}\approx 0.985$) was used. The peak-to-peak amplitude is $\approx 0.8\,\text{km/s}$, which lies within usual observations of GAMs \cite{conway2021GAMreview}, and needs to be divided by a factor two for usage in \eq\eqref{eq:ExB-freq-shift}. The shot has low elongation $\kappa = 1.09$ and is thus reasonably close to the concentric circular flux-surfaces assumed in our study. The GAM radial position was approximated as $\rho_\text{pol} = 0.985 \approx 1$, which represents $r \approx a = 0.5\,\text{m}$.}, the analytical prediction for the frequency shift yields $\Delta \omega_\text{NL}/\omGo \approx -0.001\,\%$. This is a small effect which is not directly measurable. However, the nonlinear correction can affect the long-timescale dynamics of the GAM envelope when its strength is comparable to the linear dispersive effects (represented by $\calG k_r^2/2$ in \eq\eqref{eq:nonlin-disp-rel}) \cite{poli2021}. A crude approximation ($k_r\rTi \approx 1/50$ \cite{conway2021GAMreview}, $\tau_e = T_e / T_i \approx 1$ in \eq\eqref{eq:G}) shows that the relative linear dispersive correction $\calG k_r^2/(2\omGo) \approx 0.03\,\%$ should typically overwhelm the nonlinear effect. This data serves only as a first example. A more detailed investigation of the scaling of the cubic nonlinearity and linear dispersion in different machines and experimental scenarios is needed to draw a more definitive conclusion.

\subsection{Relation to nonlinear Schrödinger equation} \label{sec:NLSE}
Now, the dispersion relation given by \eq\eqref{eq:nonlinear-qn-m0-full} is recast into the form of a NLSE. Integrating both sides of the equation as $\int_0^{r}\rd r'(..)$ where $[\delta E_r^{\omG}]_\psi = -\pd_r[\delta \phi^{\omG}]_\psi$ is assumed to vanish at $r=0$, one obtains
\begin{align}
	\ub{\bigg( \omG^2 - \omGo^2\Big(1 + \frac{1}{q^2} D_{1,q} - \frac{1}{2}D_{1,k}\rTi^2\pd_r^2 + \frac{1}{q^4}D_{2,q} + \frac{D_{1,\text{NL}}}{4\omGo^2} \big|[\delta E_{r\text{A}}]_\psi\big|^2 \Big) \bigg)}_{=\,D(\omG)} [\delta E_{r}^{\omG}]_\psi = 0, \label{eq:NLSE-intermediate}
\end{align}
where all nonlinear corrections have been collected within $D_{1,\text{NL}}$. Above, the assumption of negligible radial gradients in $\rTi$ was used. Next, it can be assumed that the solvability condition is approximately fulfilled near the linear dispersionless GAM frequency $\calF$ given in \eq\eqref{eq:F}. The dispersion operator $D(\omG)$ can hence be expanded around $\omG = \calF$, yielding
\begin{align}
	D(\omG) &= D(\omG)\bigg|_{\omG\,=\,\calF} + \frac{\pd D(\omG)}{\pd \omG}\bigg|_{\omG\,=\,\calF}  (\omG - \calF) + \calO\Big( (\omG - \calF)^2\Big) \\
	&\approx \omGo^2\Big(\frac{1}{2}D_{1,k}\rTi^2\pd_r^2 - \frac{D_{1,\text{NL}}}{4\omGo^2} \big|[\delta E_{r\text{A}}]_\psi\big|^2 \Big) + 2 \calF(\omG - \calF)
\end{align}
Dividing by $2\calF$ and using $\calF = \omGo + \calO(1/q^2)$, \eq\eqref{eq:NLSE-intermediate} thus approximates to
\begin{align}
	\bigg(\omG - \calF + \frac{1}{4}\omGo D_{1,k}\rTi^2\pd_r^2  - \frac{D_{1,\text{NL}}}{8\omGo} \big|[\delta E_{r\text{A}}]_\psi\big|^2\bigg)[\delta E_{r}^{\omG}]_\psi = 0. \label{eq:NLSE-intermediate2}
\end{align}
Finally, using $\pd_t = - \imag \omG$ and $\pd_r = \imag k_r$, as well as $\calG$ and $\alNL$ as defined in \eqs\eqref{eq:G} and \eqref{eq:alNL}, \eq\eqref{eq:NLSE-intermediate2} is transformed into the nonlinear Schrödinger equation (NLSE)
\begin{align} 
	\imag \frac{\pd \Psi}{\pd t} = \calF \Psi - \frac{1}{2} \calG \frac{\pd^2\Psi}{\pd r^2} - \alNL |\Psi|^2\Psi,& \label{eq:NLSE}
\end{align}
where $\Psi$ represents the complex extension of the real valued flux-surface averaged GAM radial electric field $[\delta E_\text{r}]_\psi = [\delta E_{r}^{\omG}]_\psi + \cc = [\delta E_\text{rA}]_\psi \cos\omG t$, or in other words $\Rea(\Psi) = [\delta E_\text{r}]_\psi$. Specifically, due to the initial setup of the temporal Fourier composition (see \eq\eqref{eq:Fourier}) $\Psi = 2[\delta E_{r}^{\omG}]_\psi$, $|\Psi| = [\delta E_\text{rA}]_\psi = 2 |[\delta E_r^{\omG}]_\psi|$.

Note that from \eq\eqref{eq:nonlinear-qn-m0-full}, one could also apply the derivative and then derive a NLSE which describes the evolution of the second derivative $\pd_r^2 [\delta \phi^{\omG}]_\psi$ of the potential. However, as the nonlinear strength has been shown to scale with the electric field strength, this formulation is inconvenient, as it would reshape the nonlinear term such that it contains integral operators. Specifically, labeling $\Psi' = \pd_r^2 [\delta \phi^{\omG}]_\psi$, the NLSE would contain a nonlinear term $\propto | \int\rd r \Psi'|^2$, contrary to the simple nonlinearity known in other physical contexts and obtained in \eq\eqref{eq:NLSE}.

\section{Comparison to gyrokinetic simulations} \label{sec:simulations}

\subsection{Simulation setup} \label{sec:sim-setup}
\begin{figure}[h!]
	\centering
	\includegraphics[width=.75\textwidth]{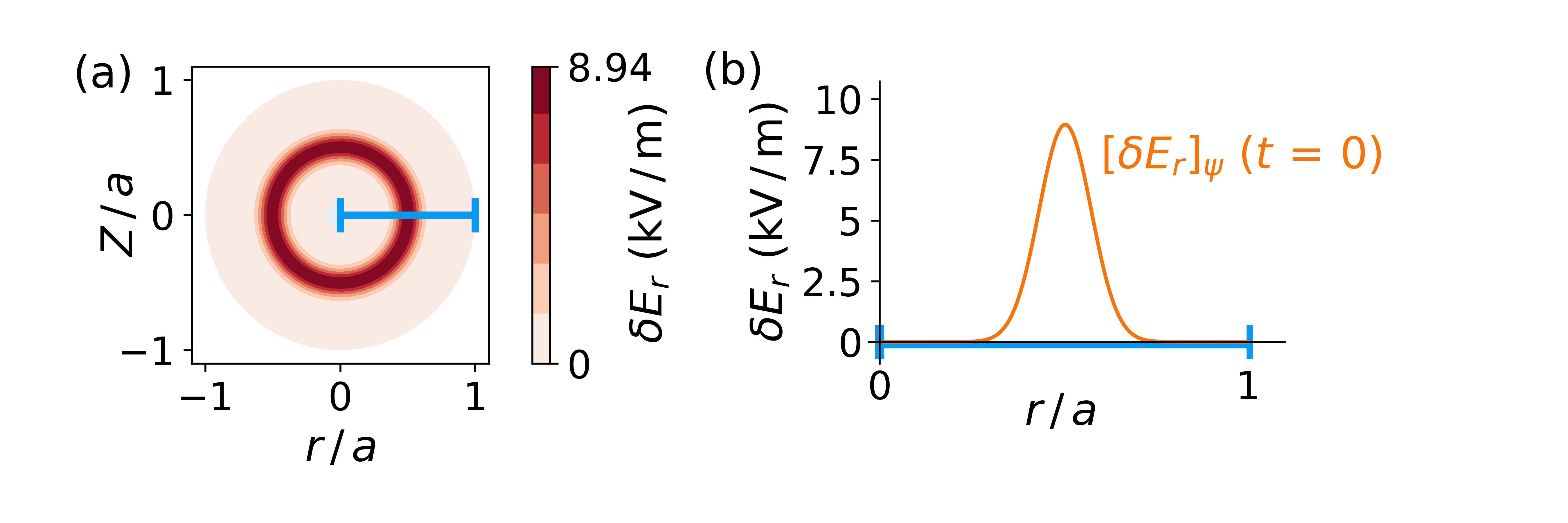}
	\vspace*{-1.5em}
	\caption{Initial condition of the radial electric field displayed in (a) the poloidal cross section and (b) the radial profile. It is axisymmetric and has a Gaussian radial profile, $\delta E_r(t=0) = E_0 \exp(-(r-r_0)^2 / \w_0^{\,2})$.}
	\label{fig:init-condition}
\end{figure}

Linear and nonlinear electrostatic gyrokinetic simulations have been carried out with the global particle-in-cell code ORB5 \cite{lanti2020orb5}, which has been applied to model GAMs in previous works \cite{palermo2016combined,biancalani2017cross,palermo2017,palermo2020complex,poli2020,poli2021,palermo2023modulation,korger2025modulational}. The GAM is excited by initializing an axisymmetric ($n = m = 0$) perturbation of the ion (hydrogen) gyrocenter density. This generates a potential perturbation $[\delta \phi]_\psi$ at $t = 0$, whose radial profile corresponds to a Gaussian radial electric field $[\delta E_r]_\psi(t=0) = E_0 \exp(-(r-r_0)^2 / \w_0^{\,2})$ as illustrated in \fig\ref{fig:init-condition}. After initialization the plasma evolves freely without external drive. This setup is an instance of a ``Rosenbluth-Hinton test'' \cite{rosenbluth1998} applied in a regime of low GAM damping. Interactions with toroidal mode numbers $n\neq0$ have been excluded from the simulations. 

It is convenient to choose $\tau_e = \Te / \Ti = 5.45$, as it can be determined from \eq\eqref{eq:G} that $\calG(\tau_e = 5.45) \approx 0$. Thus, the nonlinear GAM dispersion relation \eq\eqref{eq:nonlin-disp-rel} reduces to
\begin{align} \label{eq:nonlin-disp-rel-dispersionless}
	\omG &\approx \calF + \Delta \omega_\text{NL}, \\
	\Delta \omega_\text{NL} &= -\alNL [\delta E_{r \text{A}}]_\psi^2,
\end{align}
simplifying the comparison of the derived $\alNL$ (\eq\eqref{eq:alNL}). Further simulation conditions closely match the approximations used in the derivation (\sec\ref{sec:assumptions}), using a large aspect ratio tokamak ($\veps = r_0 / R_0 = 0.05$, where $r_0 = 0.5\,a$ is the Gaussian center) with concentric circular flux-surfaces, adiabatic electrons, hydrogen as the single ion species with Maxwellian equilibrium $\bFi$ and flat profiles of densities, temperatures and safety factor. Low damping of GAMs is achieved by choosing $q = 3$ \cite{sugama2006collisionless,SugamaErr}. The remaining parameters are given in \tab\ref{tab:parameters}.

\begin{table}[h!]
	\caption{Parameters of the simulation setup.}
	\centering
	\begin{tabular}{c c c | c c c}
		\toprule
		\multicolumn{3}{c|}{Tokamak plasma} & \multicolumn{3}{c}{Initial perturbation} \\
		\midrule
		Minor radius       		& $a$    & $0.13\,$m   & Electric field amplitude & $E_0$   & 8.94$\,\text{kV}/\text{m}$\\
		Major radius        		& $R_0$  & $1.3\,$m    & Gaussian center position & $r_0$   & 0.5$\,a$ \\
		On-axis magnetic field & $\bBo$ & $1.9$\,T    & Gaussian width & $\w_0$  & 0.1$\,a$ \\
		Ion mass 				& $\mi$  & $1$\,a.m.u. &  &  & \\
		Safety factor 			&$q$    & $3$ & & & \\
		Ion temperature 		& $\Ti$  & $41.6$\,eV & & & \\
		Electron temperature 	& $\Te$  & $227$\,eV & & & \\
		El. to ion temperature ratio & $\tau_e$ & $5.45$ & & & \\
		\bottomrule
	\end{tabular}
	\label{tab:parameters}
\end{table}

\begin{figure}[h!]
	\centering
	\includegraphics[width=1\textwidth]{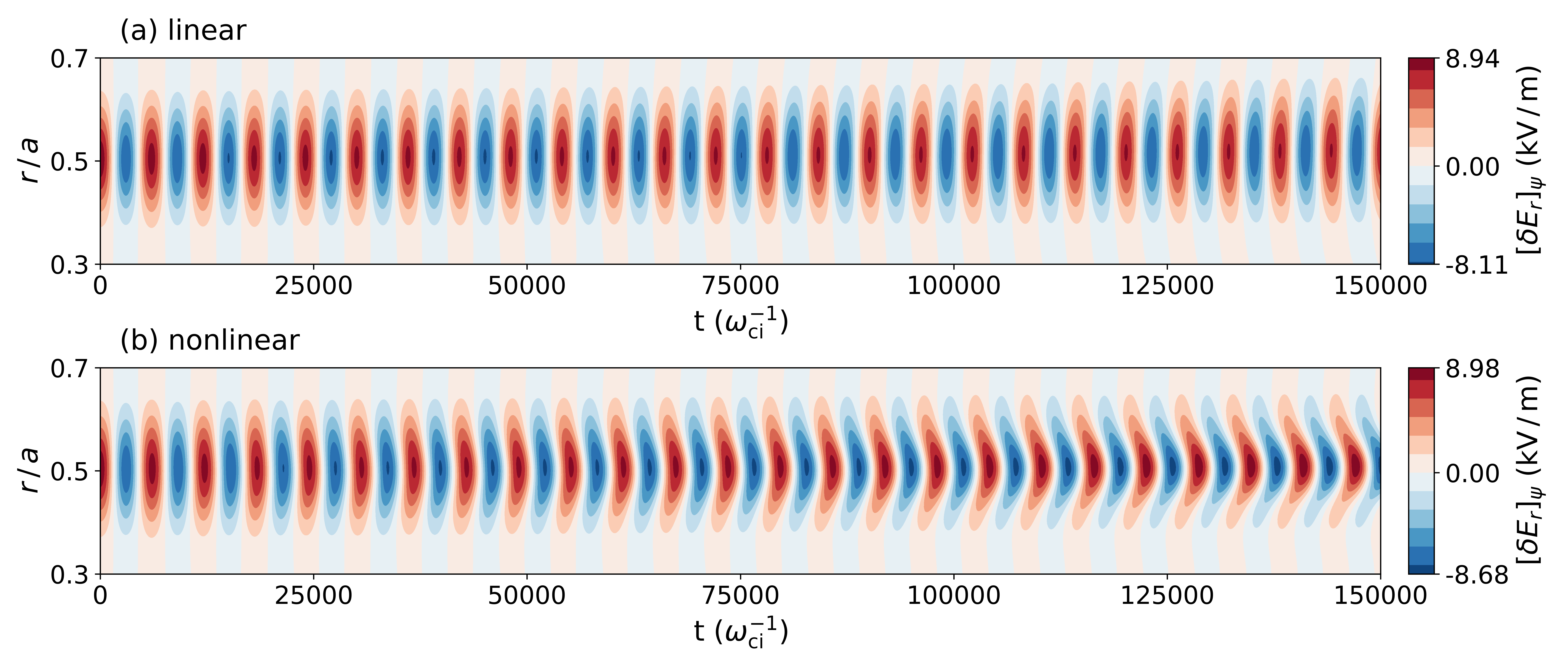}
	\vspace*{-1.0em}
	\caption{Dispersionless ($\calG = 0$) dynamics of the axisymmetric GAM radial electric field $[\delta E_r]_\psi$ for (a) a linear and (b) a nonlinear ORB5 simulation. The nonlinear frequency shift $\Delta \omega_\text{NL} = -\alNL [\delta E_{r \text{A}}]_\psi^2$ (\eq\eqref{eq:nonlin-disp-rel})  is observed at the Gaussian maximum at $r = 0.5\,a$ in the nonlinear simulation (b), and is absent in the linear case (a) as expected.}
	\label{fig:linear-nonlinear-comparison}
\end{figure}

\Fig\ref{fig:linear-nonlinear-comparison} presents the time evolution of the axisymmetric component $[\delta E_r]_\psi$ of the radial electric field for the linear and nonlinear simulations. Typical dispersive effects like changes to the Gaussian width $\w$ are negligible in both simulations, as expected for the chosen conditions with linear dispersion coefficient $\calG \approx 0$. The oscillation frequency of the GAM packet is approximately uniform in space in the linear case, whereas in the nonlinear dynamics the frequency is lowered in the region of strong electric field amplitude (near $r = 0.5\,a$), as expected from the nonlinear frequency shift $\Delta \omega_\text{NL} = -\alNL [\delta E_{r \text{A}}]_\psi^2$ given by \eq\eqref{eq:nonlin-disp-rel-dispersionless}. 

\subsection{Nonlinear sidebands} \label{sec:sim-sidebands}
\begin{figure}[h!]
	\centering
	\includegraphics[width=.85\textwidth]{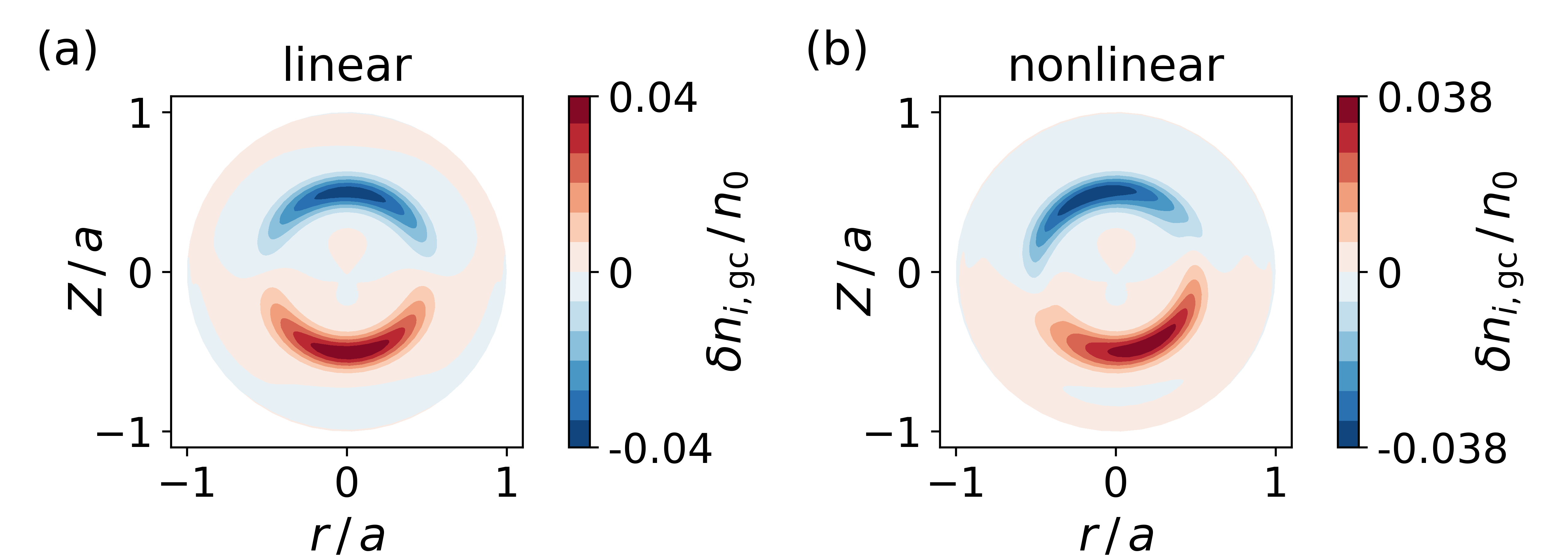}
	\caption{Poloidal cross section of the perturbed ion gyrocenter density $\delta n_{i,\text{gc}} = \langle \dFi \rangle_v$ for (a) the linear and (b) nonlinear simulation. The structure is dominantly up-down-antisymmetric, $\propto \sin\theta$, but includes a $\cos\theta$-component in the nonlinear case which stems from the nonlinear sidebands derived in \sec\ref{sec:nl-sidebands}.}
	\label{fig:dFi-twist}
\end{figure}

As discussed in \secs\ref{sec:linear} and \ref{sec:nl-sidebands}, a $\cos\theta$-component of $\dFi$ and $\delta \phi$ is expected to only appear in nonlinear simulations, as \eq\eqref{eq:linear-independent} shows that it is linearly independent of the initial axisymmetric potential to order $\calO(\veps)$ for the linear GAM system. This is supported by previous GTC simulations (see \fig 6 of \Refr\cite{zhang2009}) and is equally reproduced in the presented simulations as shown in \fig\ref{fig:dFi-twist} for the gyrocenter density $\delta n_{i,\text{gc}} = \langle \dFi\rangle_v$. 

\begin{figure}[h!]
	\centering
	\includegraphics[width=1\textwidth]{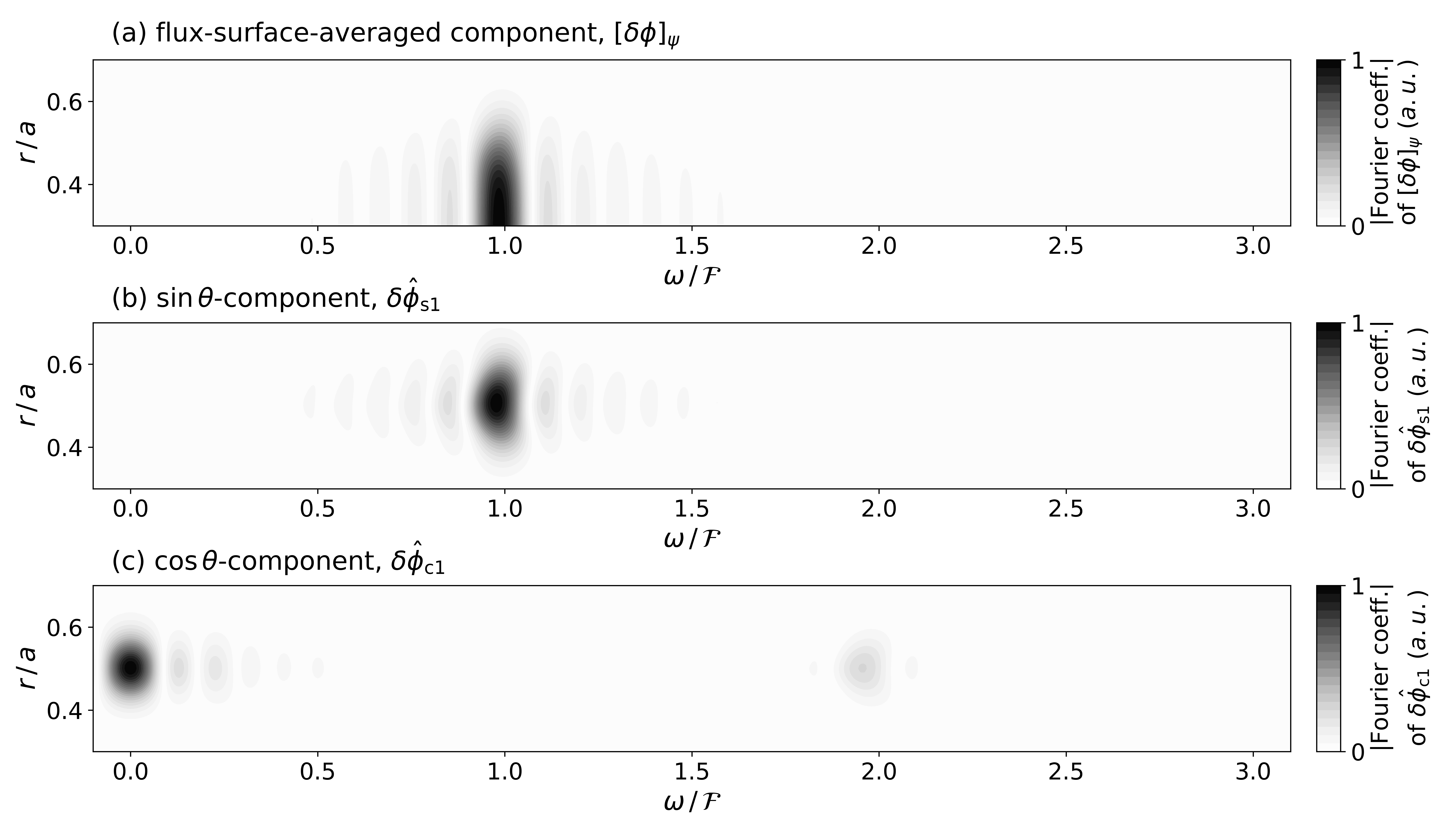}
	\caption{Absolute value of the Fourier coefficients of different poloidal components of the potential, specifically (a) the flux-surface averaged component $[\delta \phi]_\psi$, (b) the $\sin\theta$-component $\delta \hat{\phi}_\text{s1}$, and (c) the $\cos\theta$-component  $\delta \hat{\phi}_\text{c1}$. The data was calculated via \eq\eqref{eq:Fourier-coeff}, over the time interval $[T_{\text{G}} \approx 6000\,\bomci^{-1}, 12\,T_{\text{G}} \approx 72000\,\bomci^{-1}]$ where $T_\text{G} = 2\pi/\omG$. Due to selecting the data via a rectangle function over the stated time interval, the convolution yields $\mathrm{sinc}(\omega)$-shaped artifacts located symmetrically around peaks in the frequency. In accordance with the linear GAM eigenmode structure (\eq\eqref{eq:linear-independent}), the flux-surface averaged and $\sin\theta$-components of the potential contain contributions at the GAM frequency, $\omega \approx \calF \approx \omGo$, seen in figures (a) and (b) respectively. The radial structure of $[\delta \phi]_\psi$ is that of an error function, whose derivative corresponds to the Gaussian radial electric field shown in \fig\ref{fig:init-condition}. Similarly, as determined in the linear system in \eq\eqref{eq:phi-s1}, $\delta \hat{\phi}_\text{s1} \propto \pd_r[\delta\phi]_\psi$ has a Gaussian profile. On the other hand, the linearly independent (\eq\eqref{eq:linear-independent}) $\cos\theta$-component does not have any contribution at GAM frequency. For the zero-frequency and 2nd harmonic components ($\omega \approx 0$ and $\omega \approx 2 \calF$) the picture is reversed. This exactly coincides with what has been derived in \sec\ref{sec:nl-sidebands}, \ie that the nonlinearly generated structures with frequencies $\omega \approx 0$ or $2\calF$ to leading order have poloidal structure $\cos\theta$. The radial profile is compatible with the determined proportionality  $\delta \hat{\phi}_\text{c1} \propto [\delta E_r]_\psi^2/r$ in \eqs\eqref{eq:pot-SGAM} and \eqref{eq:pot-ZF}.}
	\label{fig:FFT-sidebands}
\end{figure}

To further illustrate this, the flux-surface averaged, $\sin\theta$-, and $\cos\theta$-components of the potential given by $[\delta \phi]_\psi$, $\delta \hat{\phi}_\text{s1} = [2\sin\theta \, \delta \phi]_\psi$, and $\delta \hat{\phi}_\text{c1} = [2\cos\theta \, \delta \phi]_\psi$, respectively, are extracted from the nonlinear simulation. By calculating their temporal Fourier coefficients at each radial position $r$, \eg
\begin{align}
	c_\text{\,Fourier}(\omega,r) = \int_{t_1}^{t_2}\!\!\!\!\rd t\ [\delta \phi]_\psi(r,t) e^{\imag \omega t}, \label{eq:Fourier-coeff}
\end{align}
one obtains the data shown in \fig\ref{fig:FFT-sidebands}. It can be observed that only $[\delta \phi]_\psi$ and $\delta \hat{\phi}_\text{s1}$ oscillate at GAM frequency $\omG \approx \calF$. The in the linear system linearly independent component $\delta \hat{\phi}_\text{c1}$ has no component oscillating at GAM frequency $\omG$. Instead, it contains the expected quadratic nonlinear sidebands with frequencies $\omega \approx 0$ and $2\omG$. Furthermore, the 2nd harmonic component is smaller than the zero-frequency component, as expected by the analytical results given in \eqs\eqref{eq:pot-SGAM} and \eqref{eq:pot-ZF}.

Lastly, a quantitative comparison is performed. The real valued analytical potential is constructed using \eqs\eqref{eq:pot-SGAM}, \eqref{eq:pot-ZF} and \eqref{eq:Fourier}
\begin{align}
	\delta \hat{\phi}_\text{c1} = \delta \hat{\phi}_\text{c1}^{\omZ} +  \delta \hat{\phi}_\text{c1}^{2\omG} + \cc = \frac{1}{r\bBo} \frac{\tau_e\hbvdti}{2\omGo^2} \Big( -1 + \frac{1}{2}\cos2\omGo t\Big)[\delta E_{r\text{A}}]_\psi^2. \label{eq:nl-sideband}
\end{align}
Here $[\delta E_{r\text{A}}]_\psi(t)$ is the slowly evolving amplitude of the GAM oscillation (see \eq\eqref{eq:Fourier}) which is computed from the simulation data by means of a root-mean-square average
\begin{align} \label{eq:rms}
	[\delta E_{r\text{A}}]_\psi(t) = \frac{1}{2T_\text{G}}\sqrt{ \int_{t - T_{\text{G}}/2}^{t + T_{\text{G}}/2}\!\!\rd t'\ \big([\delta E_{r}]_\psi(t')\big)^2},
\end{align}
where $T_{\text{G}} = 2\pi/\omG$. 
\begin{figure}[h!]
	\centering
	\includegraphics[width=0.93\textwidth]{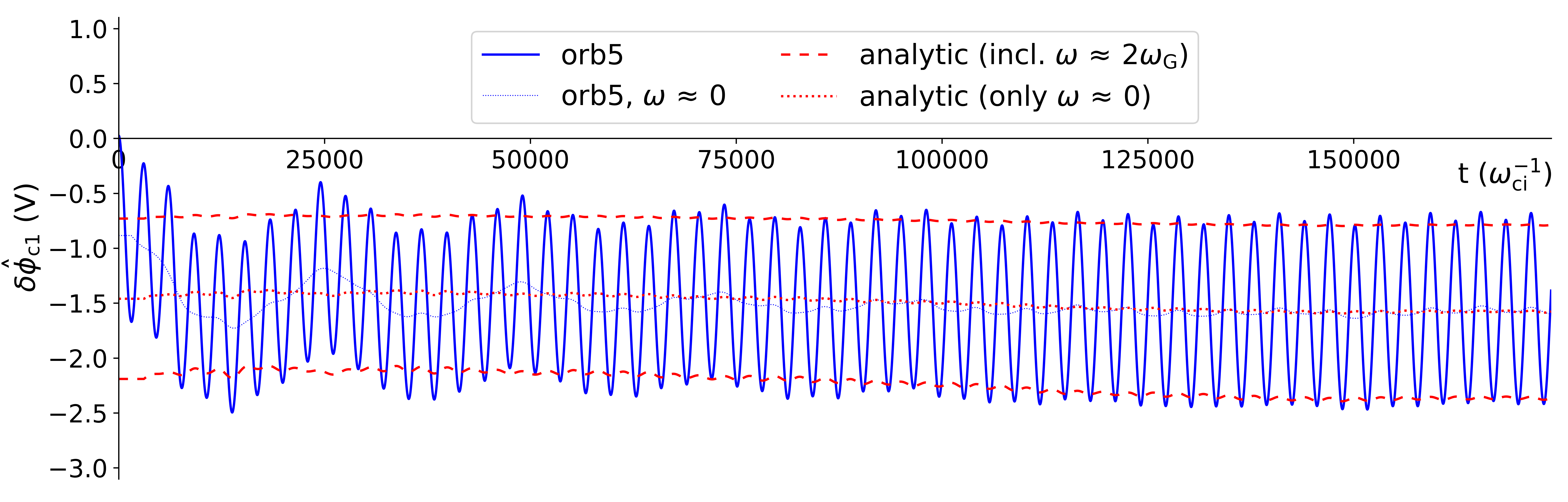}
	\vspace*{-1.0em}
	\caption{Comparison between nonlinear simulation data (\fig\ref{fig:linear-nonlinear-comparison}(b)) and analytical results (\eq\eqref{eq:nl-sideband}) for the strength of the quadratic nonlinear sidebands, captured by the $\cos\theta$-component of $\delta \phi$ at $r = 0.5\,\text{a}$. The upper and lower dashed red lines mark the maximum and minimum of the oscillation of the 2nd harmonic sideband around the zero-frequency component, \ie $\delta \hat{\phi}_\text{c1}^{\omZ} \pm |2 \delta \hat{\phi}_\text{c1}^{2\omG}|$, while the red dotted line represents $\delta \hat{\phi}_\text{c1}^{\omZ}$. During the initial phase ($0 \leq t \leq 75000\,\bomci^{-1}$) the system undergoes a transient which is caused by initializing $\delta \hat{\phi}_{\text{c1}}$ at $0$ instead of $\delta \hat{\phi}_\text{c1}^{\omZ} + |2\delta \hat{\phi}_\text{c1}^{2\omG}|$ as indicated by \eq\eqref{eq:nl-sideband}. The transient is clearly visible from the $\omega\,\approx\,0$-component, which is extracted from the simulation data by averaging over the interval $[t - T_{\text{G}}/2, t + T_{\text{G}}/2]$ around each $t$, where $T_{\text{G}} = 2\pi/\omG$. Afterwards, analytical predictions using the slow evolution of the root-mean-squared GAM amplitude $[\delta E_{r\text{A}}]_\psi(t)$ show close agreement to simulation data.}
	\label{fig:costheta-analytic}
\end{figure}
Quantitative agreement with simulations is observed in \fig\ref{fig:costheta-analytic} for both the oscillating and zero-frequency components of the potential. Since at $t=0$ only an $m=0$ potential is initialized, an initial transient is observed until at $t\approx75000\,\bomci^{-1}$ the analytically predicted value of $\delta \hat{\phi}_\text{c1}$ is reached.

\subsection{Nonlinear frequency shift} \label{sec:sim-NLSE}
The nonlinear shift of the frequency is extracted from the simulation data (\fig\ref{fig:linear-nonlinear-comparison}) by calculating the temporal Fourier coefficients of the (real valued) radial electric field $[\delta E_r]_\psi$ at each radial position $r$, using \eq\eqref{eq:Fourier-coeff} (replacing $[\delta \phi]_\psi \rightarrow [\delta E_r]_\psi$).
In the nonlinear simulation slight modifications of the oscillation envelope are observed for $t \geq 75000\,\bomci^{-1}$ as seen by the decrease of the Gaussian width $\w$ in \fig\ref{fig:linear-nonlinear-comparison}(b). This change of the envelope may be explained by an emerging outward radial drift of the GAM observed both in the linear and nonlinear simulation in \fig\ref{fig:linear-nonlinear-comparison}. As a consequence the data in the interval $[T_{\text{G}} \approx 6000\,\bomci^{-1}, 12\,T_{\text{G}} \approx 72000\,\bomci^{-1}]$ is considered, where this effect is not as pronounced. It is noted that this time window unfortunately overlaps with the transient observed in \fig\ref{fig:costheta-analytic}.

\begin{figure}[h!]
	\centering
	\includegraphics[width=.8\textwidth]{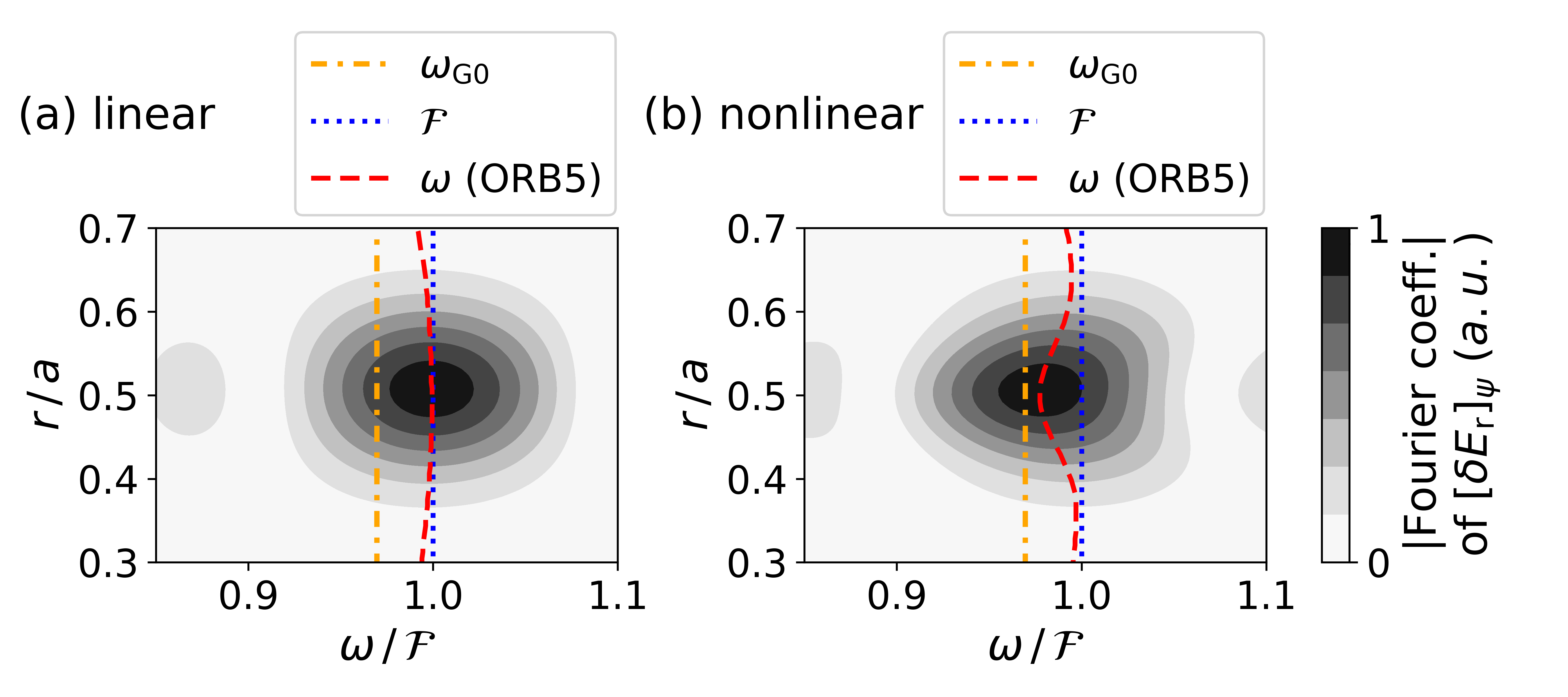}
	\vspace*{-1.0em}
	\caption{Fourier coefficients of the axisymmetric radial electric field $[\delta E_r]_\psi$ extracted from the (a) linear and (b) nonlinear simulations shown in \fig\ref{fig:linear-nonlinear-comparison} in the time interval $[T_{\text{G}} \approx 6000\,\bomci^{-1}, 12\,T_{\text{G}} \approx 72000\,\bomci^{-1}]$, where $T_{\text{G}} = 2\pi/\omG$. The red dashed line represents the radially dependent simulation frequency $\omega(r)$ and is obtained by determining the maximum value of the Fourier coefficient at each $r$, $\max_{\omega}(|c_\text{\,Fourier}(\omega,r)|)$. As a comparison, the lowest order linear GAM frequency $\omGo$, given in \eq\eqref{eq:omGo}, and the linear GAM frequency including $\calO(1/q^2)$ and $\calO(1/q^4)$-corrections, labeled $\calF$ (\eq\eqref{eq:F}) are shown.}
	\label{fig:FFT-tau5}
\end{figure}
The resulting Fourier coefficient data is shown in \fig\ref{fig:FFT-tau5}, where the maximum value at each position $r$, $\max_{\omega}(|c_\text{\,Fourier}(\omega,r)|)$ is highlighted by a red dashed line. The linear simulation result matches $\calF$, representing the linear GAM frequency including $\calO(1/q^2)$ and $\calO(1/q^4)$ corrections (see \eq\eqref{eq:F}) closely, especially in the packet center at $r = 0.5\,\text{a}$. The lowest order frequency $\omGo$ (\eq\eqref{eq:omGo}), on the other hand, differs by $\sim\,3\,\%$. The $\calO(1/q^4)$-corrections are found to not make an observable difference and change $\calF$ by $\sim\,0.4\,\%$, but are still included for consistency in the orderings. For the nonlinear case a shift of the simulation frequency with respect to the linear frequency $\calF$ is retrieved, which is most pronounced at the electric field maximum at $r_0\approx0.5\,a$. For the chosen parameters, it is observed to be of a similar order to the $\calO(1/q^2)$ corrections, in other words $\Delta \omega_{\text{NL}} / (\omGo - \calF) \sim 1$.

\begin{figure}[h!]
	\centering
	\includegraphics[width=.8\textwidth]{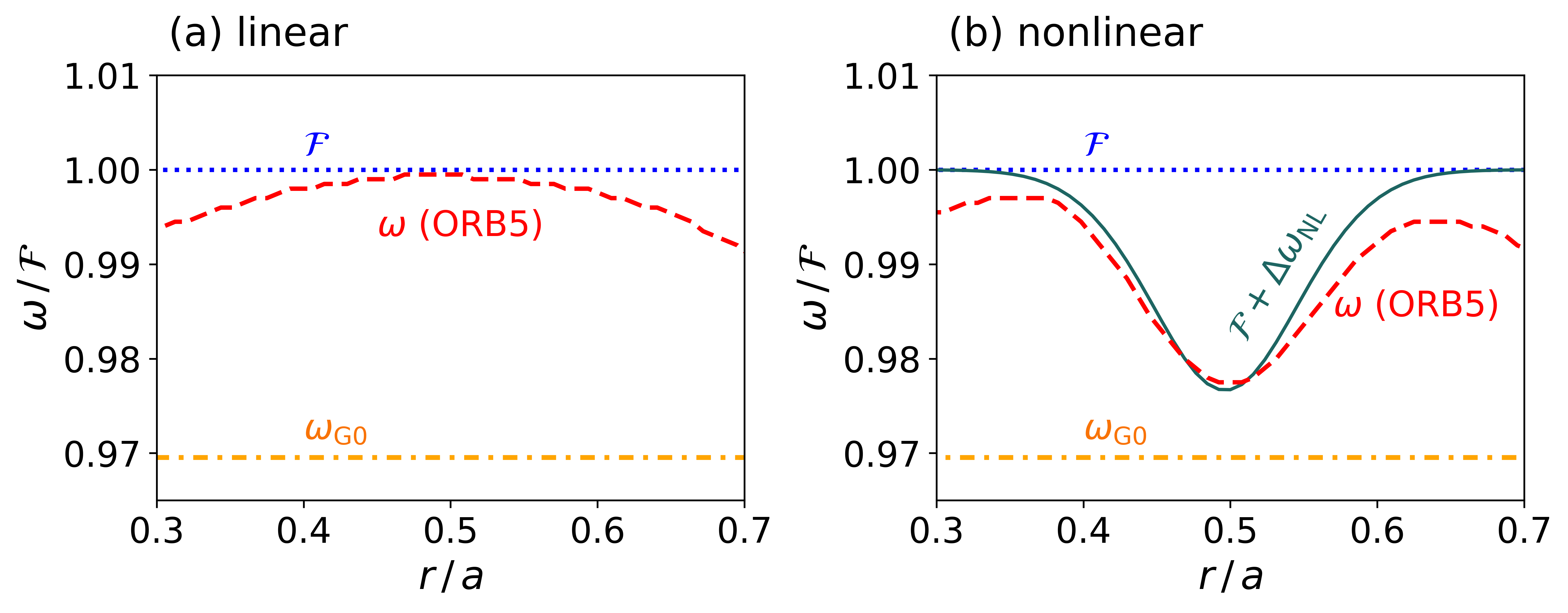}
	\vspace*{-0.8em}
	\caption{Comparison between extracted frequency from (a) the linear and (b) nonlinear ORB5 simulation to theory. The nonlinear frequency shift $\Delta \omega_\text{NL} = -\alNL [\delta E_{r\text{A}}]_\psi^2$, given by \eq\eqref{eq:nonlin-disp-rel-dispersionless} and shown by a solid green line, is recovered from the simulation frequency $\omega$, represented by the dashed red line, while the linear results $\calF$ (\eq\eqref{eq:F}) and $\omGo$ (\eq\eqref{eq:omGo}) do not have radial dependency.}
	\label{fig:nl-frequency-shift-analytic}
\end{figure}

\Fig\ref{fig:nl-frequency-shift-analytic} compares the from simulations extracted frequency $\omega$ (\fig\ref{fig:FFT-tau5}) to the analytically derived nonlinear dispersion relation, given in the dispersionless scenario here by \eq\eqref{eq:nonlin-disp-rel-dispersionless}. The radial electric field in the analytical formula is obtained by the root-mean-square average (see \eq\eqref{eq:rms}) over the previously specified interval $[T_{\text{G}} \approx 6000\,\bomci^{-1}, 12\,T_{\text{G}} \approx 72000\,\bomci^{-1}]$. The quantitative agreement between the derived nonlinear frequency shift $\Delta \omega_\text{NL}$ is excellent as seen in \fig\ref{fig:nl-frequency-shift-analytic}(b), specifically at the center of the packet at $r \approx 0.5\,\text{a}$. While the frequency is slightly mismatched at the edges, this effect is also present in the linear case (a), and hence this does not detract from the nonlinear agreement. It is noted that, both in the linear and nonlinear case, agreement between simulations and analytical theory is surprisingly accurate. For example, the neglected $\calO(\veps)$-effects are known to yield a linear correction of the form $\omega_\veps \approx \calF (1 - 0.75\,\veps^2)$ \cite{gao2010plasma}\footnote{See \eq(28) therein, using $\kappa = 1$.}. For $\veps = 0.05$ at the Gaussian center this amounts to a reduction of the GAM frequency by approximately $0.2\,\%$. This constant offset is apparently absent in the center of \fig\ref{fig:nl-frequency-shift-analytic}(a) and (b). Similarly, discrepancies due to the no-mirror-force approximation adopted in the nonlinear analytical calculation, which is also assumed to introduce corrections at order $\calO(\veps)$, are not observed. The transient observed in \fig\ref{fig:costheta-analytic} should also affect the results. Further comparisons are needed to confirm the derived analytical result.

\begin{figure}[h!]
	\centering
	\includegraphics[width=1\textwidth]{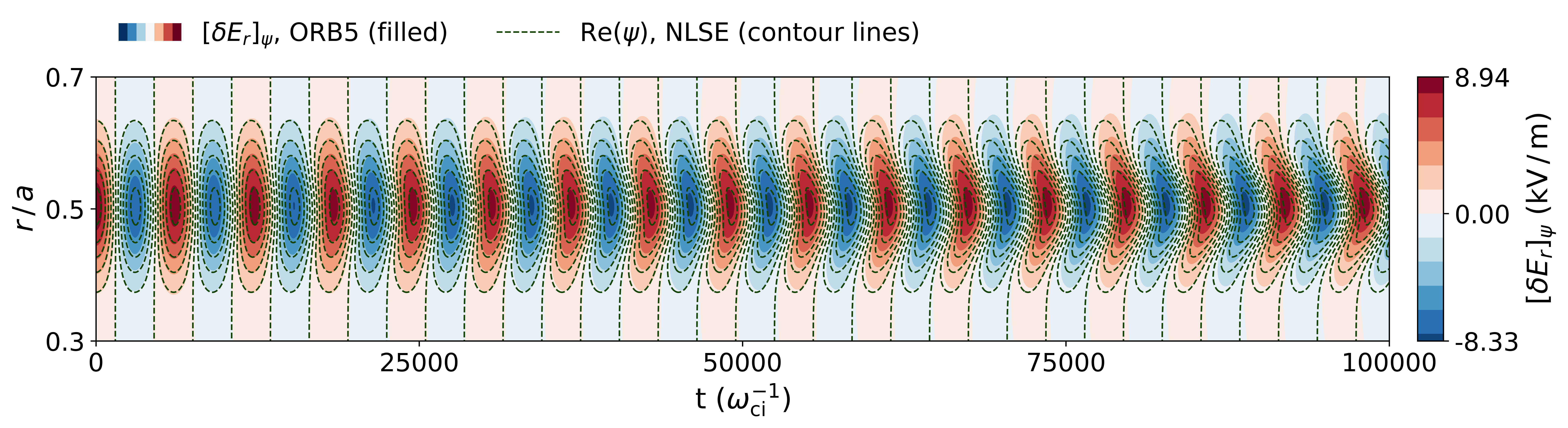}
	\vspace*{-0.5em}
	\caption{Comparison between nonlinear simulation results of GAMs from ORB5 (filled contours) and the nonlinear Schrödinger equation (dashed contour lines), \eq\eqref{eq:NLSE}, using analytical expressions for $\calF$ (\eq\eqref{eq:F}), $\calG$ (\eq\eqref{eq:G}) and $\alNL$ (\eq\eqref{eq:alNL}). The NLSE amplitude was adjusted by $5\,\%$ to account for an initial drop in amplitude in the gyrokinetic simulation, which is explained by an initial transient. Agreement between simulation and theory is good, similarly to \fig\ref{fig:nl-frequency-shift-analytic}.}
	\label{fig:NLSE-comparison}
\end{figure}

Lastly, \fig\ref{fig:NLSE-comparison} presents a comparison of the dynamics of the NLSE derived in \eq\eqref{eq:NLSE} with the gyrokinetic ORB5 simulation. The NLSE is solved numerically via the split-step solver introduced in \Refr\cite{korger2025modulational}. In the gyrokinetic simulation an initial transient reduces the amplitude of the flux-surface averaged electric field $[\delta E_r]_\psi$ by about $5\,\%$. As this effect is not part of the NLSE dynamics, the initial amplitude in the NLSE was lowered by $5\,\%$ accordingly. Agreement between the reduced model and gyrokinetic simulation is high at the packet center ($r\approx0.5\,\text{a}$), and decreases toward the edges of the Gaussian ($r \approx 0.35\,\text{a}$ and $0.65\,\text{a}$), matching the observations of \fig\ref{fig:nl-frequency-shift-analytic}.

\section{Conclusions} \label{sec:conclusions}
In this work, a nonlinear correction to the dispersion relation of geodesic acoustic modes (GAMs) has been perturbatively derived from gyrokinetic theory. Together with linear effects the result explicitly shows that the GAM radial electric field is described by a cubic nonlinear Schrödinger equation (NLSE) (\eq\eqref{eq:NLSE}). The derivation was carried out in the ``no-mirror-force'' approximation (\sec\ref{sec:assumptions}) which is assumed to be appropriate for a large aspect ratio tokamak.

The derived nonlinear correction results in a downshift $\Delta \omega_{\text{NL}}$ of the GAM frequency, which is proportional to the squared GAM electric field oscillation amplitude, $\Delta \omega_{\text{NL}} = -\alNL[\delta E_{r\text{A}}]_\psi^2$, as expressed in \eq\eqref{eq:alNL}. The retrieved proportionality coefficient $\alNL$ has a radial dependency $1/r^2$, confirming observations from previous numerical studies \cite{korger2025modulational}. 

The negative sign of the frequency shift furthermore confirms that GAMs exhibit ``self-focusing'' dynamics in the regime of anomalous dispersion ($\calG > 0$), where nonlinear and linear dispersive effects counteract each other. For the adopted dispersion coefficient, which is defined in \eq\eqref{eq:G}, a positive value $\calG > 0$ is obtained when the electron to ion temperature ratio $\tau_e = \Te / \Ti < 5.45$. Corresponding phenomena such as solitons are therefore possible \cite{poli2021}.

Two nonlinear channels have been identified to contribute to GAM self-interaction (see \figs\ref{fig:NLSE-coupling} and \ref{fig:physical-overview}), which were found to have opposing effects. In the considered limit, the self-interaction enabled by the second harmonic  structure causes an upshift of the GAM frequency, which is overwhelmed by the downshift from the zero-frequency channel that is four times stronger (\sec\ref{sec:cubic-qn-equation}).

The retrieved dominance of the zero-frequency channel is not immediately obvious, due to the specifics within the nonlinear coupling of GAMs to the zero-frequency structure (\sec\ref{sec:zero-frequency}). We want to highlight that this coupling was enabled by a contribution (\eq\eqref{eq:l=1-first-eq}) which is usually neglected, as on a surface level it leads to higher order corrections. In the specific case studied in this work, this contribution 
yields the leading order result, due to asymmetry in the parallel velocity of the leading order quadratic nonlinear term representing GAM self-interaction, $N.L._i^{\omega\,\approx\,0} \propto v_\parallel$ (\eq\eqref{eq:quadratic-nl-source}), as well as a cancellation within the nonlinear source. This illustrates the importance of assessing the nonlinear sources together with the corresponding kinetic response.

The explicit nonlinear coefficient $\alNL$ (\eq\eqref{eq:alNL}) derived in this study represents the no-mirror-force limit of the more general gyrokinetic framework of \Refr\cite{falessi2023nonlinear}. In general toroidal geometry, the cancellation identity (\app\ref{app:nonlinear-cancellation}) used multiple times throughout the calculation depends on the particle orbital dynamics and on the ordering of the relevant frequencies, as discussed in \app\ref{app:general-structure}. In particular, trapped and barely passing particles may play an important role in the zero-frequency channel. A systematic investigation of these effects, requiring a consistent treatment of the bounce/transit-averaged nonlinear response, is left to future work.

Nonlinear gyrokinetic simulations performed with the particle-in-cell code ORB5 were shown to quantitatively retrieve all results along the analytical derivation. The intermediately derived quadratic nonlinear structures (\sec\ref{sec:nl-sidebands}) were demonstrated to agree with analytical results, as presented in \figs\ref{fig:dFi-twist}-\ref{fig:costheta-analytic}. The nonlinear frequency shift $\Delta \omega_{\text{NL}}$ is observed in simulations (\fig\ref{fig:FFT-tau5}) and is found to quantitatively agree with analytical results as seen in \fig\ref{fig:nl-frequency-shift-analytic}(b), thus confirming the cubic self-interaction of GAMs. Expected differences due to finite aspect ratio $\veps = r /R_0 = 0.05$ between simulations and analytical results (where $\calO(\veps)$-effects were neglected), were not observed (\fig\ref{fig:nl-frequency-shift-analytic}(a) and (b)). A NLSE simulation using the self-consistently derived coefficients $\calF$, $\calG (= 0)$ and $\alNL$ was shown to match gyrokinetic simulation results (\fig\ref{fig:NLSE-comparison}). 

Indeed, the retrieved excellent numerical agreement in this study naturally raises the question: Why is the no-mirror-force approximation so accurate for the chosen simulation parameters, despite the potentially important contribution of general particle orbital dynamics (discussed in \app\ref{app:general-structure}) which are neglected? There are several possibilities: the trapped- and barely-passing-particle contributions may be small for the selected parameters, further cancellations may occur, or different corrections may compensate each other. Additional simulations venturing into smaller aspect ratios should investigate these possibilities in the future.

In experiments, the nonlinear correction is expected to be small compared to the oscillation timescale. The analytical prediction yields $\Delta \omega_\text{NL}/\omGo \approx -0.001\,\%$ for ASDEX Upgrade shot \#20856 \cite{conway2008amplitude} (see \sec\ref{sec:cubic-nonlin-disp-rel}). However, if the nonlinear correction is of a similar timescale as the linear dispersive effects (associated with $\calG k_r^2/2$ in \eq\eqref{eq:nonlin-disp-rel}), the GAM envelope dynamics are still significantly affected, as discussed in \Refr\cite{poli2021}. To simplify the comparison between analytical theory and simulations in this study, simulation parameters were chosen where dispersive effects are negligible and nonlinear effects are strong, noting $\Delta \omega_\text{NL}/\omGo \approx -2\,\%$ (as seen in \fig\ref{fig:nl-frequency-shift-analytic}).

A natural next step is the extension of the presented numerical analysis to the dispersive regime, \ie linear dispersion coefficient $\calG \neq 0$. There, it can be determined whether the nonlinear effects can compete with the linear dispersion under experimentally relevant conditions. Such an extension is, however, not straightforward as prior studies have determined that for anomalous dispersion ($\calG > 0$, $\tau_e < 5.45$) the corresponding self-focusing NLSE dynamics produce high-$k_r$ components in the radial spectrum of the envelope \cite{korger2025modulational, poliPreparation}. These are more susceptible to damping, which therefore needs to be included. 

To ensure validity of the analytical results, a more extensive benchmark should be performed using a wider range of parameters and gyrokinetic codes. As the underlying setup of a Rosenbluth-Hinton test has been widely implemented in other projects, we expect the approach presented in \sec\ref{sec:simulations} to be readily transferable. 

On the analytical side, future work should aim to generalize the presented derivation, by first including $\calO(\veps)$-effects and then considering a more general geometry, equilibrium distribution function, and resonances leading to nonlinear damping. Effects from sources such as drift wave turbulence may also be addressed, as studied \eg in \Refr\cite{chen2022soliton}.

\appendix

\include{chapters/appendix}

\ack{The authors thank G. D. Conway for his support and fruitful discussions concerning experimental measurements of GAMs, and F. Antlitz for valuable feedback on the manuscript.}

\funding{This work has been carried out within the framework of the EUROfusion Consortium, funded by the European Union via the Euratom Research and Training Programme (Grant Agreement No 101052200 –EUROfusion). Views and opinions expressed are however those of the author(s) only and do not necessarily reflect those of the European Union or the European Commission. Neither the European Union nor the European Commission can be held responsible for them.}


\data{Simulation data is available from the authors under reasonable request.}

\suppdata{A Mathematica script solving the linear GAM eigenmode in the considered limits is provided, as outlined in \app\ref{app:linear-details}.}

\bibliographystyle{unsrturl}
\bibliography{chapters/referenzen}

\end{document}

%% file: chapters/abbreveations.tex
\newlength{\matrixDistance}
\newlength{\schematicDistance}
\def\Fig{Fig.\ }	
\def\fig{fig.\ }	
\def\figs{figs.\ }	
\def\tab{tab.\ }	
\def\sec{sec.\ }	
\def\secs{secs.\ }	
\def\Sec{Sec.\ }	
\def\Secs{Secs.\ }

\def\app{app.\ }	
	
\newcommand{\Refr}{Ref.\ }
\newcommand{\Refrs}{Refs.\ }

\def\eq{eq.~\hspace*{-.2em}}	
\def\eqs{eqs.~\hspace*{-.2em}}
\def\Eq{Eq.~\hspace*{-.2em}}

\newcommand{\eg}{e.g.\ }
\newcommand{\ie}{i.e.\ }

\def\Rea{\mbox{Re}}

\def\imag{\mathrm{i}}

\def\veps{\varepsilon}

\newcommand{\TT}{\intercal}

\def\vvd{\vect{v}_{\text{d}}}
\def\vd{v_{\text{d}}}
\def\bvvd{\bar{\vect{v}}_{\text{d}}}

\def\hvd{\hat{v}_{\text{d}r}}
\def\vdr{v_{\text{d}r}}

\def\hbvd{\hat{\bar{v}}_{\text{d}}}
\def\hbvds{\hat{\bar{v}}_{\text{d}s}}
\def\hbvdi{\hat{\bar{v}}_{\text{di}}}
\def\hbvde{\hat{\bar{v}}_{\text{de}}}

\def\hbvdti{\hat{\bar{v}}_{\text{dti}}}

\def\vths{v_{\text{t}s}}
\def\vthe{v_{\text{te}}}
\def\vthi{v_{\text{ti}}}

\def\vExB{\vect{v}_{E\times B}}

\def\cc{\text{cc.}}
\def\LGK{\mathcal{L}_\text{GK}}

\def\nablapara{\nabla_\parallel}

\newcommand\vnab{\vect{\nabla}}

\newcommand\vB{\vec{B}}

\newcommand\vE{\vect{E}}

\newcommand\he{\vect{\hat{e}}}

\newcommand\vv{\vect{v}}

\newcommand\rLs{\rho_{\text{L}s}}
\newcommand\rLi{\rho_{\text{Li}}}
\newcommand\rLe{\rho_{\text{Le}}}

\newcommand\rTi{\rho_{\text{ti}}}

\newcommand\ms{m_{s}}
\newcommand\mi{m_{\text{i}}}
\newcommand\me{m_{\text{e}}}

\newcommand\Ts{T_{s}}
\newcommand\Ti{T_{\text{i}}}
\newcommand\Te{T_{\text{e}}}

\newcommand\es{e_{s}}

\newcommand\ol[1]{\overline{#1}}

\newcommand\ub[1]{\underbrace{#1}}

\newcommand\dFi{\delta F_i}
\newcommand\dFe{\delta F_e}
\newcommand\dFs{\delta F_s}

\newcommand\LL{\text{(L)}}
\newcommand\NL{\text{(NL)}}

\newcommand\vect[1]{\ensuremath{\mathbf{#1}}}
\def\vB{\vect{B}}
\def\Bo{\bar{B}_0}

\def\bBo{\Bo}

\def\omR{\omega_\text{R}}
\def\omG{\omega_{\text{G}}}
\def\omGo{\omega_{\text{G}0}}
\def\omGR{\omega_{\text{GR}}}
\def\omGi{\omega_{\text{G}1}}
\def\omGii{\omega_{\text{G}2}}
\def\omZ{\omega_{\text{Z}}}
\def\omZR{\omega_{\text{ZR}}}

\def\gammaG{\gamma_{\text{G}}}

\def\gammaZ{\gamma_{\text{Z}}}

\def\Qi{Q_{\text{i}}}
\def\bQi{\bar{Q}_{\text{i}}}

\def\ombi{\omega_{bi}}

\def\omci{\omega_{\text{ci}}}

\def\bomcs{\bar{\omega}_{\text{c}s}}
\def\bomci{\bar{\omega}_{\text{ci}}}
\def\bomce{\bar{\omega}_{\text{ce}}}

\def\bv{\bar{v}}
\def\bFs{\bar{F}_{0s}}
\def\bFe{\bar{F}_{0\text{e}}}
\def\bFi{\bar{F}_{0\text{i}}}
\def\dFs{\delta F_s}
\def\dFe{\delta F_{\text{e}}}
\def\dFi{\delta F_{\text{i}}}
\def\dgs{\delta g_s}
\def\dge{\delta g_{\text{e}}}
\def\dgi{\delta g_{\text{i}}}

\def\dgBi{\delta g_{\text{Bi}}}

\def\Joi{J_{0\text{i}}}
\def\Joe{J_{0\text{e}}}
\def\Jos{J_{0s}}
\def\bJoi{\bar{J}_{0\text{i}}}

\def\bJos{\bar{J}_{0s}}

\def\alNL{\alpha_\text{NL}}
\def\vthc{\vartheta_\text{c}}

\def\w{\textit{w}}

\def\pd{\partial}
\def\rd{\mathrm{d}}

\def\hsig{\hat{\sigma}}

\def\calB{{\cal B}}

\def\calD{{\cal D}}
\def\calE{{\cal E}}
\def\calF{{\cal F}}
\def\calG{{\cal G}}
\def\calJ{{\cal J}}

\def\calO{{\cal O}}

\newcommand{\be}{\begin{equation}}
	\newcommand{\ee}{\end{equation}}
\newcommand{\bdm}{\begin{displaymath}}
	\newcommand{\edm}{\end{displaymath}}
\newcommand{\bea}{\begin{eqnarray}}
	\newcommand{\eea}{\end{eqnarray}}

\newcommand{\SVGlabelsize}{\fontsize{9}{2}\selectfont}
\newcommand{\SVGunitsize}{\fontsize{7}{2}\selectfont}
\newcommand{\SVGmidsize}{\fontsize{3}{2}\selectfont}


%% file: figures/NL-GAM-Couplingsv2-5.pdf_tex
\begingroup%
  \makeatletter%
  \providecommand\color[2][]{%
    \errmessage{(Inkscape) Color is used for the text in Inkscape, but the package 'color.sty' is not loaded}%
    \renewcommand\color[2][]{}%
  }%
  \providecommand\transparent[1]{%
    \errmessage{(Inkscape) Transparency is used (non-zero) for the text in Inkscape, but the package 'transparent.sty' is not loaded}%
    \renewcommand\transparent[1]{}%
  }%
  \providecommand\rotatebox[2]{#2}%
  \newcommand*\fsize{\dimexpr\f@size pt\relax}%
  \newcommand*\lineheight[1]{\fontsize{\fsize}{#1\fsize}\selectfont}%
  \ifx\svgwidth\undefined%
    \setlength{\unitlength}{603.6573371bp}%
    \ifx\svgscale\undefined%
      \relax%
    \else%
      \setlength{\unitlength}{\unitlength * \real{\svgscale}}%
    \fi%
  \else%
    \setlength{\unitlength}{\svgwidth}%
  \fi%
  \global\let\svgwidth\undefined%
  \global\let\svgscale\undefined%
  \makeatother%
  \begin{picture}(1,0.43893458)%
    \lineheight{1}%
    \setlength\tabcolsep{0pt}%
    
    \put(-0.00028147,0.33617772){\color[rgb]{0,0,0}\makebox(0,0)[lt]{\lineheight{1.25}\smash{\begin{tabular}[t]{l}\SVGlabelsize GAM potential\\\SVGlabelsize $\delta \phi = \delta \Phi \,e^{-\imag\omG t} + \cc$\end{tabular}}}}%
    \put(-0.00028853,0.12697943){\color[rgb]{0,0,0}\makebox(0,0)[lt]{\lineheight{1.25}\smash{\begin{tabular}[t]{l}\SVGlabelsize $\delta \phi = \delta \Phi \,e^{-\imag\omG t} + \cc$\\ \SVGlabelsize GAM potential\\\end{tabular}}}}%
    
    \put(0.14373587,0.24725078){\color[rgb]{0,0,0}\makebox(0,0)[lt]{\lineheight{1.25}\smash{\begin{tabular}[t]{l}\SVGlabelsize \hspace{-.8em}$\delta \vExB$\end{tabular}}}}%
    \put(0.1440734,0.18928627){\color[rgb]{0,0,0}\makebox(0,0)[lt]{\lineheight{1.25}\smash{\begin{tabular}[t]{l}\SVGlabelsize $\dFs^{\LL}$\end{tabular}}}}%
    
    \put(0.46350087,0.33617772){\color[rgb]{0,0,0}\makebox(0,0)[t]{\lineheight{1.25}\smash{\begin{tabular}[t]{c}\SVGlabelsize 2nd harmonic structure\\\SVGlabelsize $\omega \approx 2\omG$\end{tabular}}}}%
    \put(0.46350088,0.12697952){\color[rgb]{0,0,0}\makebox(0,0)[t]{\lineheight{1.25}\smash{\begin{tabular}[t]{c}\SVGlabelsize $\omega \approx 0$\\ \SVGlabelsize zero freq. structure\end{tabular}}}}%

    \put(0.34144259,0.24725079){\color[rgb]{0,0,0}\makebox(0,0)[lt]{\lineheight{1.25}\smash{\begin{tabular}[t]{l}\SVGlabelsize $\big(\delta \Phi\hspace{.06em}\big)^2 \,e^{-2\imag\omG t} + \cc$\end{tabular}}}}%
    \put(0.34144561,0.18928627){\color[rgb]{0,0,0}\makebox(0,0)[lt]{\lineheight{1.25}\smash{\begin{tabular}[t]{l}\SVGlabelsize $\big|\delta \Phi\hspace{.06em}\big|^2 \,\text{const.}$\end{tabular}}}}%
    
    \put(0.50128167,0.00021113){\color[rgb]{0,0,0}\makebox(0,0)[lt]{\lineheight{1.25}\smash{\begin{tabular}[t]{l} \SVGlabelsize GAM \\\end{tabular}}}}%
    \put(0.50185464,0.42789834){\color[rgb]{0,0,0}\makebox(0,0)[lt]{\lineheight{1.25}\smash{\begin{tabular}[t]{l} \SVGlabelsize GAM \\\end{tabular}}}}%
    
    \put(0.74870625,0.38798333){\color[rgb]{0,0,0}\makebox(0,0)[lt]{\lineheight{1.25}\smash{\begin{tabular}[t]{l} \SVGlabelsize GAM {\SVGlabelsize$N.L. \propto \big|\delta \Phi\hspace{.06em}\big|^2 \,\delta \Phi \,e^{-\imag\omG t}$} \\\end{tabular}}}}%
    \put(0.74870625,0.35298333){\color[rgb]{0,0,0}\makebox(0,0)[lt]{\lineheight{1.25}\smash{\begin{tabular}[t]{l} \hspace{6.1em}\SVGlabelsize $+ \ \cc$\\\end{tabular}}}}%

    \put(0.74870625,0.03994197){\color[rgb]{0,0,0}\makebox(0,0)[lt]{\lineheight{1.25}\smash{\begin{tabular}[t]{l} \SVGlabelsize GAM  {\SVGlabelsize $N.L. \propto \big|\delta \Phi\hspace{.06em}\big|^2 \delta \Phi \,e^{-\imag\omG t}$}\\\end{tabular}}}}%
    \put(0.74870625,0.005){\color[rgb]{0,0,0}\makebox(0,0)[lt]{\lineheight{1.25}\smash{\begin{tabular}[t]{l} \hspace{6.1em}\SVGlabelsize $+ \ \cc$\\\end{tabular}}}}%
    
    \put(0.22241591,0.21475785){\color[rgb]{0,0,0}\makebox(0,0)[lt]{\lineheight{1.25}\smash{\begin{tabular}[t]{l}\SVGlabelsize NL\end{tabular}}}}%
    \put(0.63819414,0.0406374){\color[rgb]{0,0,0}\makebox(0,0)[lt]{\lineheight{1.25}\smash{\begin{tabular}[t]{l}\SVGlabelsize NL\end{tabular}}}}%
    \put(0.63819414,0.38867868){\color[rgb]{0,0,0}\makebox(0,0)[lt]{\lineheight{1.25}\smash{\begin{tabular}[t]{l}\SVGlabelsize NL\end{tabular}}}}%
    
    \put(0,0){\includegraphics[width=\unitlength,page=1]{NL-GAM-Couplingsv2-5.pdf}}%
    \put(0,0){\includegraphics[width=\unitlength,page=2]{NL-GAM-Couplingsv2-5.pdf}}%
    \put(0,0){\includegraphics[width=\unitlength,page=3]{NL-GAM-Couplingsv2-5.pdf}}%
    \put(0,0){\includegraphics[width=\unitlength,page=4]{NL-GAM-Couplingsv2-5.pdf}}%
    \put(0,0){\includegraphics[width=\unitlength,page=5]{NL-GAM-Couplingsv2-5.pdf}}%
    \put(0,0){\includegraphics[width=\unitlength,page=6]{NL-GAM-Couplingsv2-5.pdf}}%
    \put(0,0){\includegraphics[width=\unitlength,page=7]{NL-GAM-Couplingsv2-5.pdf}}%
  \end{picture}%
\endgroup%

%% file: figures/physics-mechanism-diagram-3cols.pdf_tex
\begingroup%
  \makeatletter%
  \providecommand\color[2][]{%
    \errmessage{(Inkscape) Color is used for the text in Inkscape, but the package 'color.sty' is not loaded}%
    \renewcommand\color[2][]{}%
  }%
  \providecommand\transparent[1]{%
    \errmessage{(Inkscape) Transparency is used (non-zero) for the text in Inkscape, but the package 'transparent.sty' is not loaded}%
    \renewcommand\transparent[1]{}%
  }%
  \providecommand\rotatebox[2]{#2}%
  \newcommand*\fsize{\dimexpr\f@size pt\relax}%
  \newcommand*\lineheight[1]{\fontsize{\fsize}{#1\fsize}\selectfont}%
  \ifx\svgwidth\undefined%
    \setlength{\unitlength}{575.36036214bp}%
    \ifx\svgscale\undefined%
      \relax%
    \else%
      \setlength{\unitlength}{\unitlength * \real{\svgscale}}%
    \fi%
  \else%
    \setlength{\unitlength}{\svgwidth}%
  \fi%
  \global\let\svgwidth\undefined%
  \global\let\svgscale\undefined%
  \makeatother%
  \begin{picture}(1,0.54048499)%
    \lineheight{1}%
    \setlength\tabcolsep{0pt}%
    \put(0,0){\includegraphics[width=\unitlength,page=1]{physics-mechanism-diagram-3cols.pdf}}%
    \put(0.44717745,0.43389933){\color[rgb]{0,0,0}\makebox(0,0)[t]{\lineheight{1.25}\smash{\begin{tabular}[t]{c}\SVGlabelsize \textbf{Linear density sideband} \\[\schematicDistance]\\\SVGunitsize $\dFi^{\LL,\omega_{\scalebox{0.6}{\text{G}}}}\propto [\delta E_r^{\omega_{\scalebox{0.6}{\text{G}}}}]_\psi \sin\theta$, \eq\eqref{eq:dFi-lin}\end{tabular}}}}%
    \put(0.84023767,0.31565628){\color[rgb]{0,0,0}\makebox(0,0)[t]{\lineheight{1.25}\smash{\begin{tabular}[t]{c}\SVGlabelsize \textbf{2nd harmonic sideband} \\[\schematicDistance]\\\SVGunitsize $\dFi^{2\omega_{\scalebox{0.6}{\text{G}}}}\propto[\delta E_r^{\omega_{\scalebox{0.6}{\text{G}}}}]_\psi^2 \cos\theta$, \eq\eqref{eq:dFi-SGAM}\end{tabular}}}}%
    \put(0.8425605,0.37470755){\color[rgb]{0.38823529,0.38823529,0.38823529}\makebox(0,0)[t]{\lineheight{1.25}\smash{\begin{tabular}[t]{c}\SVGlabelsize \text{Quadratic nonlinear sidebands}\end{tabular}}}}%
    \put(0.8401758,0.21303959){\color[rgb]{0,0,0}\makebox(0,0)[t]{\lineheight{1.25}\smash{\begin{tabular}[t]{c}\SVGlabelsize \textbf{Zero frequency sideband} \\[\schematicDistance]\\\SVGunitsize $\dFi^{\omega_{\scalebox{0.6}{\text{Z}}}}\propto |[\delta E_r^{\omega_{\scalebox{0.6}{\text{G}}}}]_\psi|^2 \cos\theta$, \eq\eqref{eq:dFi-ZF}\end{tabular}}}}%
    \put(0.10691231,0.50143094){\color[rgb]{0,0,0}\makebox(0,0)[t]{\lineheight{1.25}\smash{\begin{tabular}[t]{c}$\boldsymbol{m = 0}$\end{tabular}}}}%
    \put(0.44679351,0.50143094){\color[rgb]{0,0,0}\makebox(0,0)[t]{\lineheight{1.25}\smash{\begin{tabular}[t]{c}$\boldsymbol{\sin\theta}$\end{tabular}}}}%
    \put(0.83985379,0.50143094){\color[rgb]{0,0,0}\makebox(0,0)[t]{\lineheight{1.25}\smash{\begin{tabular}[t]{c}$\boldsymbol{\cos\theta}$\end{tabular}}}}%
    \put(0,0){\includegraphics[width=\unitlength,page=2]{physics-mechanism-diagram-3cols.pdf}}%
    \put(0.44707382,0.10033369){\color[rgb]{0,0,0}\makebox(0,0)[t]{\lineheight{1.25}\smash{\begin{tabular}[t]{c}\SVGlabelsize \textbf{Cubic nonlinear source} \\[-1.2em]\\\SVGunitsize $N.L._i^{\omega_{\scalebox{0.6}{\text{G}}}} \!\propto \big|[\delta E_r^{\omega_{\scalebox{0.6}{\text{G}}}}]_\psi\big|^2[\delta E_r^{\omega_{\scalebox{0.6}{\text{G}}}}]_\psi$ \\[-1.3em]\\\SVGunitsize $\times \sin\theta$, \eqs\eqref{eq:cubic-NL-ZF} and \eqref{eq:cubic-NL-SGAM} \end{tabular}}}}%
    \put(0.25121035,0.1049263){\color[rgb]{0.83921569,0.24705882,0.24705882}\makebox(0,0)[t]{\lineheight{1.25}\smash{\begin{tabular}[t]{c}\SVGunitsize magnetic \\[-1.5em]\\\SVGunitsize drift\end{tabular}}}}%
    \put(0.25107111,0.05281169){\color[rgb]{0.83921569,0.24705882,0.24705882}\makebox(0,0)[t]{\lineheight{1.25}\smash{\begin{tabular}[t]{c}\SVGunitsize 2 channels: \\[-1.5em]\\\SVGunitsize \eqs\eqref{eq:coupling-m0-higherorder},  \eqref{eq:coupling-m0-sintheta}\end{tabular}}}}%
    \put(0.25121035,0.4486305){\color[rgb]{0.83921569,0.24705882,0.24705882}\makebox(0,0)[t]{\lineheight{1.25}\smash{\begin{tabular}[t]{c}\SVGunitsize magnetic \\[-1.5em]\\\SVGunitsize drift\end{tabular}}}}%
    \put(0.42738557,0.31657454){\color[rgb]{0.24705882,0.46666667,0.83921569}\makebox(0,0)[t]{\lineheight{1.25}\smash{\begin{tabular}[t]{c}\SVGunitsize poloidal $\vE\!\times\!\vB$-drift \\[-1.4em]\\\SVGunitsize by GAM potential\end{tabular}}}}%
    \put(0.42738557,0.19939942){\color[rgb]{0.24705882,0.46666667,0.83921569}\makebox(0,0)[t]{\lineheight{1.25}\smash{\begin{tabular}[t]{c}\SVGunitsize poloidal $\vE\!\times\!\vB$-drift \\[-1.4em]\\\SVGunitsize by GAM potential\end{tabular}}}}%
    \put(0,0){\includegraphics[width=\unitlength,page=3]{physics-mechanism-diagram-3cols.pdf}}%
    \put(0.10717997,0.27983866){\color[rgb]{0,0,0}\makebox(0,0)[t]{\lineheight{1.25}\smash{\begin{tabular}[t]{c}\SVGlabelsize \textbf{GAM}\\[\schematicDistance]\\\SVGlabelsize \textbf{potential}\\[\schematicDistance]\\\SVGlabelsize $[\delta \phi^{\omega_{\text{\SVGmidsize G}}}]_\psi$\end{tabular}}}}%
  \end{picture}%
\endgroup%

%% file: chapters/appendix.tex
\section{ General structure of the nonlinear GAM response } \label{app:general-structure}
The explicit calculation presented in this work is a particular limit of the generalized expression introduced in \eq(A.3) of \Refr\cite{falessi2023nonlinear}. Specifically, as introduced in \sec\ref{sec:assumptions}, a no-mirror force approach was employed here which simplifies the orbit-averages to flux-surface averages. Now, the full dynamics are reconsidered.

The general form of the nonlinear contribution to the flux-surface averaged GAM quasineutrality equation (the right-hand side of \eq(A.3) of \Refr\cite{falessi2023nonlinear}) reads
\begin{align}
	 -\sum_s \Big[ \big\langle \es \Jos \dgs^{\NL,\omG} \big\rangle_v \Big]_\psi &= \nonumber \\
	&\hspace{-9em} \frac{4\pi^2}{V'_\psi}\sum_s \sum_{\hsig\,=\,\pm1}\, \int_0^\infty \hspace{-1em} \rd\calE \int_0^{\calE/B_0}\hspace{-2em}\rd\mu \,\tau_{bs}\es \sum_{l\,=\,-\infty}^\infty \frac{\imag}{\omG - l \omega_{bs}} \ \overline{\rule{0pt}{1.5ex} \cos l\vthc \Jos e^{-\imag Q_{Gs}}}\hspace{0.8em} \overline{\rule{0pt}{1.5ex} e^{-\imag l \vthc+\imag Q_{Gs}} N.L._s^{\omG} }. \label{eq:A.3-RHS}
\end{align}
which corresponds to the flux-surface averaged nonlinear charge density of \eq\eqref{eq:general-response-nl}. Here, $\ol{(..)} = \tau_{bs}^{-1}\oint\rd\theta/\dot{\theta}\,(..)$ denotes the orbit average, $\tau_{bs} = \oint\rd\theta/\dot{\theta}$ the bounce / transit time, $\omega_{bs} = 2\pi/\tau_{bs}$ the bounce / transit frequency and $\vthc(\theta) = \omega_{bs} \int_0^\theta\rd\theta'/\dot{\theta}'$ is the canonical angle \cite{Zonca15NJP}. \Eq\eqref{eq:A.3-RHS} allows one to identify different contributions by expanding the orbit-harmonic propagator in the ratio of the characteristic particle orbital frequency $\omega_{bs}$ to the GAM frequency $\omG$ by Taylor expansion, noting typically $\omG \gg \omega_{bs}$
\begin{align}
	 \frac{\imag}{\omG - l \omega_{bs}} = \frac{\imag}{\omG} \Bigg(1 + \frac{l\omega_{bs}}{\omG} + \calO\bigg(\frac{l^2\omega_{bs}^2}{\omG^2}\bigg)\Bigg).
\end{align}
At leading order, after summation over the poloidal Fourier harmonics, the cancellation between the poloidal component of the perpendicular nonlinearity and the parallel nonlinearity (similar to \app\ref{app:nonlinear-cancellation}) leaves a residual contribution associated with radial nonlinear advection:
\begin{align}
	&\frac{4\pi^2}{V'_\psi}\sum_s \sum_{\hsig\,=\,\pm1}\, \int_0^\infty \hspace{-.7em} \rd\calE \int_0^{\calE/B_0}\hspace{-1.6em}\rd\mu \,\tau_{bs}\es \, \frac{\imag}{\omG} \ \overline{\rule{0pt}{1.5ex}  \Jos N.L._s^{\omG}} = \nonumber \\
	& \quad \frac{4\pi^2}{V'_\psi}\sum_s \sum_{\hsig\,=\,\pm1}\, \sum_{\substack{\omega_1\,+\,\omega_2 \\ =\,\omG}} \int_0^\infty \hspace{-.7em} \rd\calE \int_0^{\calE/B_0}\hspace{-1.6em}\rd\mu \,\tau_{bs}\es \, \frac{\imag}{\omG} \ \int_0^{2\pi}\hspace{-1em}\rd\theta \Jos \bigg(-\frac{F}{v_\parallel B_0}\bigg) \frac{\pd}{\pd\theta}\big( \Jos \delta \phi^{\omega_1}\big) \frac{\pd}{\pd\psi}\dFs^{\omega_2}, \label{eq:104}
\end{align}	
where $F = R \vB \cdot \he_\varphi$, $|\he_\varphi| = 1$ and the equation is given in SI-units. At the next order, this cancellation is only partial because of the dependence of the nonlinear response on the particle orbital phase:
\begin{align}
	&\frac{4\pi^2}{V'_\psi}\sum_s \sum_{\hsig\,=\,\pm1}\, \int_0^\infty \hspace{-.7em} \rd\calE \int_0^{\calE/B_0}\hspace{-1.6em}\rd\mu \,\tau_{bs}\es \, \frac{\imag}{\omG} \ \sum_{l\,=\,-\infty}^\infty \frac{l\omega_{bs}}{\omG} \  \overline{\rule{0pt}{1.5ex} \cos l\vthc \Jos e^{-\imag Q_{Gs}}}\hspace{0.8em} \overline{\rule{0pt}{1.5ex} e^{-\imag l \vthc+\imag Q_{Gs}} N.L._s^{\omG} } \ = \nonumber \\
	&\hspace{3em} \frac{4\pi^2}{V'_\psi}\sum_s \sum_{\hsig\,=\,\pm1} \sum_{\substack{\omega_1\,+\,\omega_2 \\ =\,\omG}}\, \int_0^\infty \hspace{-.7em} \rd\calE \int_0^{\calE/B_0}\hspace{-1.6em}\rd\mu \,\tau_{bs}\es \, \frac{\imag}{\omG} \ \sum_{l\,=\,-\infty}^\infty \frac{l^2\omega_{bs}}{\omG} \  \overline{\rule{0pt}{1.5ex} \cos l\vthc \Jos e^{-\imag Q_{Gs}}} \nonumber \\
	&\hspace{7em} \times \oint\rd\theta \frac{\pd\vthc}{\pd \theta} \bigg(-\frac{F}{v_\parallel B_0}\bigg) \frac{\pd}{\pd\psi}\big( \Jos \delta \phi^{\omega_1}\big) e^{-\imag l \vthc + \imag Q} \dFs^{\omega_2}, \label{eq:105}
\end{align}	
noting that $\pd\vthc / \pd \theta = \omega_{bs} \calJ B_0 / v_\parallel$. The explicit inverse powers of $v_\parallel$ appearing in \eq\eqref{eq:105} indicate the sensitivity of this contribution to the detailed particle orbital dynamics. In particular, its evaluation for trapped and barely passing particles requires special care in the vicinity of the bounce points and of the trapped--passing boundary, where $v_\parallel$ approaches zero. The importance of this contribution can only be assessed by a consistent evaluation of the complete orbit-averaged expression.

The contributions in \eqs\eqref{eq:104} and \eqref{eq:105} are nominally associated with the orders $O(k_r\rho_d)$ and $O(\omega_{bs}/\omega_G)$, respectively. For thermal passing ions, these two expansion parameters are comparable within the ordering adopted in \sec\ref{sec:assumptions}, noting that $k_r\rho_d\sim qk_r\rho_{ti}\sim 1/q$. Their actual relative importance, however, depends on the symmetry properties of the nonlinear source and on the detailed particle orbital dynamics.

The relative importance of these contributions depends on the characteristic radial scale of the fluctuations, the particle orbit width and the ordering of the relevant frequencies. In particular, the nonlinear interaction channel mediated by the generation of zero-frequency structures is expected to be sensitive to the detailed particle orbital dynamics.

In the work presented in \secs\ref{sec:linear}, \ref{sec:nl-sidebands} and \ref{sec:cubic-coupling}, the general framework was specialized to the well-passing-particle or no-mirror-force limit in order to obtain a first explicit analytical expression for the nonlinear GAM self-interaction coefficient. The extension to general particle orbits, including the potentially important contribution of trapped particles, is deferred to a separate investigation.

\section{Further details on the linear GAM system} \label{app:linear-details}
In this section intermediate steps for the linear derivation of the GAM dispersion relation (without damping) are given. The linear nonadiabatic ion response is obtained perturbatively using the same approach as given in \Refr\cite{qiu2009collisionless}. However, the ordering $1 \gg 1/q \gg k_r\rLi \sim 1/q^2$ is chosen.

Now, $\dgi^{\LL,\omG}$ and $\delta \phi^{\omG}$ are split into components at higher and higher orders (for simplicity, we drop the superscript $\omG$ from here on)
\begin{align}
	\dgi^{\LL,\omG} &= \dgi^{(0)} + \dgi^{(1)} + \dgi^{(2)} + \dots + \dgi^{(8)}, \\
	\delta \phi^{\omG} &= [\delta \phi]_\psi + \delta \phi^{(1)} + \delta \phi^{(2)} + \dots + \delta \phi^{(8)}.
\end{align}
Above, it was assumed that the leading order component of $\delta \phi$ is the flux-surface averaged component $[\delta \phi]_\psi$. Terms were expanded up to order 8, which represents corrections at order $\calO(k_r^4 \rLi^4)$ and $\calO(1/q^8)$. The linear gyrokinetic equation is given by
\begin{align}
	\bigg(1 + \frac{\imag \bv_\parallel \pd_\theta}{q R_0 \omG} - \frac{\imag \hbvdi \sin\theta\pd_r}{\omG}\bigg)\dgi^{\LL,\omG} = \frac{e \bFi}{\Ti} \bJoi \delta \phi^{\omG},
\end{align}
where 
\begin{align}
	\bJoi = 1 + \frac{1}{4}\frac{\bv_\perp^2}{\bomci^2}\pd_r^2 + \frac{1}{64}\frac{\bv_\perp^4}{\bomci^4}\pd_r^4 + \calO(k_r^6\rLi^6).
\end{align}
To lowest orders, the gyrokinetic equation reads, using $\bv_\parallel \nablapara/\omG \sim \calO(1/q)$, $\hbvdi \pd_r / \omG \sim \calO(k_r\rLi)$
\begin{align}
	\dgi^{(0)} &= \frac{e \bFi}{\Ti} [\delta \phi]_\psi, \\
	\dgi^{(1)} + \ub{\frac{\imag \bv_\parallel \pd_\theta}{q R_0 \omG}\dgi^{(0)}}_{=\,0} &= \frac{e \bFi}{\Ti} \delta \phi^{(1)}, \\
	\dgi^{(2)} + \frac{\imag \bv_\parallel \pd_\theta}{q R_0 \omG}\dgi^{(1)} -  \frac{\imag \hbvdi \sin\theta\pd_r}{\omG}\dgi^{(0)} &= \frac{e \bFi}{\Ti} \delta \phi^{(2)}\\
	\Rightarrow \dgi^{(2)} &= \frac{e \bFi}{\Ti}\bigg( \delta \phi^{(2)} - \frac{\imag \bv_\parallel \pd_\theta}{q R_0 \omG}\delta \phi^{(1)} + \frac{\imag \hbvdi \sin\theta\pd_r}{\omG}[\delta \phi]_\psi \bigg).
\end{align}
From here on, the next terms are calculated using the relation
\begin{align}
	\dgi^{(n)} = \frac{e \bFi}{\Ti}\bigg( \delta \phi^{(n)} + \frac{1}{4}\frac{\bv_\perp^2}{\bomci^2}\pd_r^2\delta \phi^{(n-4)} + \frac{1}{64}\frac{\bv_\perp^4}{\bomci^4}\pd_r^4\delta \phi^{(n-8)} - \frac{\imag \bv_\parallel \pd_\theta}{q R_0 \omG}\frac{\dgi^{(n-1)}}{e \bFi / \Ti} + \frac{\imag \hbvdi \sin\theta\pd_r}{\omG}\frac{\dgi^{(n-2)}}{e \bFi / \Ti} \bigg),
\end{align}
which shows that higher order corrections are obtained by recursively applying the operators $\bv_\parallel \nablapara / \omG$, $\imag \hbvdi \text{s}_\theta\pd_r/\omG$ until terminating with a potential component $\delta \phi^{(n)}$ (and possibly a Bessel function component). To highlight this, here the explicit result up to fourth order is shown (using the shorthand notation $\text{s}_\theta = \sin\theta$)
{\allowdisplaybreaks
	\begin{align}
		\dgi^{\LL,\omG} \hspace{-2em}&\hspace{2em}= \dgi^{(0)} + \dgi^{(1)} + \dgi^{(2)} + \dots + \dgi^{(4)} \\
		&= \frac{e\bFi}{\Ti}\Bigg\lbrace [\delta \phi]_\psi + \delta \phi^{(1)} + \delta \phi^{(2)} + \dots + \delta \phi^{(4)} \ - \  \frac{\imag \bv_\parallel \pd_\theta}{q R_0 \omG} \Big([\delta \phi]_\psi + \delta \phi^{(1)} + \delta \phi^{(2)} + \dots + \delta \phi^{(3)}\Big) \nonumber \\
		&\qquad\qquad + \frac{\imag \hbvdi \text{s}_\theta \pd_r}{\omG} \Big([\delta \phi]_\psi +  \dots + \delta \phi^{(2)}\Big) \ + \ \bigg(-\frac{\imag \bv_\parallel \pd_\theta}{q R_0 \omG}\bigg)^2 \Big([\delta \phi]_\psi + \dots + \delta \phi^{(2)}\Big) \nonumber  \\
		&\qquad\qquad - \frac{\imag \hbvdi \text{s}_\theta \pd_r}{\omG} \frac{\imag \bv_\parallel \pd_\theta}{q R_0 \omG} \Big([\delta \phi]_\psi +  \delta \phi^{(1)}\Big) \ - \ \frac{\imag \bv_\parallel \pd_\theta}{q R_0 \omG} \bigg(\frac{\imag \hbvdi \text{s}_\theta \pd_r}{\omG} \Big([\delta \phi]_\psi +  \delta \phi^{(1)}\Big)\bigg) \nonumber \\
		&\qquad\qquad + \ \bigg(-\frac{\imag \bv_\parallel \pd_\theta}{q R_0 \omG}\bigg)^3 \Big([\delta \phi]_\psi + \delta \phi^{(1)}\Big) \ + \ \frac{1}{4}\frac{\bv_\perp^2}{\bomci^2}\pd_r^2 [\delta \phi]_\psi + \bigg(-\frac{\imag \bv_\parallel \pd_\theta}{q R_0 \omG}\bigg)^4 [\delta \phi]_\psi  \nonumber \\
		&\qquad\qquad + \ \bigg(\frac{\imag \hbvdi \text{s}_\theta \pd_r}{\omG}\bigg)^2 [\delta \phi]_\psi \ + \ \bigg(-\frac{\imag \bv_\parallel \pd_\theta}{q R_0 \omG}\bigg)^2\bigg(\frac{\imag \hbvdi \text{s}_\theta \pd_r}{\omG} [\delta \phi]_\psi \bigg) \ \nonumber \\
		&\qquad\qquad + \ \frac{\imag \hbvdi \text{s}_\theta \pd_r}{\omG} \bigg(\bigg(-\frac{\imag \bv_\parallel \pd_\theta}{q R_0 \omG}\bigg)^2[\delta \phi]_\psi \bigg) \ - \ \frac{\imag \bv_\parallel \pd_\theta}{q R_0 \omG}\bigg(\frac{\imag \hbvdi \text{s}_\theta \pd_r}{\omG} \bigg(-\frac{\imag \bv_\parallel \pd_\theta}{q R_0 \omG}[\delta \phi]_\psi\bigg)\bigg) \Bigg\rbrace. \label{eq:GAM-explicit}
\end{align}}
Note that all terms in which the parallel streaming operator acts directly on $[\delta\phi]_\psi$ would vanish, since $\pd_\theta [\delta\phi]_\psi = 0$. They are retained above only to display the general structure of the expansion. It becomes apparent that calculation by hand is inconvenient due to the sheer number of terms, which only increases from here.

One can make an educated guess that the overall structure is given as follows. Introducing the operators
\begin{align}
	\hat{\calB} \equiv -\frac{\imag \bv_\parallel \pd_\theta}{q R_0 \omG} \sim \calO(1/q), \qquad
	\hat{\calD} \equiv \frac{\imag \hbvdi \text{s}_\theta \pd_r}{\omG} \sim \calO(k_r\rTi) \sim \calO(1/q^2),
\end{align}
the gyrokinetic equation reads $\big(1 - \hat{\calB} - \hat{\calD}\big)\dgi^{\LL,\omG} = (e\bFi/\Ti)\,\bJoi\,\delta\phi^{\omG}$. In our limit without damping, and crucially $1 - \hat{\calB} - \hat{\calD} \neq 0$, the operator on the left-hand side can be inverted formally by means of the geometric series $(1-x)^{-1} = \sum_{m=0}^{\infty} x^m$, where $x = \hat{\calB} + \hat{\calD} \ll 1$. This yields
\begin{align}
	\dgi^{\LL,\omG} = \frac{e\bFi}{\Ti}\big(1 - \hat{\calB} - \hat{\calD}\big)^{-1}\bJoi\,\delta\phi^{\omG}
	= \frac{e\bFi}{\Ti}\sum_{m=0}^{\infty}\big(\hat{\calB} + \hat{\calD}\big)^m\,\bJoi\,\delta\phi^{\omG}, \label{eq:GAM-formula-formal}
\end{align}
which matches the explicit expression in \eq\eqref{eq:GAM-explicit}. Note that $\hat{\calB}$ and $\hat{\calD}$ do not commute and the order of application needs to be preserved when expanding the expression. 

Using \eq\eqref{eq:GAM-formula-formal}, the further calculation can be carried out using the computer algebra system Mathematica \cite{Mathematica}. One can assign orders to the operators, evaluate \eq\eqref{eq:GAM-formula-formal} to the desired order, integrate the terms over velocity space and construct the quasineutrality condition. The terms in the quasineutrality equation are split into sinusoidal components using integrals of the form
\begin{align}
	\big[(..)\big]_\psi &= \frac{1}{2\pi}\int_0^{2\pi}\rd\theta (..) + \calO(\veps), \\
	\big[(..)\big]_{\text{c}m} &= \big[ 2 \cos m\theta\ (..) \big]_\psi = \frac{1}{2\pi}\int_0^{2\pi}\rd\theta \,2 \cos m\theta\ (..) + \calO(\veps), \\
	\big[(..)\big]_{\text{s}m} &= \big[ 2 \sin m\theta\ (..) \big]_\psi = \frac{1}{2\pi}\int_0^{2\pi}\rd\theta \,2 \sin m\theta\ (..) + \calO(\veps).
\end{align}
Using these methods, the matrix given in \eq\eqref{eq:linear-independent} is obtained. The Mathematica script is provided as supplementary material.

\section{Negligible nonlinear impact of  adiabatic electrons} \label{app:nonlinear-adiabatic-electrons}
This section provides a brief explanation for $\dge^{\NL} = 0$ when the nonlinear source is generated perturbatively (as discussed in \sec\ref{sec:overview}) and electrons are considered adiabatically, by which we mean neglecting effects of $\calO(\sqrt{\me / \mi})$ (for hydrogen ions, $\sqrt{\me/\mi}\approx 1/43$ ). As a reminder, in this limit the equilibrium drifts scale as
\begin{align}
	\bv_{\parallel,\text{e}} &\sim \vthe = \sqrt{2 \Te / \me} = \sqrt{\tau_e \frac{\mi}{\me}} \vthi \gg \vthi, \\
	\hbvde &\sim \frac{\vthe^2}{\bomce R_0} = \tau_e \frac{\vthi^2}{\bomci R_0} = \tau_e \hbvdti.
\end{align}
It follows from $\bv_{\parallel,\text{i}}\nablapara / \omG \sim 1/q$ for GAMs that $\bv_{\parallel,e}\nablapara/\omG = \calO(\sqrt{\tau_e \mi / \me} / q) \gg 1$, which holds also for the structures $\omega = 2 \omG$, $\omega = \omZ \approx 0$ considered in this study. The linear gyrokinetic equation \eqref{eq:lin-gk-equation-approx} is split into its flux-surface averaged and poloidally varying terms, denoted $[..]_\psi$ and $\hat{(..)}$ respectively
\begin{align}
	\bv_{\parallel,\text{e}}\nablapara \delta\hat{g}_e^{\LL,\omG} &= \imag \omG \frac{e \bFe}{\Te} \delta \hat{\phi}^{\omG}, \label{eq:varying-gk-el} \\
	-\imag\omG [\dge^{\LL,\omG}]_\psi + \big[\hbvde \sin\theta\pd_r \dge^{\omG}\big]_\psi &= \imag \omG \frac{e \bFe}{\Te} [\delta \phi^{\omG}]_\psi.
\end{align}
The left-hand side of the poloidally varying equation \eqref{eq:varying-gk-el} was already approximated. From \eq\eqref{eq:varying-gk-el} it can be concluded that the varying linear electron response is smaller than the ion response $\dgi^{\LL,\omG}$ given in \eq\eqref{eq:dgi-lin-nonexplicit}, $\delta \hat{g}_e^{\LL,\omG}/\dgi^{\LL,\omG} = \calO\big(\omG/(\bv_{\parallel,\text{e}}\nablapara)\big) \ll 1$. One may approximate $\dge^{\LL,\omG} \approx [\dge^{\LL,\omG}]_\psi \approx - e \bFe / \Te [\delta \phi^{\omG}]_\psi$, with which the adiabatic electron response is obtained
\begin{align}
	\dFe^{\LL,\omG} = \frac{e\bFe}{\Te}\delta \phi^{\omG} + \dge^{\LL,\omG} = \frac{e\bFe}{\Te}\delta \hat{\phi}^{\omG},
\end{align}
noting $\delta \hat{\phi}^{\omG} = \delta \phi^{\omG} - [\delta \phi^{\omG}]_\psi$. The nonlinear electron source is now (for either of the nonlinear sidebands discussed in \sec\ref{sec:nl-sidebands}, $\omega = 2 \omG$ or $\omZ$)
\begin{align}
	N.L._e^{\omGi\,+\,\omGii} &= \delta \vExB^{\omGi} \cdot \vnab \dFe^{\LL,\omGii} + \calO(\veps) = \frac{e\bFe}{\Te} \frac{\vB\times\vnab\big([\delta\phi^{\omGi}]_\psi +\delta\hat{\phi}^{\omGi}\big)}{\bBo^2} \cdot \vnab \delta \hat{\phi}^{\omGii} \\
	&= \frac{e\bFe}{\Te} \frac{\pd_r[\delta\phi^{\omGi}]_\psi}{r\bBo} \pd_\theta \delta \hat{\phi}^{\omGii},
\end{align}
noting that $[N.L._e^{\omGi\,+\,\omGii}]_\psi = 0$. The nonlinear gyrokinetic equation for either nonlinear sideband is
\begin{align}
	\bv_{\parallel,\text{e}}\nablapara \delta\hat{g}_e^{\NL,\omega} &= -\hat{N.L.}_e^{\omega}, \\
	-\imag \omega [\dge^{\NL,\omega}]_\psi + \big[\hbvde \sin\theta\pd_r \dge^{\NL,\omega}\big]_\psi &= - [N.L._e^{\omega}]_\psi = 0.
\end{align}
It can be concluded that $[\dge^{\NL,\omega}]_\psi = 0$ and  $\dge^{\NL,\omega} = \delta\hat{g}_e^{\NL,\omega} \sim \bv_{\parallel,\text{e}}^{-1}\nablapara^{-1} (N.L._e^{\omega})$, and by comparison to \eqs\eqref{eq:dFi-SGAM} and \eqref{eq:dFi-ZF} one finds $\dge^{\NL,\omega} / \dFi^{\NL,\omega} \sim \calO\big(\omG/(\bv_{\parallel,\text{e}}\nablapara) \big) \ll 1$.

After constructing the perturbed electron gyrocenter distribution function $\dFe^{\omega}$ of the nonlinear sidebands via the potential, one can once again show that the cubic nonlinearity $[N.L._e^{\omG}]_\psi = 0$ and $\dge^{\NL,\omG}/\dgi^{\NL,\omG} = \calO(\omG/(v_{\parallel,e}\nablapara)) \ll 1$.

\section{Suppressed coupling via $l=0$ channel of the zero-frequency nonlinear sideband} \label{app:zero-frequency-nl-sideband-l0}
This section shows that the $l=0$ component of \eq\eqref{eq:dgi-nl-zerofreq}, representing the flux-surface averaged component of the shifted distribution function $[\dgBi^{\NL,\omZ}]_\psi$, yields a negligible result compared to the $l\neq0$ components. 

It is first important to discuss the nonlinear source. To yield a zero-frequency source, it is possible to choose the frequencies $\omGi$, $\omGii$ as both $\omGi = \omG$, $\omGii = -\omG^*$ and vice versa, noting that
\begin{align}
	\omG + (-\omG^*) = (\omGR + \imag \gammaG) - (\omGR - \imag \gammaG) = 2 \imag \gammaG = \omZ. \label{eq:nl-cancel-1}
\end{align}
This leads to a cancellation of the leading order contribution $\propto \cos\theta$ in the quadratic nonlinearity (\eq\eqref{eq:quadratic-nl-source}) of the form \cite{chen2014nonlinear}
\begin{align}
	\sum_{\substack{\omGi\,+\,\omGii\\ =\,\omZ}} \frac{1}{\omGii}\pd_r [\delta \phi^{\omGi}]_\psi\pd_r [\delta \phi^{\omGii}]_\psi = \bigg(\frac{1}{\omG} + \frac{1}{-\omG^*}\bigg)\pd_r [\delta \phi^{\omG}]_\psi\pd_r [\delta \phi^{-\omG^*}]_\psi = \frac{\omZ}{|\omG|^2} \big|\pd_r [\delta \phi^{\omG}]_\psi\big|^2,
\end{align}
noting that the order has diminished by a factor $\omZ/\omG \ll 1$. The strength of the second term in the nonlinear source is unaffected due to its proportionality $\propto 1/\omGii^2$ yielding $1/\omG^2 + 1/(-\omG^*)^2 \approx 2/\omGR^2$. The zero-frequency nonlinear source thus reads
\begin{align} \label{eq:nl-source-zerofreq-realorder}
    N.L._i^{\omZ} = \frac{1}{r\bBo} \frac{e\bFi}{\Ti} \bigg( \frac{\imag \hbvdi \omZ}{|\omG|^2}\cos\theta - \frac{2\bv_\parallel(\tau_e\hbvdti + \hbvdi)}{q R_0 \omGR^2} \sin\theta  + \dots\bigg) \big| \pd_r[\delta \phi^{\omG}]_\psi\big|^2, 
\end{align}
where it has become apparent that the second term is larger than the first by order $\calO(\bv_\parallel \nablapara / \omZ) \gg 1$.

Now, consider the $l=0$ component of \eq\eqref{eq:dgi-nl-zerofreq}
\begin{align}
	\dgi^{\NL,\omZ}\Big|_{l\,=\,0} &= \frac{\imag}{\omZ}e^{-\imag \Qi} \bigg[ e^{\imag \Qi} (- N.L._i^{\omZ}) \bigg]_\psi.
\end{align}
As $\imag \Qi \propto \cos\theta$ and $[..]_\psi = (2\pi)^{-1}\int_0^{2\pi}\rd\theta(..) + \calO(\veps)$, only a nonlinear source with poloidal structure $N.L._i^{\omG} \propto \cos^j\theta$ with $j \in \mathbb{N}_0$ can contribute. This is the case for the first term in \eq\eqref{eq:nl-source-zerofreq-realorder} but not for the larger second term, yielding \cite{chen2014nonlinear}
\begin{align}
	\dgi^{\NL,\omZ}\Big|_{l\,=\,0} &= \frac{\imag}{\bBo} \frac{e \bFi}{\Ti} \frac{\imag \hbvdi}{|\omG|^2} e^{-\imag \Qi} \bigg[ (\imag \Qi) \cos\theta\bigg]_\psi \bigg( \frac{|\pd_r [\delta \phi^{\omG}]_\psi|^2}{r}\bigg).
\end{align}

In this study the generated zero-frequency potential of interest is $\propto\cos\theta$ and the coupling to this component is obtained from the $\cos\theta$-terms of the quasineutrality equation. Hence, the corresponding $\cos\theta$ component of $\dgi^{\NL,\omZ}$ is considered:
\begin{align}
	\bigg[2 \cos\theta\, \dgi^{\NL,\omZ}\Big|_{l\,=\,0}\bigg]_\psi = \frac{\imag}{\bBo} \frac{e \bFi}{\Ti} \frac{\imag \hbvdi}{|\omG|^2} \bigg[ 2 (-\imag \Qi) \cos\theta\bigg]_\psi \bigg[ (\imag \Qi) \cos\theta\bigg]_\psi \bigg( \frac{|\pd_r [\delta \phi^{\omG}]_\psi|^2}{r}\bigg).
\end{align}
By comparison to the result obtained for the 2nd harmonic in \eq\eqref{eq:dgi-NL-SGAM-vel-av} and the zero-frequency $l=\pm1$-channel in \eq\eqref{eq:l=1-channel}, this contribution is an order $\calO(\Qi^2) = \calO(q^2 k_r^2 \rLi^2)$ smaller, as expected due to being enabled by a 2nd order FOW effect.

\section{Parallel nonlinearity} \label{app:parallel-nonlin}
This section summarizes two important findings for the parallel nonlinearity in the context of GAMs that were obtained in previous studies, specifically that $N.L._{\parallel,i}/N.L._{\perp,i} = \delta \dot{\calE}\pd_\calE\dFi / (\delta \vExB \cdot\vnab\dFi) = \calO(\veps)$ \cite{zhang2009}, and that cancellations between both terms appear at this order  \cite{zhang2009,falessi2023nonlinear}. The cancellation is contextualized by a general cancellation identity \cite{chen2014nonlinear,falessi2023nonlinear} used throughout this study. 

\subsection{Order $\calO(\veps)$ of parallel nonlinearity}
Regarding the order of the parallel nonlinearity, consider the leading order change of mass-normalized energy $\calE = v^2/2$ for ions, in the no-mirror-force limit
\begin{align}
	\delta \dot{\calE}^{\omGi}_i &= -\frac{e}{\mi} \big( \bar{\vv}_\parallel + \bvvd\big) \cdot\vnab \delta \phi^{\omGi} \\
	&= -\frac{e}{\mi} \bigg(\hbvdi\sin\theta \pd_r [\delta \phi^{\omGi}]_\psi + \dots \bigg),
\end{align}
where $\delta \phi^{\omG} = [\delta \phi^{\omG}]_\psi + \calO(k_r\rTi)$ as recovered in \sec\ref{sec:linear} was utilized. To determine the derivative of $\dFi^{\omG}$ (\eq\eqref{eq:dFi-lin}) performed at constant $\mu$, first we derive
\begin{align}
	\hbvdi &= \frac{2\calE - \mu B}{\bomci R_0}, \\
	\pd_\calE\Big(\hbvdi \bFi\Big)\Big|_{\mu\,=\,\text{const.}} &=  \frac{2}{\bomci R_0}\bigg(1  - \frac{\bv_\parallel^2/2 + \bv_\perp^2}{\vthi^2}\bigg) \bFi,
\end{align}
and thus
\begin{align}
	\pd_\calE \dFi^{\omG}\Big|_{\mu\,=\,\text{const.}} &= \frac{e \bFi}{\Ti} \frac{\imag}{\omG}  \frac{2}{\bomci R_0}\bigg(1  - \frac{\bv_\parallel^2/2 + \bv_\perp^2}{\vthi^2}\bigg) \sin\theta\pd_r [\delta \phi^{\omG}]_\psi + \dots.
\end{align}
Overall, the parallel nonlinearity is to leading order, using $e / (\mi \bomci) = 1/\bBo$, 
\begin{align}
	N.L._{\parallel,i} &= \delta \dot{\calE}^{\omGi} \pd_\calE \dFi^{\omGii}\Big|_{\mu\,=\,\text{const.}} \\
	&\hspace{-2em}= -\frac{2}{R_0 \bBo}\bigg(1  - \frac{\bv_\parallel^2/2 + \bv_\perp^2}{\vthi^2}\bigg) \frac{e \bFi}{\Ti} \bigg(\frac{\imag \hbvdi}{\omG} \sin\theta \pd_r [\delta \phi^{\omGi}]_\psi + \dots\bigg) \sin\theta\pd_r [\delta \phi^{\omG}]_\psi + \dots.
\end{align}
Comparing to the perpendicular nonlinearity in \eq\eqref{eq:quadratic-nl-source} this explicitly shows the $\calO(\veps)$ difference \cite{zhang2009}.

\subsection{Cancellation between perpendicular and parallel nonlinearity} \label{app:nonlinear-cancellation}
Under specific circumstances (shown in \eq\eqref{eq:cancellation-general}), the parallel nonlinearity $\delta\dot{\calE}\pd_\calE\dFi$ exactly annihilates the poloidal component of the perpendicular nonlinearity $\delta \dot{\theta}\pd_\theta \dFi$, leaving only the (usually higher order) radial component of the perpendicular nonlinearity. This cancellation identity, which is used throughout this study, can \eg be shown via partial integration  (see \Refr\cite{zhang2009}, \eqs(22)-(25) therein, and appendix A.3 of \Refr\cite{falessi2023nonlinear}). However, it can also be contextualized as a simplified variant of the identity reported in \eq(13) in \Refr\cite{chen2014nonlinear}, or \eq(45) in \Refr\cite{falessi2023nonlinear}, whose derivation is reported in the following for the convenience of the reader. Starting in a general geometry, consider the Hamiltonian phase-space conservation
\begin{align} \label{eq:phase-space-conserv}
	\vnab \cdot (D\vv) + \pd_\calE (D\dot{\calE}) + \pd_\mu (D\ub{\dot{\mu}}_{=\,0}) = 0,
\end{align}
which holds at equilibrium and perturbed scales separately and where $D = 2\pi B_\parallel^*/|v_\parallel|$ denotes the velocity space Jacobian for $\calE= v^2/2$, $\mu = v_\perp^2/(2B)$, $B_\parallel^* = \vB_\parallel^*\cdot\vect{b}$, $\vect{b} = \vB_0/B_0$, $\vB^* = \vnab\times\vect{A}^*$, $(e/c)\vect{A}^* = (e/c)\vect{A}_0 + m v_\parallel \vect{b}$, $\vB_0 = \vnab\times\vect{A}_0$. Spatial coordinates are given by $(\psi, \theta, \zeta)$, with $\psi$ being the poloidal magnetic flux, $\theta$ and $\zeta$ being poloidal and toroidal magnetic flux coordinates \cite{DHaeseleer2012FluxCoordinates}, and $\calJ = (\vnab\psi\times\vnab\theta\cdot\vnab\zeta)^{-1}$. Using \eq\eqref{eq:phase-space-conserv}, the nonlinear source defined in \eq\eqref{eq:nonlinear-source-general} may be rewritten as the divergence of a nonlinear flux
\begin{align}
	N.L._s &= \frac{1}{D} \big( D\delta \vExB \cdot \vnab + D\delta\dot{\calE}\pd_\calE\big) \dFs = \frac{1}{D} \bigg(\vnab \cdot \big( D \delta \vExB \dFs\big) + \pd_\calE \big(D \delta\dot{\calE} \dFs\big)\bigg)\\
	&= \frac{1}{D} \bigg( \frac{1}{\calJ} \pd_\psi \big( D \calJ \delta \dot{\psi} \dFs\big) + \frac{1}{\calJ} \pd_\theta \big( D \calJ \delta \dot{\theta} \dFs\big) + \frac{1}{\calJ} \pd_\zeta \big( D \calJ \delta \dot{\zeta} \dFs\big) + \pd_\calE \big(D \delta\dot{\calE} \dFs\big)\bigg), \label{eq:nonlin-flux}
\end{align}
where $\delta \dot{\psi} = \delta \vExB\cdot\vnab\psi$, $\delta \dot{\theta} = \delta \vExB\cdot\vnab\theta$, $\delta \dot{\zeta} = \delta \vExB\cdot\vnab\zeta$ are the contravariant components of the $\vE\times\vB$-flow. Now, when evaluating expressions of the following kind
\begin{align}
	\Big[\langle N.L._s \rangle_v\Big]_\psi = \frac{1}{V'_\psi} \int_0^{2\pi}\hspace{-1em}\rd\theta \int_0^{2\pi}\hspace{-1em}\rd\zeta \ \calJ \bigg(\int_0^{\infty}\hspace{-.9em}\rd\calE \int_0^{\calE/B}\hspace{-1.2em}\rd\mu \ D \ N.L._s \bigg),
\end{align}
where $[..]_\psi = (V'_\psi)^{-1} \int_0^{2\pi}\hspace{-.2em}\rd\theta \int_0^{2\pi}\hspace{-.2em}\rd\zeta \ \calJ(..)$ denotes the flux-surface average, $V'_\psi = \int_0^{2\pi}\hspace{-.2em}\rd\theta \int_0^{2\pi}\hspace{-.2em}\rd\zeta \ \calJ$, and $\langle..\rangle_v = \int_0^{\infty}\hspace{-.2em}\rd\calE \int_0^{\calE/B}\hspace{-.2em}\rd\mu \ D(..)$  denotes velocity averaging, one finds that the nonlinear terms containing $\theta, \zeta$ and $\calE$ are integrated to zero, due to periodicity of the angles and 
\begin{align}
	&\int_0^{\infty}\hspace{-.9em}\rd\calE \ \pd_\calE \big(D \delta\dot{\calE} \dFs\big) = D \delta\dot{\calE} \dFs\Big|_0^{\infty} = 0.
\end{align}
The expression thus simplifies as \cite{chen2014nonlinear,falessi2023nonlinear}
\begin{align}
	\Big[\langle N.L._s \rangle_v\Big]_\psi = \bigg[\Big\langle \frac{1}{\calJ D} \pd_\psi(D \calJ \delta \dot{\psi}\dFs) \Big\rangle_v\bigg]_\psi, \label{eq:cancellation-general}
\end{align}
noting that the parallel nonlinearity and poloidal (and toroidal) perpendicular nonlinearity have been annihilated by comparison to \eq\eqref{eq:nonlin-flux}, leaving only the radial contribution.

In the limit of the geometry considered in this paper (\sec\ref{sec:assumptions}), $r$ is a flux-surface label, $B_\parallel^* \approx B_0$, $D \approx 2\pi B_0/|\bv_\parallel|$, $\calJ_r = (\vnab r\times\vnab\theta\cdot\vnab\zeta)^{-1} = \rd\psi/\rd r \calJ \approx r R_0 h$ with $h = 1 + \veps\cos\theta$, and hence
\begin{align}
	\Big[\langle N.L._s \rangle_v\Big]_\psi &= \bigg[\Big\langle \frac{1}{\calJ_r D} \pd_r(D \calJ_r \delta \dot{r}\dFs) \Big\rangle_v\bigg]_\psi = \frac{1}{r \bBo} \frac{1}{2\pi} \int_0^{2\pi}\hspace{-1em}\rd\theta\ \frac{\pd}{\pd r} \Big( -\pd_\theta\delta \phi \langle\dFs\rangle_v \Big) + \calO(\veps). \label{eq:radial-nl-terms}
\end{align}
where toroidal symmetry of $\delta \phi$ was used for
\begin{align}
	\delta \dot{r} = \frac{\vB\times\vnab\delta\phi}{\vB^2}\cdot\he_r =  -\frac{\pd_\theta\delta \phi}{r \bBo} + \calO(\veps).
\end{align}

\section{Cancellation of $\calO(k_r\rLi)$-corrections in cubic nonlinearity} \label{app:cubic-nonlinearity-cancellations}
This sections illustrates cancellations between the corrections at order $\calO(k_r\rLi)$ to the cubic nonlinearity, given by \eqs\eqref{eq:cubic-NL-SGAM} and \eqref{eq:cubic-NL-ZF}. This consideration is necessary, due to the final cubic self-coupling of GAMs not being enabled at the leading order, but via the $\calO(k_r\rLi)$-term in \eq\eqref{eq:first-order-LGK}. 

From the 2nd harmonic channel the nonlinearity reads
\begin{align}
	N.L._i^{\omG\,=\,2\omG\,-\,\omG^*} &= \delta \dot{\theta}^{2\omG} \pd_\theta \dFi^{-\omG^*} + \delta\dot{r}^{2\omG} \pd_r \dFi^{-\omG^*} + \delta\dot{\theta}^{-\omG^*} \pd_\theta \dFi^{2\omG} + \delta \dot{r}^{-\omG^*} \pd_r \dFi^{2\omG}.
\end{align}
Using $\delta \phi^{-\omG^*} = [\delta \phi^{-\omG^*}]_\psi + \delta \hat{\phi}^{-\omG^*}_\text{s1}\sin\theta + \calO(k_r^2\rTi^2)$ with \eq\eqref{eq:phi-s1}, $\dFi^{-\omG^*}$ from \eq\eqref{eq:dFi-lin}, $\delta \phi^{2\omG} = \delta \hat{\phi}^{2\omG}_\text{c1}\cos\theta$ with \eqref{eq:pot-SGAM}, and $\dFi^{2\omG}$ from \eq\eqref{eq:dFi-SGAM}, we find cancellations between the first and fourth term
\begin{align}
	&\delta\dot{\theta}^{2\omG} \pd_\theta \dFi^{-\omG^*} + \delta \dot{r}^{-\omG^*} \pd_r \dFi^{2\omG} = \frac{\pd_r\delta\hat{\phi}_\text{c1}^{2\omG}\cos\theta}{r \bBo} \pd_\theta \dFi^{-\omG^*} - \frac{\delta\hat{\phi}_\text{s1}^{-\omG^*}\pd_\theta \sin\theta}{r \bBo} \pd_r \dFi^{2\omG}  \nonumber \\
	&=  \frac{1}{r\bBo^2} \frac{e\bFi}{\Ti} \Bigg(\frac{\tau_e\hbvdti}{2\omG^2} \pd_r\bigg(\frac{(\pd_r[\delta\phi^{\omG}]_\psi)^2}{r}\bigg) \ \frac{\imag \hbvdi}{-\omG^*}\pd_r[\delta\phi^{-\omG^*}]_\psi\cos^2\theta \nonumber \\
	&\qquad\qquad - \frac{\imag \tau_e \hbvdti}{-\omG^*}\pd_r[\delta\phi^{-\omG^*}]_\psi \ \frac{\hbvdi}{2\omG^2} \pd_r\bigg(\frac{(\pd_r[\delta\phi^{\omG}]_\psi)^2}{r}\bigg)\cos^2\theta\Bigg) \nonumber \\
	&= 0,
\end{align}
as well as the second and third term
\begin{align}
    &\delta\dot{r}^{2\omG} \pd_r \dFi^{-\omG^*} + \delta \dot{\theta}^{-\omG^*} \pd_\theta \dFi^{2\omG} = -\frac{\delta\hat{\phi}_\text{c1}^{2\omG}\pd_\theta\cos\theta}{r \bBo} \pd_r \dFi^{-\omG^*} + \frac{\pd_r\delta\phi^{-\omG^*}}{r \bBo} \pd_\theta \dFi^{2\omG}  \nonumber \\
	&= \frac{1}{r\bBo^2} \frac{e\bFi}{\Ti} \Bigg(\frac{\tau_e\hbvdti}{2\omG^2} \frac{(\pd_r[\delta\phi^{\omG}]_\psi)^2}{r} \ \frac{\imag \hbvdi}{-\omG^*}\pd_r^2[\delta\phi^{-\omG^*}]_\psi\sin^2\theta \nonumber \\
	&\qquad\qquad + \bigg(\pd_r [\delta \phi^{-\omG^*}]_\psi + \frac{\imag \tau_e \hbvdti}{-\omG^*}\pd_r^2[\delta\phi^{-\omG^*}]_\psi\sin\theta\bigg) \ \frac{\hbvdi}{2\omG^2} \frac{(\pd_r[\delta\phi^{\omG}]_\psi)^2}{r}(-\sin\theta)\Bigg) \nonumber \\
	&= - \frac{1}{r^2\bBo^2} \frac{e\bFi}{\Ti} \frac{\hbvdi}{2\omG^2} \sin\theta |\pd_r [\delta \phi^{\omG}]_\psi|^2\pd_r[\delta\phi^{\omG}]_\psi.
\end{align}
The final term is the leading order contribution used in \eq\eqref{eq:cubic-NL-SGAM}. 

For the zero-frequency sideband, due to proportionality of the amplitudes $|\dFi^{\omZ}| \propto |\dFi^{2\omG}|$, $|\delta \phi_\text{c1}^{\omZ}| \propto |\delta \phi_\text{c1}^{2\omG}|$ (\eqs\eqref{eq:phi-s1}, \eqref{eq:dFi-lin}, \eqref{eq:pot-SGAM}, \eqref{eq:dFi-SGAM}), the calculation is exactly analogous.

\section{Leading order coupling of the cubic nonlinear source to the GAM $m=0$ quasineutrality equation} \label{app:leading-order-cubic-coupling}
Consider the cubic nonlinear source (\eq\eqref{eq:cubic-NL-contributions}), in which one component (be it $\delta\vExB$ or $\dFi$) stems from the linear GAM solutions (see \sec\ref{sec:linear}). This section asks the question: How does this source couple to the $m=0$ terms of the GAM quasineutrality equation, \ie what is the leading order contribution, and under what conditions is it nonzero? 

It is shown that a nonzero contribution requires the other structure in the nonlinear term ($\dFi^{\omZ}$, $\dFi^{2\omG}$, $\delta \phi^{\omZ}$ or $\delta \phi^{2\omG}$) to have a poloidal dependency of $\propto \cos\theta$ or $\sin2\theta$. This, ``by coincidence''\footnote{We currently have no formal explanation for this, but believe one exists.}, is satisfied by the independently obtained $\dFi^{\omZ}$, $\dFi^{2\omG}$, $\delta \phi^{\omZ}$ and $\delta \phi^{2\omG}$ (\eqs\eqref{eq:dFi-SGAM}, \eqref{eq:dFi-ZF}, \eqref{eq:pot-SGAM}, \eqref{eq:pot-ZF}). Hence, this section proves that other poloidal components in the quadratic nonlinear sidebands (\sec\ref{sec:nl-sidebands}) that might have been missed in our calculation can truly be neglected.

The nonlinear coupling to the $m=0$ quasineutrality equation is captured by $[ \langle e \bJoi \delta g_i^{\NL,\omG}\rangle_v ]_\psi$, \ie \eq\eqref{eq:coupling-m0-higherorder}. There, the inverse operator $\bJoi \LGK^{-1}$ was derived in the linear solution given in \eq\eqref{eq:dgi-lin-nonexplicit} 
\begin{align}
	 \bJoi \LGK^{-1} = \frac{1}{-\imag\omG} \bigg(1 - \ub{\frac{\imag \bv_\parallel}{q R_0 \omG}}_{=\,\calO(1/q)}\pd_\theta -  \ub{\frac{\bv_\parallel^2}{q^2 R_0^2 \omG^2}}_{=\,\calO(1/q^2)}\pd_\theta^2 + \ub{\frac{\imag \hbvdi \sin\theta}{\omG}\pd_r}_{=\,\calO(k_r\rLi)} + \calO(k_r\rLi/q) + \calO(k_r^2\rLi^2) \bigg) \label{eq:first-order-LGK}.
\end{align}
The first term in the parenthesis ($\propto 1$) represents the leading order. For the resulting expression in \eq\eqref{eq:coupling-m0-higherorder}, $\propto [\langle N.L._i \rangle_v]_\psi$, it can be shown (see \app\ref{app:nonlinear-cancellation}, \eq\eqref{eq:radial-nl-terms}) 
that only the radial components $\delta\dot{r}\pd_r\dFi$  of the nonlinearity contribute. Now, the nonlinear source denoted by \eq\eqref{eq:cubic-NL-contributions} is used, with the linear GAM results ($\delta \phi^{\omG} = [\delta \phi^{\omG}]_\psi + \delta \hat{\phi}^{\omG}_\text{s1}\sin\theta + \calO(k_r^2\rTi^2)$ with \eq\eqref{eq:phi-s1}, and \eq\eqref{eq:dFi-lin}) while the nonlinear sidebands ($\omega = \omZ, 2\omG$) are kept general. \Eq\eqref{eq:radial-nl-terms} is at the leading order
\begin{align} \label{eq:cubic-coupling-leading-order}
	\Big[\langle N.L._i^{\omG} \rangle_v\Big]_\psi &= - \frac{1}{r \bBo} \frac{1}{2\pi} \int_0^{2\pi}\hspace{-1em}\rd\theta\ \frac{\pd}{\pd r} \Big( \pd_\theta\delta \phi^{\omG} \langle\dFs^{\omZ}\rangle_v + \pd_\theta\delta \phi^{\omZ} \langle\dFs^{\omG}\rangle_v \nonumber \\
    &\hspace{10.5em} + \pd_\theta\delta \phi^{-\omG^*} \langle\dFs^{2\omG}\rangle_v + \pd_\theta\delta \phi^{2\omG} \langle\dFs^{-\omG^*}\rangle_v\Big) + \calO(\veps) \\
	&\hspace{-3em} = - \frac{1}{r \bBo} \frac{1}{2\pi} \int_0^{2\pi}\hspace{-1em}\rd\theta\ \frac{\pd}{\pd r} \Bigg( \delta \hat{\phi}^{\omG}_\text{s1}\cos\theta \langle\dFi^{\omZ}\rangle_v + \pd_\theta \delta \phi^{\omZ} \bigg\langle\frac{e\bFi}{\Ti}\frac{\imag \hvd}{\omG}\sin\theta \pd_r [\delta \phi^{\omG}]_\psi \bigg\rangle_v \nonumber \\
    &\hspace{5.0em} + \delta \hat{\phi}^{-\omG^*}_\text{s1}\cos\theta \langle\dFi^{2\omG}\rangle_v + \pd_\theta \delta \phi^{2\omG} \bigg\langle\frac{e\bFi}{\Ti}\frac{\imag \hvd}{\omG}\sin\theta \pd_r [\delta \phi^{-\omG^*}]_\psi \bigg\rangle_v\Bigg).
\end{align}
It can be seen that for a nonzero contribution after poloidal average, the 
structure at frequency $\omZ$ or $2\omG$ is required to have proportionality $\delta \phi \propto\cos\theta$, $\dFi \propto\cos\theta$. The quadratic structures derived in the previous sections have exactly this poloidal dependency (\eqs\eqref{eq:pot-SGAM},\eqref{eq:dFi-SGAM}, \eqref{eq:pot-ZF} and \eqref{eq:dFi-ZF}) and hence would yield the leading order contribution. However, it can be shown (analogously to \app\ref{app:cubic-nonlinearity-cancellations}) that these contributions cancel to zero for our derived cubic nonlinear source.

As a consequence, the next order corrections to the operator $\bJoi \LGK^{-1}$ (\eq\eqref{eq:first-order-LGK}) are considered. For these higher order contributions, the cancellation discussed in \app\ref{app:nonlinear-cancellation} does not hold anymore. The first two corrections, proportional to $\bv_\parallel$ and $\bv_\parallel^2$, are trivially zero, as their prefactor is constant in $\theta$ for the chosen no-mirror-force limit, and they hence lead to expressions of the form $[\pd_\theta(..)]_\psi = 0$ which are zero due to periodicity of $\theta$. One is left with the magnetic drift term at order $\calO(k_r\rLi)$
\begin{align}
	\Bigg[\bigg\langle \frac{\imag \hbvdi \sin\theta}{\omG}\pd_r \big(N.L._i^{\omG}\big) \bigg\rangle_v\Bigg]_\psi &= \frac{1}{2\pi}\frac{\imag}{\omG}\int_0^{2\pi}\hspace{-1em}\rd\theta\ \sin\theta \,\Big\langle \hbvdi \pd_r \big(\delta\vExB^{\omG}\cdot\vnab\dFi^{\omZ} + \delta\vExB^{\omZ}\cdot\vnab\dFi^{\omG} \nonumber \\
    &\hspace{5em} + \delta\vExB^{-\omG^*}\cdot\vnab\dFi^{2\omG} + \delta\vExB^{2\omG}\cdot\vnab\dFi^{-\omG^*}\big)\Big\rangle_v. \label{eq:cubic-coupling-general}
\end{align}
Due to the magnetic drift having poloidal dependency $\propto \sin\theta$, the same dependency $N.L._i^{\omG} \propto \sin\theta$ is required to obtain a nonzero flux-surface average. In detail, the contributions with $\omZ$ in the nonlinear term are
\begin{align}
	\delta\vExB^{\omG}\cdot\vnab\dFi^{\omZ} &= \frac{1}{r \bBo} \pd_r[\delta\phi^{\omG}]_\psi\pd_\theta \dFi^{\omZ} + \calO(k_r\rTi), \label{eq:nl-cubic-app-1} \\
	\delta\vExB^{\omZ}\cdot\vnab\dFi^{\omG} &= \frac{1}{r\bBo}\bigg(\pd_r\delta\phi^{\omZ}\pd_\theta - \pd_\theta\delta\phi^{\omZ}\pd_r \bigg)\Bigg( \frac{e \bFi}{\Ti}\bigg(\frac{\imag \hbvdi}{\omG}\sin\theta \pd_r + \dots\bigg)[\delta\phi^{\omG}]_\psi\Bigg). \label{eq:nl-cubic-app-2}
\end{align}
In \eq\eqref{eq:nl-cubic-app-1} due to the poloidal derivative only $\dFi^{\omZ} \propto \cos\theta$ yields $N.L._i^{\omG}\propto\sin\theta$ as desired. In \eq\eqref{eq:nl-cubic-app-2}, the first term yields a result $\propto \sin\theta$ when $\delta \phi^{\omZ}\propto\sin2\theta$, noting the trigonometric identity $\sin2\theta\cos\theta = (\sin\theta + \sin3\theta)/2$. Similarly, $\delta \phi^{\omZ}\propto\sin2\theta$ yields an expression $\sin\theta\cos2\theta = (-\sin\theta + \sin3\theta)/2$ which fulfills the requirement $N.L._i^{\omG}\propto\sin\theta$. While not reported in this study, the $\sin2\theta$-components that would be obtained for $\dFi^{\omZ}$, $\delta \phi^{\omZ}$ in \sec\ref{sec:zero-frequency} can be shown to be smaller than the $\cos\theta$-components, by an order $\calO(k_r\rTi)$. Analogous results are obtained for the terms containing $\dFi^{2\omG}$, $\delta \phi^{2\omG}$ in \eq\eqref{eq:cubic-coupling-general}. 

Lastly, one can consider the coupling of the nonlinear source to the $\sin\theta$-components of the quasineutrality equation. The resulting expression $[2\sin\theta \langle \bJoi \LGK^{-1}\lbrace -N.L._i^{\omG}\rbrace\rangle_v]_\psi$ is similar to \eq\eqref{eq:cubic-coupling-general}. Hence, coupling is again enabled by $\cos\theta$- or $\sin2\theta$-terms in the nonlinear sidebands.